%% file: main.tex
\documentclass[10pt, journal, letterpaper]{IEEEtran}
\IEEEoverridecommandlockouts

\usepackage{graphicx}
\usepackage{amsmath, amssymb}
\usepackage{cite}
\usepackage{url}
\usepackage[hidelinks]{hyperref}
\usepackage{array}
\usepackage{booktabs}
\usepackage{tikz}
\usetikzlibrary{shapes.geometric, arrows.meta, positioning, calc,
                decorations.pathreplacing, backgrounds, fit, patterns}
\usepackage{pgfplots}
\pgfplotsset{compat=1.12}
\usepackage{balance}
\usepackage{soul}
\usepackage{xcolor}

\definecolor{navy}{HTML}{173753}
\definecolor{teal}{HTML}{1D7487}
\definecolor{crimson}{HTML}{C21F3A}
\definecolor{emerald}{HTML}{2E8B57}
\definecolor{amber}{HTML}{B45309}
\definecolor{slate}{HTML}{52606D}

\DeclareRobustCommand{\cnum}[1]{%
  \tikz[baseline=(char.base)]{%
    \node[shape=circle, draw=black!80, fill=white, inner sep=0.6pt,
          minimum size=1.1em, font=\scriptsize\bfseries] (char) {#1};}%
}

\newcommand{\code}[1]{\texttt{\detokenize{#1}}}

\usepackage[acronyms,nonumberlist,nopostdot,nomain,nogroupskip,acronymlists={hidden}]{glossaries}
\newglossary[algh]{hidden}{acrh}{acnh}{Hidden Acronyms}
\glsdisablehyper
\input{acronyms.tex}

\begin{document}

\title{MIMO and Beamforming in 5G NR: A Systems-Level Tutorial on 3GPP Procedures, O-RAN Interfaces, and DU/RU Design}

\author{
    \IEEEauthorblockN{Gabriele Gemmi,~\IEEEmembership{Member,~IEEE,} Hithesh Shekar, Chris Wozny,\\Tommaso Melodia,~\IEEEmembership{Fellow,~IEEE,} Michele Polese,~\IEEEmembership{Senior Member,~IEEE}}
    \thanks{The authors are with the Institute for Intelligent Networked Systems, Northeastern University, Boston, MA, USA.
        Email: \{g.gemmi, shekar.h, wozny.c, melodia, m.polese\}@northeastern.edu.
    }
    \thanks{This work was partially supported by NTIA PWSCIF under Award No. 25-60-IF054, by the U.S. National Science Foundation under grant 2554591, and by OUSD(R\&E) through Army Research Laboratory Cooperative Agreement Number W911NF-24-2-0065. The views and conclusions contained in this document are those of the authors and should not be interpreted as representing the official policies, either expressed or implied, of the Army Research Laboratory or the U.S. Government. The U.S. Government is authorized to reproduce and distribute reprints for Government purposes notwithstanding any copyright notation herein.}
}

\maketitle

\glsunset{nr}
\glsunset{oran}

\begin{abstract}
The \gls{mimo} literature describes beamforming through a channel matrix $\mathbf{H}$, a precoder $\mathbf{W}$, and an algorithm that maps one to the other. Deployed 5G systems realize the same mechanism using 3GPP reference signals, codebook indices, \gls{tci} states, and \gls{rrc} information elements. Across the base station hardware boundary, they rely on \gls{oran} radio categories, Open Fronthaul section extensions, beam tables, and management-plane data models. Both vocabularies describe the same physical operations, yet the mapping between them and the algorithmic constraints are scattered across many 3GPP and \gls{oran} specifications. This tutorial provides a unified systems-level translation. We trace the transmit precoder across a disaggregated 3GPP \gls{nr} and \gls{oran} base station. First, we explain how the channel is partially observed through \gls{csi-rs}, \gls{srs}, and \gls{dmrs}, how \gls{csi} feedback quantizes it, and how reciprocity calibration restores transceiver symmetry. Second, we show where precoding is computed and applied across the \gls{du}--\gls{ru} Split~7-2x boundary, and how it is signaled as a beam identifier, as inline weights, or as codebook indices. Third, we quantify user-plane, control-plane, and uplink sounding costs on the fronthaul, and assemble a timed decision lifecycle for a 64T64R Category-B reciprocity cell contrasted with a 4T4R Category-A codebook cell. Each step is anchored to specific 3GPP Release~17 (with Release~18/19 extensions) and \gls{oran} Working Group~4 clauses and condensed into reference tables. We conclude with a constraints checklist for \gls{mimo} algorithm designers, a map of standardized versus open insertion points (including the \gls{ric}), and open systems challenges toward 6G.
\end{abstract}

\glsresetall
\glsunset{nr}
\glsunset{oran}

\section{Introduction}
\label{sec:intro}

Massive \gls{mimo} and beamforming are central capabilities of 3GPP \gls{nr}~\cite{3gpp38300}. They allow a \gls{gnb} to focus radiated energy toward intended users, suppress co-channel interference, and multiplex multiple users on the same time--frequency resources~\cite{adhikary_jsdm,bjornson_book}. A 64-antenna-element array can form narrow directional beams that yield roughly 18~dB of array gain, raising per-cell capacity in both macro and small-cell deployments~\cite{larsson_5g_mimo,rusek_massive,parkvall_nr,dahlman_5g}.

Translating \gls{mimo} algorithms into a deployed 5G base station, however, involves strict protocol and hardware constraints. Physical-layer precoders such as \gls{zf}~\cite{tse_viswanath}, \gls{mrt}~\cite{marzetta}, and learned neural precoders~\cite{alkhateeb_dl_beam} 
form only one link in a larger workflow. Before applying weights to an array, the base station must acquire channel information via standardized reference signals, namely \gls{srs}, \gls{csi-rs}, or \gls{dmrs}, each with fixed time--frequency grids, periodicities, and feedback formats~\cite{3gpp38211,3gpp38214}. Precoder computation must finish within tight latency bounds set by \gls{harq} timing and channel coherence time. The baseband processor must then deliver \gls{iq} samples, beam identifiers, and timing metadata to the radio over a real-time Ethernet fronthaul link with finite bandwidth. Depending on the radio category, the radio hardware either receives precoded port-domain samples or applies the spatial transformation locally.

Multi-vendor \gls{ran} disaggregation deepens this coupling between algorithms and interfaces~\cite{oran_arch,bonati_oran,checko_cloudran}. As shown in Fig.~\ref{fig:oran_arch}, the \gls{oran} architecture separates the \gls{gnb} into a \gls{cu}, a \gls{du}, and a \gls{ru}, controlled by non-real-time and near-real-time \glspl{ric}. Between the \gls{du} and \gls{ru}, \gls{oran} defines the Open Fronthaul Split~7-2x, derived from intra-\gls{phy} split Option~7-2 of 3GPP TR~38.801~\cite{3gpp38801}. In both radio categories, the \gls{du} performs channel coding, modulation, layer mapping, and resource-element mapping, while the \gls{ru} executes \gls{ifft}/\gls{fft} processing and cyclic prefix operations. What distinguishes the two categories is dynamic precoding: it resides in the \gls{du} for Category-A radios and in the \gls{ru} for Category-B radios. Because of this boundary, beamforming choices directly dictate fronthaul payload formats, compression settings, and delivery deadlines. With 3GPP adopting an \gls{ru}--\gls{du} split in early 6G studies, these systems-level interactions will carry directly into next-generation networks.

\input{figures/fig_oran_arch.tex}

\subsection{The Translation Gap}

These practical constraints receive limited coverage in the research literature because the signal-processing and standardization communities describe beamforming in different vocabularies. A typical \gls{mimo} paper starts from the baseband model $\mathbf{y}=\mathbf{H}\mathbf{W}\mathbf{s}+\mathbf{n}$ and designs $\mathbf{W}$ under idealized assumptions that shift substantially in a standard-compliant base station:
\begin{itemize}
    \item \emph{The transmitter knows $\mathbf{H}$.} \gls{nr} never delivers the full channel matrix to the \gls{gnb}. It provides quantized precoder recommendations measured on \gls{csi-rs} ports, uplink soundings covering only the sounded \gls{ue} antennas, and demodulation pilots that expose only $\mathbf{H}\mathbf{W}$ (Section~\ref{sec:acq}).
    \item \emph{A beam is a steering vector.} 3GPP defines no explicit beam vector, only reference-signal resources linked through \gls{qcl}. In turn, \gls{oran} identifies a beam through a table index called \texttt{beamId} (Section~\ref{sec:predef_bf}).
    \item \emph{A single transmitter applies $\mathbf{W}$.} A disaggregated base station splits transmission across a \gls{du} and an \gls{ru} connected by Ethernet. Placing $\mathbf{W}$ before or after that link changes fronthaul load by an order of magnitude (Sections~\ref{sec:cat_ab} and~\ref{sec:cost}).
    \item \emph{$\mathbf{W}[k]$ is arbitrary per subcarrier and refreshed every slot.} Frequency granularity, quantization, and refresh rate are bounded by \gls{prb} bundling, weight compression, sounding periodicity, and fronthaul timing windows (Sections~\ref{sec:weight_bf}--\ref{sec:lifecycle}).
    \item \emph{The \gls{tdd} channel is reciprocal.} Reciprocity holds for the over-the-air propagation channel, not for the analog front ends. The \gls{ru} must calibrate its transceiver chains before uplink estimates can drive downlink precoding (Section~\ref{sec:srs_bf}).
\end{itemize}
In parallel, 3GPP and \gls{oran} specifications document message fields, procedures, and data models without mapping each parameter back to textbook signal models. This tutorial makes that correspondence explicit. For every object in the textbook model, we identify the 3GPP procedure that observes or signals it, the \gls{oran} element that transports it, the network function that hosts it, and the practical constraint it introduces.

\subsection{Gap in \texorpdfstring{the}{the} Existing Literature}

Beyond algorithmic \gls{mimo} surveys and textbooks~\cite{tse_viswanath,marzetta,bjornson_book,love_precoding,alkhateeb_dl_beam}, three bodies of literature border this tutorial. On the 3GPP side, Onggosanusi et al.~\cite{onggosanusi_csi} overviewed the Release~15 \gls{nr} \gls{csi} and beam-management framework, while Giordani et al.~\cite{giordani_beam} and Xue et al.~\cite{xue_beam_survey} surveyed mmWave and THz beam management. Dreifuerst and Heath~\cite{dreifuerst_mimo5g} reviewed codebooks and feedback for large arrays, and Ning et al.~\cite{mimo_survey_arxiv} provided an in-depth tutorial on Release~15--18 \gls{pmi} codebook constructions, feedback overhead, and link performance. Asplund et al.~\cite{asplund_aas} bridged antenna theory and \gls{nr} deployment practice for advanced antenna systems, though without addressing the \gls{oran} Open Fronthaul. Release~18 and~19 overviews~\cite{jin2023rel18,liu2023rel18dl,lin2025rel19} extend this line to coherent joint transmission, Doppler-domain \gls{csi}, and 128-port \gls{csi-rs}, but stay on the 3GPP side of the interface.

On the network architecture side, \gls{oran} surveys cover disaggregated components, interfaces, and \gls{ric} control loops~\cite{polese_oran,bonati_oran}, while functional-split surveys analyze fronthaul transport trade-offs~\cite{dotsch_split,checko_cloudran,larsen_splits}. Experimental work has integrated Open Fronthaul testbeds and run multi-vendor interoperability campaigns~\cite{villa2025x5g,mehran2024sonic,gottsch2026modular}, but with Category-A radios; the one Category-B study among them tests a 32T32R \gls{ru} against a \gls{du} emulator~\cite{nguyen2024mmimoru}. None of these references examines how a \gls{mimo} precoder is realized across the \gls{oran} Split~7-2x boundary: how radio categories partition precoding, how each 3GPP channel-acquisition path maps to an Open Fronthaul beamforming method, what inline weight delivery and raw uplink sounding cost on the fronthaul, and how reciprocity calibration is coordinated. This tutorial fills that gap. On the 3GPP side, we synthesize the procedures required for the \gls{oran} mapping, referring readers to~\cite{mimo_survey_arxiv} for detailed codebook derivations and to~\cite{giordani_beam,xue_beam_survey} for exhaustive beam-management surveys. Table~\ref{tab:related} compares this coverage against representative prior works.

\begin{table}[t]
\centering
\footnotesize
\caption{Topic coverage of representative prior tutorials and surveys versus this paper. \checkmark~= substantial treatment; $\sim$~= partial; blank = not covered.}
\label{tab:related}
\setlength{\tabcolsep}{3.5pt}
\newcommand{\rothead}[1]{\rotatebox{90}{\begin{tabular}{@{}l@{}}#1\end{tabular}}}
\begin{tabular}{lcccc}
\toprule
 & \rothead{3GPP\\beam mgmt.} & \rothead{CSI\\codebooks} & \rothead{Open FH\\C/U/S/M} & \rothead{Cat-A/B,\\compr.} \\
\midrule
Beam mgmt.\ tutorials~\cite{giordani_beam,xue_beam_survey} & \checkmark & $\sim$ & & \\
NR CSI and beam mgmt.~\cite{onggosanusi_csi} & \checkmark & \checkmark & & \\
Codebook tutorials~\cite{dreifuerst_mimo5g,mimo_survey_arxiv} & $\sim$ & \checkmark & & \\
Antenna systems book~\cite{asplund_aas} & \checkmark & \checkmark & & \\
O-RAN surveys~\cite{polese_oran,bonati_oran} & & & $\sim$ & \\
Fronthaul/split surveys~\cite{dotsch_split,checko_cloudran,larsen_splits} & & & $\sim$ & $\sim$ \\
Rel-18/19 overviews~\cite{jin2023rel18,liu2023rel18dl,lin2025rel19} & \checkmark & \checkmark & & \\
Open FH testbeds~\cite{villa2025x5g,mehran2024sonic,nguyen2024mmimoru,gottsch2026modular} & & & \checkmark & $\sim$ \\
\textbf{This tutorial} & \checkmark & \checkmark & \checkmark & \checkmark \\
\bottomrule
\end{tabular}
\end{table}

\subsection{Contributions}

This tutorial contributes four systems-level building blocks centered on the 3GPP-to-\gls{oran} bridge:
\begin{itemize}
    \item \emph{Radio categories as placements of one precoder.} We adopt the two-stage factorization $\mathbf{W}=\mathbf{W}_\mathrm{DB}\mathbf{W}_\mathrm{PM}$ used in \gls{fapi} and \gls{oran} codebook beamforming. This single formulation unifies hybrid beamforming, antenna-port virtualization, and the Category-A/B split by showing where each factor executes relative to Split~7-2x (Section~\ref{sec:cat_ab}).
    \item \emph{A complete 3GPP-to-O-RAN method matrix.} We map every 3GPP channel-acquisition path (beam sweeps, Type~I/II feedback, \gls{srs} reciprocity, and uplink \gls{dmrs}) to the computing node and Open Fronthaul signaling method across all seven \gls{cus}-Plane beamforming modes, including dedicated \gls{srs} transport in Category-B radios (Section~\ref{sec:oran_bf}).
    \item \emph{Quantitative fronthaul and timing budgets.} We quantify user-plane scaling, C-Plane weight-delivery overhead, and uplink raw-\gls{srs} bursts across array sizes and compression settings. We then assemble these budgets into a timed slot-level lifecycle for a 64T64R Category-B cell contrasted with a 4T4R Category-A cell (Section~\ref{sec:cost}).
    \item \emph{An actionable translation layer for algorithm designers.} We condense the 3GPP and \gls{oran} realizations into a translation table, a constraints checklist, and a map of standardized versus open insertion points (including the \gls{ric}) alongside open systems challenges (Sections~\ref{sec:model} and~\ref{sec:implications}).
\end{itemize}

\subsection{Running Examples and Paper Organization}

Two concrete configurations anchor the discussion throughout the tutorial. \emph{Example~A} is a 64T64R Category-B \gls{tdd} macro cell at 3.5~GHz with 100~MHz bandwidth and 30~kHz \gls{scs}, serving up to 8 spatial layers via \gls{srs}-based reciprocity \gls{mumimo}. \emph{Example~B} is a 4T4R Category-A radio on the same carrier using Type~I codebook feedback, typical of small cells and research testbeds. Comparing the two highlights how architectural choices cascade across every protocol layer. The specification baseline is 3GPP Release~17, \gls{oran} \gls{wg}4 \gls{cus}-Plane R005-v22.00~\cite{oran_cus}, and M-Plane R005-v22.00~\cite{oran_mp}; where 3GPP Release~18 or~19 relaxes a constraint, we explicitly note the update.

The remainder of the paper proceeds as follows. Section~\ref{sec:model} connects the textbook \gls{mimo} signal model to logical antenna ports and the \gls{oran} Split~7-2x architecture, culminating in a translation table. Section~\ref{sec:acq} explains how the \gls{gnb} acquires channel knowledge through pilots, codebooks, reciprocity calibration, and \gls{rrc} configuration. Section~\ref{sec:oran_bf} traces downlink precoder computation and delivery across \gls{oran} beamforming methods and beam management. Section~\ref{sec:uplink} covers uplink \gls{mimo} transmission and spatial combining across Split~7-2x, including \gls{dmrs}-based beamforming. Section~\ref{sec:cost} quantifies fronthaul bandwidth, compression, weight signaling, and delay windows, assembling an end-to-end decision lifecycle. Section~\ref{sec:implications} presents constraints, open insertion points (including the \gls{ric}), and open problems, and Section~\ref{sec:conclusion} concludes.

\section{From the Textbook Model to a Disaggregated gNB}
\label{sec:model}

This section connects the textbook baseband \gls{mimo} signal model to physical antenna arrays, 3GPP logical antenna ports, and the \gls{oran} Category-A/B split to establish the unified precoder factorization and translation table used throughout the tutorial.

\subsection{Signal Model, Precoding, and Beamforming}
\label{sec:mimo_bf}

\gls{mimo} systems exploit multiple transmit and receive antennas to utilize the spatial dimension of the wireless channel~\cite{tse_viswanath,goldsmith}. At the transmitter, multiple antennas can carry independent data streams (spatial multiplexing) or phase-aligned replicas of one stream (beamforming) to raise received signal power. Table~\ref{tab:notation} summarizes the mathematical notation used across this tutorial.

\begin{table}[t]
\centering
\caption{Summary of mathematical notation used in this tutorial.}
\label{tab:notation}
\scriptsize
\setlength{\tabcolsep}{3.5pt}
\begin{tabular}{@{}>{\raggedright\arraybackslash}p{0.25\columnwidth}>{\raggedright\arraybackslash}p{0.70\columnwidth}@{}}
\toprule
\textbf{Symbol} & \textbf{Definition}\\
\midrule
$N_\mathrm{el},\,N_\mathrm{ant},\, N_r$ & Number of \gls{gnb} radiating elements, \acrshort{rf} transceiver chains (\acrshortpl{txru}), and \gls{ue} receive antennas\\
$P,\, N_\mathrm{s}$ & Logical antenna (\gls{csi-rs}) ports ($P \le N_\mathrm{ant}$) and sounded \gls{ue} \acrshort{srs} ports\\
$L,\, L_\mathrm{UL},\, N_\mathrm{u}$ & Downlink/uplink spatial layers and co-scheduled \glspl{ue}\\
$N_v,\, N_h$ & Vertical rows and horizontal columns of a physical planar array\\
$N_1,\, N_2;\, O_1,\, O_2$ & Horizontal/vertical \gls{csi-rs} ports per pol.\ and \acrshort{dft} oversampling\\
$L_\mathrm{b},\, N_\mathrm{cb}$ & Type~II \acrshort{dft} beam count and codebook size (indices $i_1, i_2$)\\
$P_\mathrm{tx},\, \alpha$ & Total downlink transmit power and \acrshort{rzf} regularization\\
$\mathbf{s}[k],\, \mathbf{p}[k],\, \mathbf{x}[k]$ & Layer ($\mathbb{C}^L$), port ($\mathbb{C}^P$), and \acrshort{txru} ($\mathbb{C}^{N_\mathrm{ant}}$) vectors on subcarrier $k$\\
$\mathbf{H}[k],\, \mathbf{y}[k],\, \mathbf{n}[k]$ & Downlink channel ($\mathbb{C}^{N_r\times N_\mathrm{ant}}$), received vector ($\mathbb{C}^{N_r}$), and \acrshort{awgn}\\
$\mathbf{H}_\mathrm{eff}[k],\, \hat{\mathbf{H}}_\mathrm{UL}[k],$\newline$\tilde{\mathbf{H}}[k]$ & Effective precoded ($\mathbf{H}\mathbf{W}$), \acrshort{srs} uplink, and estimated multi-user channels\\
$\mathbf{W}[k],\, \mathbf{U}[k]$ & Downlink precoder ($\mathbb{C}^{N_\mathrm{ant}\times L}$) and \gls{ue} combiner ($\mathbb{C}^{N_r\times L}$)\\
$\mathbf{W}_\mathrm{PM}[k],\, \mathbf{W}_\mathrm{DB}$ & Port-domain precoder ($\mathbb{C}^{P\times L}$) and digital/port BF ($\mathbb{C}^{N_\mathrm{ant}\times P}$)\\
$\mathbf{F}_\mathrm{RF},\, \mathbf{F}_\mathrm{BB}[k]$ & Hybrid analog phase-shifter ($\mathbb{C}^{N_\mathrm{el}\times N_\mathrm{ant}}$) and digital baseband matrices\\
$\mathbf{W}_1,\, \mathbf{W}_2$ & Wideband beam-selection and per-subband combining codebook matrices\\
$\mathbf{H}_\mathrm{UL}[k],\, \mathbf{W}_\mathrm{UL}[k],$\newline$\mathbf{G}[k]$ & Uplink channel, \gls{ue} precoder, and \gls{gnb} combiner ($\mathbb{C}^{L_\mathrm{UL}\times N_\mathrm{ant}}$)\\
$t_m[k],\, r_m[k];$\newline$\mathbf{D}_t[k],\, \mathbf{D}_r[k]$ & Tx/Rx \acrshort{rf}-chain responses at \acrshort{txru} $m$ and diagonal response matrices\\
$\sigma_\epsilon^2,\, \rho,\, f_D,\, \tau$ & Calibration/aging error variance, Jakes correlation, Doppler, and CSI age\\
$R_\mathrm{FH},\, N_\mathrm{streams},$\newline$N_\mathrm{SC},\, N_\mathrm{RB},$\newline$B_\mathrm{IQ},\, f_s$ & Fronthaul rate, active \gls{eaxc} streams, occupied subcarriers, \glspl{prb}, \acrshort{iq} bit width, and \acrshort{ofdm} symbol rate\\
$\mathrm{T1a}, \mathrm{T2a},$\newline$\mathrm{Ta3}, \mathrm{Ta4}$ & Open Fronthaul downlink advance, O-RU processing, and uplink timing windows\\
\bottomrule
\end{tabular}
\end{table}

For a single \gls{ofdm} subcarrier $k$, the downlink baseband signal model is
\begin{equation}
\label{eq:sigmodel}
\mathbf{y}[k] = \mathbf{H}[k]\mathbf{W}[k]\mathbf{s}[k] + \mathbf{n}[k],
\end{equation}
where $\mathbf{s}[k]\in\mathbb{C}^{L}$ is the vector of modulated layer symbols, $\mathbf{W}[k]\in\mathbb{C}^{N_\mathrm{ant}\times L}$ is the transmit precoding matrix, $\mathbf{H}[k]\in\mathbb{C}^{N_r\times N_\mathrm{ant}}$ is the channel matrix between $N_\mathrm{ant}$ transmit chains, or \glspl{txru}, and $N_r$ receive antennas, and $\mathbf{n}[k]$ is \gls{awgn}. The receiver forms the symbol estimate
\begin{equation}
\label{eq:rxmodel}
\hat{\mathbf{s}}[k] = \mathbf{U}^\mathrm{H}[k]\mathbf{y}[k],
\end{equation}
where $\mathbf{U}[k]\in\mathbb{C}^{N_r\times L}$ is the receive combining matrix at the \gls{ue}. Its role is dual to $\mathbf{W}[k]$, and it is computed to support different goals. For single-stream reception ($L=1$, with effective receive channel $\mathbf{h}_\mathrm{eff}[k]=\mathbf{H}[k]\mathbf{w}[k]\in\mathbb{C}^{N_r}$), it reduces to maximum-ratio combining ($\mathbf{U}[k]=\mathbf{h}_\mathrm{eff}[k]/\|\mathbf{h}_\mathrm{eff}[k]\|$). Multi-layer reception uses \gls{mmse} or \gls{zf} combiners to suppress inter-layer interference. Selecting $\mathbf{W}[k]$ aligns signals constructively at the intended receiver and destructively toward interfered receivers, increasing array gain without raising transmit power.

In general, $\mathbf{W}[k]\in\mathbb{C}^{N_\mathrm{ant}\times L}$ is a \emph{precoder} whose $L$ columns carry per-layer or per-user weight vectors. Each column steers one data stream, while the joint column structure (\gls{zf}, \gls{mmse}, or \gls{svd}) suppresses inter-layer and inter-user interference. Pure \emph{beamforming} is the $L=1$ special case in which $\mathbf{W}[k]$ collapses to one column vector optimizing directional gain. Throughout this tutorial, we preserve this distinction: \emph{precoding} denotes the general $L$-column operation, and \emph{beamforming} denotes a single directional weight vector. Maintaining this distinction clarifies how standards use the terms. \gls{oran} labels every spatial weight applied by an \gls{ru} a beamforming weight, including multi-layer precoders (Section~\ref{sec:cat_ab}). In the 3GPP downlink, \gls{pdsch} precoding is transparent to the \gls{ue} and is therefore left unstandardized (Section~\ref{sec:codebook_bf}). We quote normative specification names verbatim and apply our own distinction elsewhere.

\gls{mumimo} extends this model to serve $N_\mathrm{u}$ spatially separated \glspl{ue} simultaneously on the same \glspl{prb}. The \gls{gnb} evaluates channel correlation across candidate users and groups users whose channel vectors are nearly orthogonal. Steering separate beams toward each grouped user turns the array into a shared spatial multiplexing resource that maximizes aggregate cell throughput. Under well-separated channels, \gls{mumimo} can double or triple total cell spectral efficiency relative to single-user transmission~\cite{bjornson_muwaves,rusek_massive,adhikary_jsdm}.

\subsection{Analog, Digital, and Hybrid Weights}
\label{sec:hw}

Where beamforming weights are applied in hardware depends on the number of independent \gls{rf} chains (\glspl{dac}, mixers, and power amplifiers) available in the radio.

\emph{Analog beamforming} applies phase shifts directly in the \gls{rf} domain after up-conversion (or in the intermediate-frequency/local-oscillator path) using phase shifters or variable delay lines. A single \gls{rf} chain drives all $N_\mathrm{el}$ elements with identical time-domain baseband samples $s[\ell]$ and element-specific phases:
\begin{equation}
\label{eq:analog}
\mathbf{x}[\ell] = \mathbf{a}_t(\theta_0)\, s[\ell],
\end{equation}
where $\mathbf{x}[\ell]\in\mathbb{C}^{N_\mathrm{el}}$ is the element-domain sample vector at time index $\ell$. For a uniform linear array with spacing $d$ and wavelength $\lambda$, the steering vector toward angle $\theta_0$ is
\begin{equation}
\label{eq:steering}
\mathbf{a}_t(\theta_0)=\frac{1}{\sqrt{N_\mathrm{el}}}
\Big[1,\, e^{j2\pi \frac{d}{\lambda}\sin\theta_0},\, \dots,\, e^{j2\pi \frac{d}{\lambda}(N_\mathrm{el}-1)\sin\theta_0}\Big]^{\mathrm{T}}.
\end{equation}
Analog beamforming is energy-efficient and wideband, applying the same phase shift across all subcarriers, yet supports only one beam per \gls{rf} chain. Because phase shifters apply a frequency-flat phase rather than a true time delay, the beam pointing angle drifts across frequency. This phenomenon, called \emph{beam squinting}, becomes significant over wide \gls{fr2} carriers and motivates true-time-delay elements or digital subband compensation.

\emph{Digital beamforming} applies complex weights in baseband before the \gls{dac}, giving independent amplitude and phase control per antenna and per subcarrier:
\begin{equation}
\label{eq:digital}
\mathbf{x}[k] = \mathbf{W}[k]\mathbf{s}[k].
\end{equation}
Digital beamforming supports simultaneous multi-beam, multi-user, and frequency-selective precoding at the cost of one \gls{rf} chain per antenna. Per-antenna amplitude control also enables non-uniform \emph{tapering} (or shading) across the array to suppress sidelobes.

\emph{Hybrid beamforming} combines an analog phase-shifting stage $\mathbf{F}_\mathrm{RF}$ with a lower-dimensional digital baseband precoder $\mathbf{F}_\mathrm{BB}[k]$:
\begin{equation}
\label{eq:hybrid}
\mathbf{W}_\mathrm{el}[k] = \mathbf{F}_\mathrm{RF}\mathbf{F}_\mathrm{BB}[k].
\end{equation}
Here $\mathbf{F}_\mathrm{RF}\in\mathbb{C}^{N_\mathrm{el}\times N_\mathrm{ant}}$ maps \glspl{txru} to elements. Because it sits below the \glspl{txru}, we fold it into the channel, $\mathbf{H}[k]=\mathbf{H}_\mathrm{el}[k]\mathbf{F}_\mathrm{RF}$, so the precoder of Eq.~\eqref{eq:sigmodel} is $\mathbf{W}[k]=\mathbf{F}_\mathrm{BB}[k]\in\mathbb{C}^{N_\mathrm{ant}\times L}$; the fixed vertical sub-arrays of \gls{fr1} panels are the static case. Hybrid architectures balance spatial flexibility against hardware cost and power, particularly in large \gls{fr2} arrays~\cite{el_ayach_hybrid,yu_hybrid}.

Operating frequency dictates which hardware architecture is practical~\cite{parkvall_nr,dahlman_5g}. In \gls{fr1} (410--7125~MHz~\cite{3gpp38104}), half-wavelength arrays remain compact: a 64T64R panel at 3.5~GHz fits in roughly 0.7~m. Commercial \gls{fr1} massive-\gls{mimo} radios are therefore fully digital, using 32 or 64 \gls{rf} chains across a cross-polarized planar array~\cite{rusek_massive,larsson_5g_mimo}. In \gls{fr2} (24.25--52.6~GHz in FR2-1, extended to 71~GHz in Release~17 FR2-2~\cite{3gpp38104}), overcoming path loss requires hundreds of elements. Providing one \gls{rf} chain per element is impractical, so hybrid arrays with 2--8 digital chains driving analog sub-arrays are standard~\cite{el_ayach_hybrid,yu_hybrid}. Consequently, \gls{fr2} operation centers on sweeping and selecting analog beams, 
while \gls{fr1} massive \gls{mimo} centers on digital precoding.

\subsection{Antenna Array Architecture and Port Virtualization}
\label{sec:antenna_ports}

Linking the baseband model to a physical radio requires distinguishing physical radiating elements from the concept of \emph{logical antenna ports}, exposed to 3GPP procedures. This mapping directly governs codebook dimensions, channel estimation overhead (e.g., through signals such as the \gls{csi-rs} for downlink), and fronthaul stream counts.

Commercial \gls{fr1} massive-\gls{mimo} radios typically arrange dual-polarized antenna elements in an $N_v \times N_h$ planar grid of $N_v$ vertical rows and $N_h$ horizontal columns. For example, an $8 \times 8$ dual-polarized grid contains 64 elements per polarization, or 128 physical elements in total. Half-wavelength spacing ($d = \lambda/2$) in both dimensions suppresses grating lobes while allowing wide-angle steering. Because the planar response separates along the vertical and horizontal directional cosines $(v, u) = (\sin\theta,\, \cos\theta\sin\phi)$ for elevation $\theta$ and azimuth $\phi$, the two-dimensional steering vector takes the Kronecker product form
\begin{equation}
\label{eq:kronecker}
\mathbf{a}(\phi, \theta) = \mathbf{a}_v(v) \otimes \mathbf{a}_h(u),
\end{equation}
where $\mathbf{a}_v(v)$ and $\mathbf{a}_h(u)$ are the vertical and horizontal one-dimensional steering vectors. 3GPP codebooks inherit this Kronecker structure by quantizing each dimension onto an oversampled uniform \gls{dft} grid (TS~38.214 Clause~5.2.2.2~\cite{3gpp38214}). Note the index ordering convention: physical arrays are often written as $(N_v, N_h)$ (vertical, horizontal), whereas 3GPP defines $(N_1, N_2)$ as horizontal and vertical antenna ports per polarization. With fixed integer oversampling factors $(O_1, O_2)$, the \gls{dft} grid contains $N_1 O_1$ horizontal and $N_2 O_2$ vertical candidate beams. The specification fixes $O_1 = O_2 = 4$ for two-dimensional layouts (and $O_2 = 1$ when $N_2 = 1$), trading finer angular resolution against additional \gls{pmi} bits.

In 3GPP specifications, procedures never address physical elements directly. Instead, the base station exposes logical \emph{antenna ports}, defined such that the channel experienced by one symbol on a port can be inferred from another symbol on the same port~\cite{3gpp38211}. In practice, the receiver estimates each port's channel from the reference signal transmitted on it. One antenna port may map to a single radiating element, a static fixed-weight combination of elements, or an analog sub-array beam (a virtual beam direction). This introduces a key terminology distinction across communities: an academic \emph{antenna} is a radiating element ($N_\mathrm{el}$), a \gls{txru} is a digitally weighted chain feeding one or more elements ($N_\mathrm{ant}$), a 3GPP \emph{antenna port} is a logical endpoint defined by its pilot ($P$), and an \gls{oran} \gls{eaxc} is a fronthaul transport stream ($N_\mathrm{streams}$). The four counts need not match.

\input{figures/fig_antenna_port_virt_v2.tex}

\emph{Port virtualization} maps physical elements to logical ports inside the radio hardware to limit baseband and fronthaul complexity. Vendors apply \emph{fixed-weight combining}, a static deployment-time linear combination of elements using analog feed networks, phase shifters, or static digital weights, typically to set a fixed elevation downtilt while preserving physical aperture. Figure~\ref{fig:antenna_port_virt} illustrates three mappings on the same $4 \times 4$ dual-polarized array (16 elements per polarization). Panel~(a) shows a fully digital mapping exposing 16 ports per polarization (32 ports total, the Release~17 \gls{csi-rs} maximum~\cite{3gpp38214}). Panel~(b) combines each 4-element column into one port, exposing 4 ports per polarization with fixed elevation tilt. Panel~(c) groups $2 \times 2$ blocks into 4 analog sub-array ports per polarization, typical of hybrid \gls{fr2} radios. Example~A stacks all four levels: a 192-element panel ($12 \times 8$ dual-polarized) uses fixed 3-element vertical sub-arrays to form $N_\mathrm{ant}=64$ \glspl{txru} ($4\times 8$ dual-polarized), a static $\mathbf{W}_\mathrm{DB}$ pairs vertically adjacent \glspl{txru} into $P=32$ \gls{csi-rs} ports (the Release~17 maximum), \gls{srs} still sounds all 64 \glspl{txru}, and Category~B carries only $L=8$ layer \glspl{eaxc}.

The number of exposed ports $P$ directly sets precoder rank, codebook dimensions, \gls{csi-rs} resource count, and Category-A fronthaul bandwidth (Section~\ref{sec:fronthaul_bw}). The \gls{csi-rs} dimension equals the fronthaul stream count only in Category~A, where each port occupies one \gls{eaxc} ($N_\mathrm{streams}=P$); in Category~B the \glspl{eaxc} carry layers ($N_\mathrm{streams}=L$) and the $P$ ports are multiplexed onto them (Section~\ref{sec:cat_ab}). For instance, the 32-port configuration of Fig.~\ref{fig:antenna_port_virt}(a) sets $(N_1, N_2)=(4,4)$ and fixed $(O_1, O_2)=(4,4)$ per TS~38.214 Table~5.2.2.2.1-2, producing $4\times 4\times 4\times 4 = 256$ candidate \gls{dft} beams~\cite{3gpp38214}. These parameters are signaled to the \gls{ue} via \gls{rrc} inside \code{CSI-ReportConfig} and \code{CSI-ResourceConfig}~\cite{3gpp38331}. In Example~B, a 4T4R radio with two dual-polarized columns yields $(N_1, N_2)=(2,1)$ and $(O_1, O_2)=(4,1)$~\cite{3gpp38214}.

\subsection{One Factorization, Two Radio Categories}
\label{sec:cat_ab}

In a disaggregated \gls{oran} base station, the baseband signal processing and radio front end live on opposite sides of an Ethernet link, requiring an explicit partition of the precoding chain.

\subsubsection{The Split and the Fronthaul Planes}
\label{sec:fh_split}

As depicted in Fig.~\ref{fig:oran_arch}, 3GPP disaggregates the \gls{gnb} into \gls{cu} and \gls{du} network functions. \gls{oran} (which uses the O-CU and O-DU terminology) splits the O-DU from the \gls{ru} (denoted O-RU) across Open Fronthaul Split~7-2x (refined from 3GPP Option~7-2). O-RAN also introduces the \gls{smo} framework and \glspl{ric}~\cite{oran_arch,polese_oran}. The O-CU hosts higher-layer protocols (\gls{pdcp}, \gls{sdap}, and \gls{rrc}) split into control-plane (O-CU-CP) and user-plane (O-CU-UP) entities connected via E1 and linked to the \gls{5gc} (\gls{amf} and \gls{upf}) via N2 and N3~\cite{3gpp38401,3gpp38323,3gpp37324,3gpp38331}. The O-DU executes real-time \gls{rlc}, \gls{mac}, and high-\gls{phy} functions, including scheduling, \gls{harq}, link adaptation, coding, modulation, layer mapping, and resource-element mapping~\cite{3gpp38321,3gpp38211,3gpp38212,3gpp38214}. It connects upward to the O-CU via F1~\cite{3gpp38473} and downward to one or more O-RUs via the Open Fronthaul~\cite{oran_cus}. Because baseband and radio processing remain tightly synchronized, typical \gls{oran} transport categories budget roughly 100~$\mu$s for one-way fronthaul transport~\cite{oran_cus}. The O-RU hosts low-\gls{phy} processing (\gls{ifft}/\gls{fft}, cyclic prefix insertion and removal), \gls{dpd}, and \gls{rf} conversion~\cite{oran_cus}.

Specified by \gls{oran} \gls{wg}4~\cite{oran_cus,oran_mp}, the Open Fronthaul implements Split~7-2x, an \gls{oran} refinement of intra-\gls{phy} split Option~7-2 from 3GPP TR~38.801~\cite{3gpp38801,3gpp38912}. Figure~\ref{fig:cat_a_b} shows how Split~7-2x divides the downlink physical layer across the O-DU and O-RU:
\begin{itemize}
    \item \textbf{High-\gls{phy} (O-DU):} performs channel coding, scrambling, modulation, layer mapping, precoding (for Category-A radios), and resource-element mapping.
    \item \textbf{Low-\gls{phy} (O-RU):} performs precoding-weight application (for Category-B radios), \gls{ifft}, cyclic prefix insertion, digital front-end processing, and \gls{rf} conversion.
\end{itemize}

\input{figures/fig_cat_a_b_v2.tex}

The Open Fronthaul organizes real-time transport, timing, and configuration into four logical planes~\cite{oran_cus,oran_mp}:
\begin{itemize}
    \item \textbf{C-Plane (Control Plane):} carries real-time Section Control messages specifying frame/symbol timing, resource-block allocations, numerology, beam identifiers, and inline beamforming weights. It uses \gls{ecpri} message type~2 (Real-Time Control Data), typically directly over Ethernet (or over \gls{ip}/\gls{udp})~\cite{oran_cus}.
    \item \textbf{U-Plane (User Plane):} carries frequency-domain \gls{iq} samples in either the port domain (Category~A) or the layer domain (Category~B). It uses \gls{ecpri} message type~0 (\gls{iq} Data) over the same Ethernet link under strict arrival deadlines~\cite{oran_cus}.
    \item \textbf{S-Plane (Synchronization Plane):} distributes timing and frequency references using IEEE~1588v2 \gls{ptp} and \gls{synce} to achieve sub-microsecond alignment across antennas and sites~\cite{ieee1588,oran_cus}. This precision keeps symbol boundaries aligned and preserves \gls{tdd} phase coherence.
    \item \textbf{M-Plane (Management Plane):} handles non-real-time O-RU initialization, supervision, and reconfiguration via \gls{netconf} and \gls{yang} data models~\cite{oran_mp}. It provisions array parameters, predefined beam tables, compression profiles, and reciprocity-calibration coordination.
\end{itemize}
In short, the C-Plane specifies \emph{what} to transmit, the U-Plane delivers the \emph{samples}, the S-Plane enforces \emph{when} they radiate, and the M-Plane configures \emph{how} the O-RU operates.

\subsubsection{The Precoder Factorization}

Splitting the physical layer forces an explicit architectural decision: on which side of the fronthaul is $\mathbf{W}[k]$ applied? The answer becomes transparent when $\mathbf{W}[k]$ is written as a two-stage product matching the \gls{fapi} interface between the \gls{mac} scheduler and the \gls{phy}~\cite{scf_fapi}:
\begin{equation}
\label{eq:factorization}
\begin{aligned}
\mathbf{W}[k] &= \mathbf{W}_\mathrm{DB}\,\mathbf{W}_\mathrm{PM}[k],\\
\mathbf{W}_\mathrm{DB}&\in\mathbb{C}^{N_\mathrm{ant}\times P}, \quad \mathbf{W}_\mathrm{PM}[k]\in\mathbb{C}^{P\times L}.
\end{aligned}
\end{equation}
Here, $\mathbf{W}_\mathrm{PM}[k]$ is a frequency-selective \emph{precoding matrix} mapping $L$ layers to $P$ logical ports, and $\mathbf{W}_\mathrm{DB}$ is a \emph{digital beamforming} matrix mapping those $P$ ports to $N_\mathrm{ant}$ transceiver chains.

This single factorization unifies three hardware and protocol abstractions. First, in hybrid beamforming $\mathbf{F}_\mathrm{BB}[k]=\mathbf{W}_\mathrm{DB}\mathbf{W}_\mathrm{PM}[k]$, while the analog $\mathbf{F}_\mathrm{RF}$ stays below the \glspl{txru} and, when switched, is selected by \texttt{beamId}. Second, antenna-port virtualization corresponds to a static, deployment-time $\mathbf{W}_\mathrm{DB}$. Third, fully digital unconstrained precoding corresponds to $P=N_\mathrm{ant}$ and $\mathbf{W}_\mathrm{DB}=\mathbf{I}$. Fixing $\mathbf{W}_\mathrm{DB}$ carries a clear algebraic trade-off: it restricts $\mathbf{W}[k]$ to the $P$-dimensional column space of the provisioned beams, matching unconstrained precoding only when the channel's dominant subspace lies within that span. \gls{oran} itself adopts this exact factorization for \gls{cdbf} (Section~\ref{sec:method_matrix}), combining a codebook precoder with a port-to-antenna mapping~\cite{oran_cus}. Across Split~7-2x, the two \gls{oran} radio categories differ strictly in where the dynamic per-allocation precoder is executed (Figs.~\ref{fig:cat_a_b} and~\ref{fig:fapi_precoding}).

\input{figures/fig_fapi_precoding_v2.tex}

\subsubsection{Category~A}

In a Category-A O-RU, downlink dynamic precoding stays inside the O-DU. Per \gls{oran} \gls{cus} Clause~4.2.2.1, an O-DU supporting Category-A radios shall support up to eight precoded streams (and optionally more)~\cite{oran_cus}. The 32- and 64-port Category-A configurations in Table~\ref{tab:fronthaul_bw} and Fig.~\ref{fig:fh_scaling} rely on this optional support; they are reference points that show why massive arrays use Category~B, not typical deployments. As shown on the left side of Fig.~\ref{fig:cat_a_b}, the O-DU transmits precoded port-domain \gls{iq} samples over the U-Plane. Because dynamic precoding finishes upstream, C-Plane messages omit dynamic weight matrices, though \texttt{beamId} remains available for static or analog beams (such as \gls{ssb} sweeps or \gls{fr2} analog beams).

Under Eq.~\eqref{eq:factorization}, Category~A operates in two configurations. In the baseline case of Fig.~\ref{fig:fapi_precoding}(a), $P=N_\mathrm{ant}$, $\mathbf{W}_\mathrm{DB}=\mathbf{I}$, and the O-RU is spatially transparent. Example~B (4T4R) follows this baseline, keeping all precoding inside the O-DU. In the two-stage case of Fig.~\ref{fig:fapi_precoding}(b), the O-DU computes $\mathbf{p}[k]=\mathbf{W}_\mathrm{PM}[k]\mathbf{s}[k]$ across $P < N_\mathrm{ant}$ beamformed ports, and the O-RU applies a \texttt{beamId}-indexed $\mathbf{W}_\mathrm{DB}$ ($\mathbf{x}[k]=\mathbf{W}_\mathrm{DB}\,\mathbf{p}[k]$). This two-stage arrangement enables spatial multiplexing across cross-polarized sub-panels and analog \gls{fr2} arrays while keeping dynamic precoding in the O-DU.

\subsubsection{Category~B}

In a Category-B O-RU (right side of Fig.~\ref{fig:cat_a_b}), dynamic precoding moves into the radio. The O-DU sends $L$ layer-domain \gls{iq} streams over the U-Plane, and the O-RU applies the full dynamic $N_\mathrm{ant}\times L$ product $\mathbf{W}[k]=\mathbf{W}_\mathrm{DB}\,\mathbf{W}_\mathrm{PM}[k]$ locally (Fig.~\ref{fig:fapi_precoding}(c)). The O-DU instructs the O-RU via C-Plane Section Control fields: a \texttt{beamId} pointing to a predefined beam or cached weight set, inline weight coefficients in Section Extension~1 or~11, or codebook indices in Section Extension~35 (Sections~\ref{sec:method_matrix}--\ref{sec:weight_bf}). Beam tables are provisioned over the M-Plane during startup, and reciprocity calibration remains internal to the O-RU. Example~A (64T64R, 8 layers) requires Category~B because moving precoding to the O-RU reduces U-Plane fronthaul traffic by $N_\mathrm{ant}/L$ (an $8\times$ reduction). Note one ordering detail: although 3GPP places resource-element mapping after precoding, Split~7-2x keeps resource-element mapping in the O-DU for both categories, so a Category-B O-RU precodes each mapped resource element before \gls{ifft}~\cite{oran_cus}.

Carrying only $L$ layer streams in Category~B requires a mechanism to transmit multi-port \gls{csi-rs} (up to 32 ports) across the array. The Open Fronthaul provides two solutions~\cite{oran_cus}. First, \gls{csi-rs} ports in different \gls{cdm} groups occupy disjoint resource elements, so one \gls{eaxc} can multiplex multiple ports using C-Plane sections with complementary resource-element masks (\texttt{reMask}) and per-port \texttt{beamId}s or weight vectors. Section Extension~19 further compresses an entire \gls{csi-rs} resource set into one section. A 32-port resource with two-port \gls{cdm} groups thus fits inside two \glspl{eaxc}, sharing the same layer flows that carry \gls{pdsch} on other resource elements. Second, the O-DU can allocate dedicated port-domain \glspl{eaxc} for \gls{csi-rs}, grouped via Section Extension~10 under a single C-Plane section, mirroring the dedicated \gls{srs} \glspl{eaxc} described in Section~\ref{sec:srs_bypass}. Under \gls{cdbf}, the \gls{csi-rs} beam identifiers are then reused to map codebook-precoded data onto the array.

Category-A and Category-B radios can coexist under one O-DU, pairing simpler Category-A radios in low-port cells with Category-B radios in massive-\gls{mimo} sectors. In both categories, each stream crossing Split~7-2x occupies one \gls{eaxc} flow, so U-Plane bandwidth scales with $P$ in Category~A and with $L$ in Category~B (Section~\ref{sec:fronthaul_bw}).

\subsection{A Translation Table}
\label{sec:translation}

Table~\ref{tab:translation} summarizes the end-to-end correspondence developed in the remainder of this tutorial. Each row maps an object from the textbook signal model to its 3GPP mechanism, its \gls{oran} Open Fronthaul representation, its hosting network function, and the section covering it. Two structural patterns stand out. First, the channel matrix $\mathbf{H}[k]$ has no direct interface counterpart in either standard; every mechanism provides only a partial, delayed, or quantized observation. Second, several objects change hosting nodes depending on radio category and beamforming mode, most notably the precoder $\mathbf{W}[k]$ and uplink combiner.

\begin{table*}[!t]
\centering
\caption{Translation table mapping each object of the textbook MIMO signal model to its 3GPP realization, O-RAN Open Fronthaul representation, hosting network function, and tutorial section.}
\label{tab:translation}
\footnotesize
\setlength{\tabcolsep}{4pt}
\renewcommand{\arraystretch}{1.15}
\begin{tabular}{@{}>{\raggedright\arraybackslash}p{0.13\textwidth}>{\raggedright\arraybackslash}p{0.33\textwidth}>{\raggedright\arraybackslash}p{0.31\textwidth}>{\raggedright\arraybackslash}p{0.09\textwidth}c@{}}
\toprule
\textbf{Textbook object} & \textbf{3GPP realization} & \textbf{O-RAN realization} & \textbf{Lives in} & \textbf{Sec.}\\
\midrule
Channel $\mathbf{H}[k]$ & Never reported directly. Observed via \gls{csi-rs} ports at the \gls{ue}, \gls{srs} at the \gls{gnb} (sounded \gls{ue} antennas), and \gls{dmrs} ($\mathbf{H}\mathbf{W}$ only) & Raw \gls{srs} on dedicated \gls{srs} \glspl{eaxc}, local estimation in the O-RU (\gls{srs}-based beamforming), or channel info sent to O-RU (\acrshort{cibf}) & \gls{ue}, O-DU, O-RU & \ref{sec:pilots}\\
Downlink \gls{csi} feedback & \acrshort{cri}, \acrshort{ri}, \gls{pmi}, and \acrshort{cqi} carried in \acrshort{uci} using Type~I or Type~II codebooks & Decoded in the O-DU; crosses the fronthaul only as uplink \gls{iq} & O-DU & \ref{sec:codebook_bf}\\
Precoder $\mathbf{W}[k]$ & Transparent to the \gls{ue}; \gls{pmi} is a recommendation only; constant over a \acrshort{prg} & Category~A: applied in O-DU. Category~B: inline weights (Section Ext.~1/11), \texttt{beamId}, or codebook indices (\gls{cdbf}) & O-DU or O-RU & \ref{sec:cat_ab}, \ref{sec:weight_bf}\\
Beam (column of $\mathbf{W}$ or $\mathbf{W}_\mathrm{DB}$) & No explicit beam object; represented by an \gls{ssb} index or \gls{csi-rs} resource linked via \acrshort{tci} states (\gls{qcl}-Type~D) & \texttt{beamId}: index into an M-Plane beam table or previously delivered weight set & O-RU & \ref{sec:predef_bf}\\
Layers $L$, $\mathbf{s}[k]$ & Transmission layers (one \gls{dmrs} port each); up to 8 per \gls{ue} and up to 12 orthogonal ports (24 in Rel-18) & One layer-domain \gls{eaxc} per layer (Category~B) & O-DU & \ref{sec:rrc_config}\\
Antennas ($N_\mathrm{el}$ elements, $N_\mathrm{ant}$ \glspl{txru}) & Logical antenna ports $P\le N_\mathrm{ant}$ defined by reference signals; up to 32 \gls{csi-rs} ports (up to 128 for Type~I in Rel-19) & One port-domain \gls{eaxc} per port (Category~A), one per layer (Category~B); static $\mathbf{W}_\mathrm{DB}$ and $\mathbf{F}_\mathrm{RF}$ inside O-RU & O-RU & \ref{sec:antenna_ports}\\
Quantized $\mathbf{W}$ & Codebook resolution hierarchy: Type~I $<$ Type~II $<$ Enhanced Type~II & \texttt{bfwCompMeth} and \texttt{bfwIqWidth} (\acrshort{bfp}, block scaling, $\mu$-law, beamspace) & \gls{ue}, O-DU & \ref{sec:codebook_bf}, \ref{sec:iq_compression}\\
Quantized $\mathbf{x}$ or $\mathbf{s}$ & N/A & \texttt{udCompMeth} and \texttt{udIqWidth} (\acrshort{bfp}, block scaling, $\mu$-law, modulation compression) & O-DU, O-RU & \ref{sec:iq_compression}\\
\gls{csi} age, update rate & \gls{csi} report and \gls{srs} periodicities (\code{CSI-ReportConfig}, \code{SRS-Config}) & Per-section C-Plane granularity and advance windows ($\mathrm{T1a}$) & O-DU & \ref{sec:rrc_config}, \ref{sec:lifecycle}\\
Calibration $t_m/r_m$ & Not specified & M-Plane \code{o-ran-antenna-calibration}; coefficients stay internal to O-RU & O-RU & \ref{sec:calibration}\\
Uplink combiner $\mathbf{G}[k]$ & \gls{gnb} implementation choice & In O-DU on port-domain \gls{iq}, or in O-RU via UL weights or \gls{dmrs}-based beamforming & O-DU or O-RU & \ref{sec:uplink}\\
Time reference & Radio frame and slot boundaries & S-Plane: \gls{ptp} and \gls{synce} & All & \ref{sec:fh_split}\\
\bottomrule
\end{tabular}
\end{table*}

\section{Acquiring the Channel: What 3GPP Gives the gNB}
\label{sec:acq}

This section clarifies exactly what partial channel information reaches the \gls{gnb} scheduler: first the 3GPP pilots, then the two paths to channel knowledge (codebook feedback and calibrated reciprocity), and finally their \gls{rrc} configuration.

Rather than standardizing beamforming algorithms, 3GPP specifies how beams are discovered, measured, indicated, and refined so that multi-vendor equipment interoperates~\cite{3gpp38211,3gpp38213,3gpp38214}. Downlink operation uses \glspl{ssb} for initial beam discovery, \gls{csi-rs} for channel measurement and feedback, and \gls{dmrs} for coherent demodulation under the active precoder. Uplink operation uses \gls{srs} to sound the uplink channel across the base station array and, in calibrated \gls{tdd} cells, to infer the downlink channel. None of these mechanisms hands the full matrix $\mathbf{H}[k]$ to the \gls{gnb}; each exposes a constrained view of a precoded channel, a subset of \gls{ue} antennas, or a quantized index.

\subsection{Three Pilots, Three Views of the Channel}
\label{sec:pilots}

Coherent demodulation and spatial precoding require estimating complex channel responses across subcarriers and antenna ports~\cite{bjornson_book}. \gls{nr} embeds known pilot sequences into the time--frequency grid for this purpose. Three pilot signals participate directly in beamforming: \gls{dmrs}, \gls{csi-rs}, and \gls{srs}~\cite{3gpp38211,3gpp38214,3gpp38215} (phase-tracking, tracking, and positioning reference signals serve synchronization and localization rather than precoding). 3GPP standardizes pilot placement and sequences while leaving channel-estimation algorithms to the implementation; the least-squares expressions below illustrate how pilot observations relate to $\mathbf{H}[k]$. Table~\ref{tab:pilots} summarizes what each pilot exposes.

\begin{table}[!t]
\centering
\caption{Channel views provided by 3GPP NR beamforming pilots; none exposes the full matrix $\mathbf{H}[k]$ directly to the gNB.}
\label{tab:pilots}
\footnotesize
\setlength{\tabcolsep}{3pt}
\begin{tabular}{@{}>{\raggedright\arraybackslash}p{0.16\columnwidth}>{\raggedright\arraybackslash}p{0.42\columnwidth}>{\raggedright\arraybackslash}p{0.36\columnwidth}@{}}
\toprule
\textbf{Pilot} & \textbf{Estimated quantity} & \textbf{Primary role}\\
\midrule
\gls{dmrs} (\acrshort{dl}) & Effective channel $\mathbf{H}[k]\mathbf{W}[k]$ per layer within the scheduled \glspl{prb}, at the \gls{ue} & Coherent demodulation; cannot drive precoder updates\\
\gls{csi-rs} & Projected channel $\mathbf{h}^{\mathrm{T}}[k]\mathbf{w}_p$ per port $p$ at the \gls{ue}; returned quantized & \gls{pmi}/\gls{ri}/\gls{cqi} feedback; beam reports (\gls{cri}, L1-\acrshort{rsrp})\\
\gls{srs} & Uplink channel from sounded \gls{ue} antennas to all \gls{gnb} chains, at the \gls{gnb} & \gls{tdd} reciprocity precoding (after calibration); \acrshort{ul} link adaptation\\
\gls{dmrs} (\acrshort{ul}) & Effective uplink channel of scheduled \acrshort{pusch}, at the \gls{gnb} & Coherent demodulation; O-RU \gls{dmrs}-based beamforming\\
\bottomrule
\end{tabular}
\end{table}

\subsubsection{Downlink DMRS}
\gls{dmrs} enables coherent demodulation of scheduled data and control channels~\cite{3gpp38211}. Because \gls{dmrs} occupies the same \glspl{prb}, antenna ports, and precoder as the accompanying \gls{pdsch} or \gls{pdcch}, the \gls{ue} observes
\begin{equation}
\label{eq:dmrs_obs}
\mathbf{y}_\mathrm{DMRS}[k] = \mathbf{H}[k]\mathbf{W}[k]\mathbf{d}_\mathrm{DMRS}[k] + \mathbf{n}[k],
\end{equation}
where $\mathbf{d}_\mathrm{DMRS}[k]$ is the known pilot vector. From Eq.~\eqref{eq:dmrs_obs}, the \gls{ue} estimates only the \emph{effective} precoded channel $\mathbf{H}_\mathrm{eff}[k]=\mathbf{H}[k]\mathbf{W}[k]$ (for example, via de-spreading across \gls{cdm} orthogonal cover codes, least-squares division, and time--frequency interpolation). Two consequences govern system design. First, whichever node applies $\mathbf{W}[k]$ to \gls{pdsch} (the O-DU in Category~A or the O-RU in Category~B) must apply the identical precoder to \gls{dmrs}, keeping precoding transparent to the \gls{ue}. Second, \gls{dmrs} cannot drive new downlink precoders because the unprecoded structure of $\mathbf{H}[k]$ is hidden; precoder updates must come from \gls{csi-rs} or \gls{srs}.

\subsubsection{Downlink CSI-RS}
\gls{csi-rs} probes the wideband downlink channel across predefined antenna ports so the \gls{ue} can evaluate candidate beams and spatial layers~\cite{3gpp38211,3gpp38214}. Unlike \gls{dmrs}, \gls{csi-rs} is not precoded with the \gls{pdsch} precoder. On port $p$ with static spatial mapping vector $\mathbf{w}_p\in\mathbb{C}^{N_\mathrm{ant}}$ (the $p$-th column of $\mathbf{W}_\mathrm{DB}$), a single-antenna \gls{ue} with downlink channel vector $\mathbf{h}[k]\in\mathbb{C}^{N_\mathrm{ant}}$ observes
\begin{equation}
\label{eq:csirs_obs}
y_p[k] = \mathbf{h}^{\mathrm{T}}[k]\mathbf{w}_p\,c_p[k] + n[k],
\end{equation}
where $c_p[k]$ is the known \gls{csi-rs} symbol. The \gls{ue} computes received power or \gls{sinr} across ports to report Layer-1 \gls{rsrp} (L1-\gls{rsrp}) or \gls{pmi}/\gls{ri}/\gls{cqi} feedback. Here $\mathbf{w}_p$ is the port virtualization vector from Section~\ref{sec:antenna_ports}: when $P < N_\mathrm{ant}$, the \gls{ue} observes the channel solely through those $P$ projected directions. In \gls{fdd} deployments, \gls{csi-rs} is the primary mechanism for closed-loop precoding. In \gls{tdd} deployments, \gls{csi-rs} remains essential for \gls{cqi}/\gls{ri} link adaptation (because downlink interference at the \gls{ue} cannot be inferred from uplink sounding), beam refinement, and tracking.

\subsubsection{Uplink SRS}
\gls{srs} is an uplink reference signal transmitted by the \gls{ue} on configurable periodic, semi-persistent, or aperiodic resources so the \gls{gnb} can estimate the uplink channel across its array~\cite{3gpp38211,3gpp38331}. For a single sounded \gls{ue} port transmitting known symbol $X_\mathrm{SRS}[k]$ and producing O-RU \gls{fft} output vector $\mathbf{y}_\mathrm{UL}[k]\in\mathbb{C}^{N_\mathrm{ant}}$, a reference least-squares estimate of the uplink channel vector (after comb and delay-domain cyclic-shift separation across multiplexed \glspl{ue}) is
\begin{equation}
\label{eq:srs_ls}
\hat{\mathbf{h}}_\mathrm{UL}[k] = \frac{\mathbf{y}_\mathrm{UL}[k]}{X_\mathrm{SRS}[k]}.
\end{equation}
Stacking estimates across all $N_\mathrm{s}$ sounded \gls{ue} antenna ports yields the matrix $\hat{\mathbf{H}}_\mathrm{UL}[k]\in\mathbb{C}^{N_\mathrm{ant}\times N_\mathrm{s}}$. In calibrated \gls{tdd} operation, channel reciprocity gives the downlink channel estimate
\begin{equation}
\label{eq:recip}
\hat{\mathbf{H}}_\mathrm{DL}[k] \approx \hat{\mathbf{H}}_\mathrm{UL}^{\mathrm{T}}[k].
\end{equation}
In \gls{fdd} cells, \gls{srs} drives uplink \gls{mimo} precoding, rank selection, power control, timing alignment, and frequency-selective scheduling. Unlike \gls{dmrs}, \gls{srs} is not precoded by the \gls{gnb} and exposes all $N_\mathrm{ant}$ base-station chains directly at the node computing the precoder. Its limitation sits at the \gls{ue}: $\hat{\mathbf{H}}_\mathrm{UL}[k]$ captures only the $N_\mathrm{s}$ antennas that the \gls{ue} actively sounds (Section~\ref{sec:srs_bf}).

\subsection{Two Paths to Channel Knowledge}
\label{sec:tdd_fdd}

\gls{nr} acquires downlink channel knowledge through two paradigms: \emph{reciprocity-based} acquisition from uplink sounding, and \emph{feedback-based} acquisition from quantized \gls{ue} reports. Figure~\ref{fig:tdd_fdd} contrasts the two workflows for two users. On the left, reciprocity requires each \gls{ue} to transmit an orthogonal \gls{srs} so the \gls{gnb} can estimate $\hat{\mathbf{H}}_\mathrm{UL}$ per user, apply transceiver calibration, and compute $\mathbf{W}$. On the right, feedback broadcasts a single shared \gls{csi-rs} measured by all users, after which each \gls{ue} returns its own \gls{uci} report carrying \gls{pmi}, \gls{ri}, and \gls{cqi}.

\input{figures/fig_tdd_fdd_v2.tex}

The two paths scale differently with the number of active users $N_\mathrm{u}$. In the reciprocity path (left of Fig.~\ref{fig:tdd_fdd}), every sounded \gls{ue} port needs an orthogonal \gls{srs} resource defined by symbol index, frequency comb offset, and cyclic shift. One \gls{srs} symbol accommodates at most 16 orthogonal single-port resources under comb-2 (2 offsets $\times$ 8 cyclic shifts) and 48 under comb-4 (4 offsets $\times$ 12 cyclic shifts)~\cite{3gpp38211}. Real delay spreads tighten cyclic-shift separation further. Beyond that per-symbol capacity, the \gls{srs} periodicity grows with the total number of sounded \gls{ue} ports, aging every precoder computed from it. In the feedback path (right of Fig.~\ref{fig:tdd_fdd}), non-precoded \gls{csi-rs} downlink overhead scales with port count $P$ rather than $N_\mathrm{u}$ because all users share the same pilots. Only uplink \gls{uci} overhead grows with $N_\mathrm{u}$, consuming tens of bits per \gls{ue} for Type~I and hundreds for Type~II (Section~\ref{sec:codebook_bf}).

The fidelity delivered to the O-DU also differs across modes. Type~I feedback specifies one quantized beam per layer, sufficient for pairing a few well-separated users. Type~II feedback describes multi-beam combinations finely enough for denser \gls{mumimo} pairing~\cite{mimo_survey_arxiv}. \gls{srs} reciprocity delivers full per-antenna channel vectors for all sounded \gls{ue} ports, enabling high-rank \gls{zf} across many users as long as the sounding period stays shorter than the coherence time. Choosing between the two paths is an engineering trade-off rather than a strict rule of duplexing. \gls{tdd} permits reciprocity, yet many commercial \gls{tdd} cells use codebook feedback as a fallback for cell-edge users with weak uplink budgets (Section~\ref{sec:srs_bf}). Meanwhile, \gls{fdd} retains partial reciprocity in slowly varying multipath angles and delays, which Release~17 port-selection codebooks exploit (Section~\ref{sec:codebook_bf}).

\subsection{\texorpdfstring{The Feedback Path: A Hierarchy of Codebooks}{The Feedback Path: A Hierarchy of Codebooks}}
\label{sec:codebook_bf}

Codebook-based beamforming enables closed-loop multi-antenna transmission with low feedback overhead~\cite{love_precoding,mimo_survey_arxiv,3gpp38214}. The \gls{ue} measures downlink \gls{csi-rs} (Section~\ref{sec:pilots}), selects a preferred matrix from a standardized finite codebook known to both endpoints, and reports its index rather than the full channel matrix.

\subsubsection{Codebook Indices and the CSI Report}

A codebook defines a finite candidate set $\{\mathbf{W}^{(i)}\}_{i=1}^{N_\mathrm{cb}}$ spanning discrete beam patterns across the $P$ antenna ports. Evaluating each candidate $\mathbf{W}^{(i)}\in\mathbb{C}^{P\times L}$ in Eq.~\eqref{eq:sigmodel} on the port-domain channel $\mathbf{H}[k]\mathbf{W}_\mathrm{DB}$ exposed by the \gls{csi-rs}, the \gls{ue} selects
\begin{equation}
\label{eq:pmi_sel}
i^\star = \arg \max_i \; G_i,
\end{equation}
where $G_i$ is a link-quality metric such as post-precoding effective \gls{sinr} or mutual information. The \gls{ue} returns three indicators over uplink control or data channels: \gls{pmi} (the index $i^\star$), \gls{ri} (the supportable layer count), and \gls{cqi} (the expected modulation and coding index). Exchanging only compact indices preserves multi-vendor interoperability without excessive uplink overhead.

Two protocol properties govern how custom precoders interact with \gls{csi} reports. First, the reported \gls{pmi} is strictly a recommendation. Because \gls{pdsch} precoding is transparent to the \gls{ue} (Section~\ref{sec:pilots}), the \gls{gnb} may transmit any matrix $\mathbf{W}[k]$. Second, the \gls{ue} computes \gls{cqi} conditioned on its reported \gls{pmi} and \gls{ri}~\cite{3gpp38214}. If the \gls{gnb} alters the precoder (for example, to null multi-user interference), the reported \gls{cqi} no longer matches the transmitted beam, so outer-loop link adaptation must adjust the \gls{mcs}. Under \gls{tdd} reciprocity, no \gls{pmi} exists to condition on. Instead, the \gls{gnb} transmits beamformed \gls{csi-rs} using its \gls{srs}-derived precoder (one port per layer) and configures non-\gls{pmi} reporting (\code{cri-RI-CQI}), ensuring that \gls{cqi} reflects the active precoder~\cite{3gpp38214}.

\subsubsection{\texorpdfstring{Type~I and Type~II Codebook Families}{Type I and Type II Codebook Families}}
We summarize the codebook hierarchy to the depth needed for \gls{oran} integration; Ning et al.~\cite{mimo_survey_arxiv} provide full mathematical constructions across Releases~15--18. 3GPP defines two codebook families, Type~I and Type~II, distinguished primarily by feedback resolution rather than panel count~\cite{3gpp38214}. Both share a dual-stage port-domain factorization $\mathbf{W}_\mathrm{PM}=\mathbf{W}_1(i_1)\mathbf{W}_2(i_2)$ (which equals $\mathbf{W}$ when $P=N_\mathrm{ant}$ and $\mathbf{W}_\mathrm{DB}=\mathbf{I}$), where the wideband matrix $\mathbf{W}_1$ (indexed by $i_1$) selects candidate \gls{dft} beams on the $(N_1, N_2, O_1, O_2)$ grid, and the per-subband matrix $\mathbf{W}_2$ (indexed by $i_2$) combines them. Table~\ref{tab:codebook_types} compares the two families across their wideband stage, per-subband stage, feedback size, and supported rank.

\begin{itemize}
    \item \textbf{Type~I:} This low-overhead family includes \emph{single-panel} (TS~38.214 Clause~5.2.2.2.1, up to rank~8) and \emph{multi-panel} (Clause~5.2.2.2.2, up to rank~4) variants. Here $\mathbf{W}_1(i_1)$ selects one wideband \gls{dft} beam per layer, and $\mathbf{W}_2(i_2)$ applies a per-subband co-phasing factor between the two polarizations. Type~I omits per-subband amplitude refinement, keeping feedback to tens of bits for robust baseline operation.
    \item \textbf{Type~II:} This high-resolution family includes Release~15 Type~II (Clause~5.2.2.2.3, rank~1--2), Release~15 Type~II Port Selection (Clause~5.2.2.2.4), and Release~16 Enhanced Type~II (Clause~5.2.2.2.5, up to rank~4, which extends the structure to a triple-stage spatial--frequency factorization $\mathbf{W}_1\tilde{\mathbf{W}}_2\mathbf{W}_f^\mathrm{H}$ to compress frequency-domain coefficients across subbands). Here $\mathbf{W}_1(i_1)$ selects $L_\mathrm{b}$ orthogonal wideband \gls{dft} beams (distinct from layer count $L$), and $\mathbf{W}_2(i_2)$ reports quantized per-subband amplitudes and phases across those $L_\mathrm{b}$ beams. This finer spatial description enables \gls{mumimo} null-steering on large arrays at the cost of hundreds of \gls{uci} bits.
\end{itemize}

Release~17 extends this hierarchy for \gls{fdd} via the Further Enhanced Type~II Port Selection codebook (Clause~5.2.2.2.7)~\cite{3gpp38214}. Although fast fading differs across the duplex gap, dominant angles and delays remain approximately invariant. The \gls{gnb} estimates these slowly varying directions from \gls{srs}, beamforms the \gls{csi-rs} ports accordingly, and lets the \gls{ue} report only fast-varying combining coefficients. Release~18 adds Doppler-domain Enhanced Type~II codebooks for predicted \gls{pmi} under mobility and \gls{cjt} codebooks for multi-\gls{trp} transmission~\cite{3gpp38214r18}. Release~19 expands Type~I codebooks beyond 32 ports (supporting 48, 64, and 128 ports)~\cite{3gpp38214r19}.

\begin{table}[!t]
\centering
\caption{Structure of 3GPP Type~I and Type~II codebooks, factored on the $P$ ports as $\mathbf{W}_\mathrm{PM}=\mathbf{W}_1(i_1)\mathbf{W}_2(i_2)$ (with Release~16 Enhanced Type~II adding frequency-domain basis $\mathbf{W}_f^\mathrm{H}$)~\cite{3gpp38214}.}
\label{tab:codebook_types}
\footnotesize
\setlength{\tabcolsep}{3pt}
\begin{tabular}{@{}>{\raggedright\arraybackslash}p{0.2\columnwidth}>{\raggedright\arraybackslash}p{0.37\columnwidth}>{\raggedright\arraybackslash}p{0.37\columnwidth}@{}}
\toprule
 & \textbf{Type~I (low resolution)} & \textbf{Type~II (high resolution)}\\
\midrule
Wideband $\mathbf{W}_1(i_1)$ & One \gls{dft} beam per layer on the $N_1O_1\times N_2O_2$ grid & $L_\mathrm{b}$ orthogonal \gls{dft} beams, strongest coefficient, amplitudes\\
Per-subband $\mathbf{W}_2(i_2)$ & Co-phasing of the two polarizations & Phase (and amplitude) of each beam coefficient\\
Precoder $\mathbf{W}_\mathrm{PM}$ & One beam, co-phased & Linear combination of $L_\mathrm{b}$ beams\\
Report size & Tens of bits & Hundreds of bits\\
Rank & 1--8 (single-panel) & 1--2 (Rel-15); up to 4 (Rel-16)\\
Typical use & Robust, low overhead & \gls{mumimo}, large arrays\\
\bottomrule
\end{tabular}
\end{table}

\subsubsection{Explicit Feedback and Partial Omission}
Academic literature often separates implicit precoder feedback from explicit channel or covariance feedback. \gls{nr} standardizes only codebook reports, with Type~II serving as its practical realization of explicit feedback. Because Type~II represents each layer's dominant channel eigenvector as a quantized linear combination of $L_\mathrm{b}$ beams, the \gls{gnb} can use the reported beams to pair users and form its own multi-user precoder (Section~\ref{sec:du_precoder}). Direct reporting of raw channel or covariance matrices remains outside the specification.

Regardless of codebook type, a report is sent in a single \gls{uci} transmission. For Type~II, Part~1 carries \gls{ri}, \gls{cqi}, and the count of non-zero wideband amplitude coefficients (or total non-zero spatial--frequency coefficients in Enhanced Type~II), while Part~2 carries the complete \gls{pmi}~\cite{3gpp38214}. When the assigned \gls{pusch} grant cannot fit the full payload, the \gls{ue} preserves Part~1 and drops Part~2 subband entries in a standardized priority order (TS~38.214 Table~5.2.3-1)~\cite{3gpp38214}. Any Type~II-driven precoder must therefore handle partial subband feedback gracefully. Reports can be configured as wideband or per subband, on periodic, semi-persistent, or aperiodic triggers (Section~\ref{sec:rrc_config}), and paired with interference-measurement resources. In Example~B, a 4-port Type~I report selects among a small \gls{dft} beam set plus polarization co-phasing, determining the O-DU precoder with only a few bits per subband.

\subsection{The Reciprocity Path: SRS and Calibration}
\label{sec:srs_bf}

Reciprocity-based beamforming eliminates \gls{pmi} feedback altogether. In \gls{tdd}, the \gls{gnb} estimates the uplink channel directly from \gls{srs} and transposes it to form the downlink channel estimate~\cite{marzetta,bjornson_book}. Because feedback overhead no longer grows with array size $N_\mathrm{ant}$ and \gls{srs} can repeat every few slots (Section~\ref{sec:rrc_config}), reciprocity enables scalable massive \gls{mumimo} at 64T64R and beyond. Relying on reciprocity, however, requires two distinct conditions: a reciprocal propagation channel and calibrated transceiver hardware.

\subsubsection{Transceiver Calibration and O-RAN Coordination}
\label{sec:calibration}

Within the channel coherence time, electromagnetic propagation is reciprocal, whereas the base station's transmit and receive \gls{rf} front ends are not. Using the transposed uplink estimate $\hat{\mathbf{H}}_\mathrm{UL}^{\mathrm{T}}[k]$ as $\hat{\mathbf{H}}_\mathrm{DL}[k]$ requires per-antenna complex calibration compensating three hardware mismatches: first, amplitude differences between power amplifiers, low-noise amplifiers, mixers, and filters; second, phase and group-delay offsets across filters, duplexers, and circuit-board traces; and third, frequency-dependent amplitude and phase ripple requiring per-subband correction.

Let $t_m[k]$ and $r_m[k]$ denote the transmit and receive front-end responses at \gls{gnb} antenna $m$ on subcarrier $k$. The received uplink pilot at antenna $m$ is $y_{\mathrm{UL},m}[k] = r_m[k]\,h_{\mathrm{UL},m}[k]\,X_\mathrm{SRS}[k] + n_m[k]$, while the downlink signal radiated from the array arrives at the \gls{ue} as $y_\mathrm{DL}[k] = \sum_{m=1}^{N_\mathrm{ant}} h_{\mathrm{DL},m}[k]\,t_m[k]\,x_m[k] + n[k]$. Propagation reciprocity guarantees $h_{\mathrm{DL},m}[k] = h_{\mathrm{UL},m}[k]$, so the effective downlink channel differs from the measured uplink channel by the ratio $t_m[k]/r_m[k]$ (up to the \gls{ue}'s own transceiver mismatch, discussed below). Defining $\mathbf{D}_t[k]=\mathrm{diag}(t_1[k],\dots,t_{N_\mathrm{ant}}[k])$ and $\mathbf{D}_r[k]=\mathrm{diag}(r_1[k],\dots,r_{N_\mathrm{ant}}[k])$, the calibrated downlink channel estimate is $\hat{\mathbf{H}}_\mathrm{DL}[k] = \hat{\mathbf{H}}_\mathrm{UL}^{\mathrm{T}}[k]\,\mathbf{D}_r^{-1}[k]\mathbf{D}_t[k]$. Once the O-RU scales transmit branch $m$ by $r_m[k]/t_m[k]$ (or receive branch $m$ by $t_m[k]/r_m[k]$), the reciprocity identity of Eq.~\eqref{eq:recip} holds.

Two calibration methods exist in practice. \emph{Internal (mutual-coupling) calibration}~\cite{shepard_argos,vieira_calibration} couples reference signals between array elements via natural mutual coupling or a dedicated internal calibration network, running in the background without consuming over-the-air uplink resources. \emph{Over-the-air calibration} relies on \gls{ue} phase and amplitude feedback, consuming uplink bandwidth and suffering sensitivity to mobility and noise. Both methods require only \emph{relative} calibration: knowing $t_m/r_m$ up to a common complex scalar across antennas suffices, because a common scalar affects all users equally and the \gls{ue}'s own transceiver mismatch acts as a left diagonal factor that preserves \gls{zf} nulls~\cite{kaltenberger_calib}.

In \gls{oran}, reciprocity calibration executes strictly inside the O-RU, which owns the \gls{rf} chains, and reciprocity precoding is paired in practice with Category-B radios. Calibration coefficients never cross the Open Fronthaul. Instead, \gls{oran} standardizes calibration \emph{coordination} through the M-Plane \code{o-ran-antenna-calibration} \gls{yang} model~\cite{oran_mp}. An O-RU advertises autonomous capability via \code{self-calibration-support}. If external coordination is needed, the O-RU issues an \code{antenna-calibration-required} notification and the management plane triggers an occasion via the \code{start-antenna-calibration} \gls{rpc}, letting the O-DU schedule around any occupied airtime. Because analog drift follows slow temperature and aging timescales, calibration runs periodically or on demand rather than per slot. Beyond scheduling around calibration occasions, the O-DU computes precoders from \gls{srs} assuming a reciprocal array.

Residual calibration error perturbs every precoder column and leaks interference into multi-user nulls. To first order, consider $N_\mathrm{u}$ co-scheduled single-layer users with equal power under \gls{zf} over i.i.d.\ Rayleigh channels, with independent per-antenna relative error variance $\sigma_\epsilon^2$ (for small phase errors, the phase variance in rad$^2$). Each interferer leaks approximately $\sigma_\epsilon^2$ of its power while the desired signal achieves \gls{zf} array gain $N_\mathrm{ant}-N_\mathrm{u}+1$, capping per-user \gls{sir} at
\begin{equation}
\label{eq:calsir}
\mathrm{SIR}_{\mathrm{cal}} \approx \frac{N_\mathrm{ant}-N_\mathrm{u}+1}{(N_\mathrm{u}-1)\,\sigma_\epsilon^2}.
\end{equation}
Figure~\ref{fig:cal_sir} plots Eq.~\eqref{eq:calsir} for $N_\mathrm{ant}=64$ across $N_\mathrm{u}\in\{4,8,16\}$ users (converting rms phase error $\sigma_\epsilon$ from degrees to radians). In Example~A ($N_\mathrm{ant}=64$, $N_\mathrm{u}=8$), a $5^\circ$ rms phase error caps \gls{sir} at 30.3~dB (above the nominal 256-\gls{qam} level), whereas a $15^\circ$ error drops the cap to 20.7~dB (near the nominal 64-\gls{qam} level). These are interference-only ceilings on mean powers: thermal noise still adds, so a 30.3~dB cap with 20~dB \gls{snr} yields 19.6~dB \gls{sinr}, and the reference lines are nominal levels rather than link-level results. As $N_\mathrm{u}$ grows, calibration accuracy becomes a primary bottleneck for \gls{mumimo} throughput.

\input{figures/fig_cal_sir.tex}

\subsubsection{Deployment Limitations}

Eliminating \gls{pmi} feedback shifts system costs into three practical constraints. First, \gls{srs} consumes uplink radio resources, trading sounding periodicity against uplink data throughput; under high mobility, outdated \gls{srs} estimates rapidly erode \gls{zf} nulls. Second, reciprocity exposes only the \gls{ue} antennas that actually transmit \gls{srs}. Typical handsets carry fewer transmit chains than receive antennas (such as 1T4R or 2T4R). Without \gls{srs} \emph{antenna switching}, which time-multiplexes sounding across receive antennas at the cost of longer cycles and switching guard periods, the \gls{gnb} observes only a submatrix of $\mathbf{H}_\mathrm{DL}[k]$, capping achievable downlink rank. Third, single-antenna \gls{ue} transmit power limits the uplink \gls{srs} link budget relative to the downlink. Reciprocity quality therefore degrades near the cell edge, prompting commercial \gls{tdd} deployments to combine reciprocity for cell-center users with codebook feedback at the cell edge.

The first constraint can be quantified with the calibration model. Modeling the aged downlink channel as $\rho\hat{\mathbf{H}}_\mathrm{DL}+\sqrt{1-\rho^2}\,\mathbf{E}$ (with i.i.d.\ unit-variance innovation $\mathbf{E}$), with Jakes temporal correlation $\rho=J_0(2\pi f_D\tau)$ where $J_0(\cdot)$ is the zeroth-order Bessel function of the first kind, for channel-estimate age $\tau$ and Doppler shift $f_D=vf_c/c$ at speed $v$ and carrier $f_c=3.5$~GHz~\cite{truong_aging}, turns Eq.~\eqref{eq:calsir} into an aging cap with effective error variance $\sigma_\epsilon^2=(1-\rho^2)/\rho^2$ (Fig.~\ref{fig:csi_aging}). In Example~A, a precoder applied two slots after an early (symbol-8) \gls{srs} and kept until the next \gls{srs} 2.5~ms later is on average 2.02~ms old at its first data symbol (symbol~2) (1.77~ms if \gls{srs} sat at the slot end); applied three slots after a last-symbol \gls{srs}, 2.27~ms. The fronthaul timing of Section~\ref{sec:lifecycle} decides which loop is feasible. At 3~km/h the mean-age caps are 30.3 and 29.3~dB, both above the 256-\gls{qam} threshold, so the extra slot costs little. At 30~km/h they fall to 7.9 and 6.0~dB (a 1.8~dB mean-age penalty, or 3.6~dB against the idealized 1.77~ms age, while end-of-period \gls{sir} drops even more steeply across the 2.5~ms hold window). Beyond pedestrian speeds neither loop supports 64-\gls{qam}, so shortening the loop alone does not suffice; a shorter \gls{srs} period or channel prediction (Section~\ref{sec:du_precoder}) is needed.

\input{figures/fig_csi_aging.tex}

\subsubsection{Sounding in Category-B Radios}
\label{sec:srs_bypass}

Reciprocity introduces one architectural exception on the Category-B uplink. If the O-RU spatially combined \gls{srs} symbols using existing weights, the O-DU would see only the previously beamformed subspace and could never compute updated precoders. Open Fronthaul \gls{cus} R005-v22.00 supports two remedies~\cite{oran_cus}.

First, the O-RU can forward raw per-antenna \gls{srs} to the O-DU. Ahead of an uplink slot, the O-DU sends a C-Plane Section Type~1 message specifying the \gls{srs} symbols and \glspl{prb} (or configures static \gls{srs} over the M-Plane), addressed to dedicated \gls{srs} \glspl{eaxc} whose \code{RU_Port_ID} endpoints are separate from \gls{pusch} layer \glspl{eaxc}. Using beams or single-element receive arrays that pass one element apiece, the O-RU returns $N_\mathrm{ant}$ uncombined streams. Because sending $N_\mathrm{ant}$ streams in a single symbol creates a sharp uplink peak (Section~\ref{sec:fronthaul_bw}), \gls{oran} lets \gls{srs} flows be marked \emph{non-delay-managed}: a single 64-chain \gls{srs} symbol can be paced across four symbol durations at 16 streams per symbol, cutting peak rate by $4\times$.

Second, \gls{cus} R005-v22.00 introduced \emph{\gls{srs}-based beamforming} (SRS-BF, Clauses~12.4.7 and~12.7)~\cite{oran_cus}; Section Types~12--14 and the Section Extensions~33--35 used by SRS-BF and \gls{cdbf} do not exist in earlier versions, and their M-Plane support first appears in M-Plane R005-v22.00~\cite{oran_mp}. The O-DU describes the \gls{srs} allocation via C-Plane Section Type~12 (Clause~7.4.14), and the O-RU estimates and stores the channel locally, computing downlink or uplink weights when Section Type~5 scheduling arrives. The O-RU can return summarized channel information in Section Type~6, which here runs from O-RU to O-DU, opposite to its \gls{cibf} use (Clause~7.2.12 and Table~7.3.1-1), or \gls{srs}-based \gls{rrm} measurements (Section Type~13, Clause~7.4.12) for scheduler pairing, keeping raw sounding off the fronthaul entirely.

\subsection{RRC Configuration of Reference Signals and CSI Reporting}
\label{sec:rrc_config}

Every 3GPP reference signal and feedback format is configured by the O-CU-CP through \gls{rrc} \glspl{ie}~\cite{3gpp38331}. This configuration layer controls what spatial information reaches the O-DU scheduler, how quickly it refreshes, and how much air-interface overhead it consumes. Table~\ref{tab:rrc_knobs} translates the main \gls{rrc} parameters into the signal-model quantities they govern.

\begin{table}[!t]
\centering
\caption{Key RRC parameters shaping beamforming, translated into the signal-model quantities they control~\cite{3gpp38331,3gpp38211,3gpp38214}.}
\label{tab:rrc_knobs}
\scriptsize
\setlength{\tabcolsep}{2.5pt}
\begin{tabular}{@{}>{\raggedright\arraybackslash}p{0.39\columnwidth}>{\raggedright\arraybackslash}p{0.31\columnwidth}>{\raggedright\arraybackslash}p{0.25\columnwidth}@{}}
\toprule
\textbf{Parameter (RRC IE)} & \textbf{Model quantity controlled} & \textbf{Standard values}\\
\midrule
\multicolumn{3}{@{}l}{\emph{\gls{csi-rs} and \gls{csi} reporting}}\\\addlinespace[1pt]
\code{nrofPorts} (\code{NZP-CSI-RS}) & Observed channel dimension $P$ & 1--32 ports per resource; 48/64/128 by aggregating 2--4 resources (Rel-19)\\
\code{codebookConfig} (\code{CSI-ReportConfig}) & Precoder resolution and port grid $(N_1,N_2)$ & Type~I/II; $(O_1,O_2)$ fixed by $(N_1,N_2)$\\
\code{reportQuantity} & Beam selection, \gls{pmi}, or beamformed \gls{cqi} & \code{cri-RSRP}, \code{cri-RI-PMI-CQI}, \code{cri-RI-CQI}\\
\code{reportFreqConfiguration} & Frequency granularity of feedback & Wideband or per subband\\
\code{reportConfigType} & Feedback freshness and trigger mode & Periodic, semi-persistent, aperiodic\\
\addlinespace[2pt]
\multicolumn{3}{@{}l}{\emph{\gls{srs}}}\\\addlinespace[1pt]
\code{resourceType}, period (\code{SRS-Resource}) & Age of reciprocity channel estimate & 1--2560 slots, or aperiodic\\
\code{nrofSRS-Ports}; \code{usage} & Sounded \gls{ue} antennas in $\hat{\mathbf{H}}_\mathrm{UL}$ & 1, 2, 4 ports (8 Rel-18); antenna switching\\
\code{transmissionComb}, cyclic shift & Orthogonal \glspl{ue} per \gls{srs} occasion & Comb-2/4 (comb-8 in Rel-17)\\
\addlinespace[2pt]
\multicolumn{3}{@{}l}{\emph{\gls{pdsch} and \gls{dmrs}}}\\\addlinespace[1pt]
\code{dmrs-Type}, \code{maxLength} (\code{DMRS-DownlinkConfig}) & Orthogonal layers per resource (\gls{mumimo} rank) & 4/8 (Type~1), 6/12 (Type~2); 16/24 Rel-18\\
\code{dmrs-AdditionalPosition} & Time-domain tracking vs.\ pilot overhead & 0--3 additional symbols\\
\code{prb-BundlingType} (\code{PDSCH-Config}) & Bandwidth with constant $\mathbf{W}$ (\gls{prg}) & 2 or 4 \glspl{prb}, or wideband\\
\code{tci-StatesToAddModList} & Pool of selectable beam states & Up to 128 states\\
\bottomrule
\end{tabular}
\end{table}

Instantiating Table~\ref{tab:rrc_knobs} for our two running examples illustrates how \gls{rrc} choices shape downstream operation. In \emph{Example~A} (64T64R reciprocity \gls{mumimo}), the network configures periodic \gls{srs} every 5~slots (2.5~ms at 30~kHz \gls{scs}) with comb-4 and antenna switching, tracking pedestrian mobility cleanly (whereas a 160-slot, 80~ms period saves uplink overhead at the cost of slower tracking). It pairs this with non-\gls{pmi} reporting (\code{cri-RI-CQI}) on beamformed \gls{csi-rs} and double-symbol Type~2 \gls{dmrs} (up to 12 orthogonal ports) to accommodate 8 co-scheduled layers. In \emph{Example~B} (4T4R Category-A codebook cell), the network configures a 4-port \gls{nzp} \gls{csi-rs} with Type~I single-panel \code{cri-RI-PMI-CQI} reporting, single-symbol Type~1 \gls{dmrs} (up to 4 orthogonal ports), and a 2- or 4-\gls{prb} bundling size.

\section{Computing and Delivering the Precoder}
\label{sec:oran_bf}

This section traces how the O-DU turns acquired channel knowledge into precoding weights and delivers them across the Open Fronthaul through \gls{oran}'s standardized beamforming methods.

\subsection{Computing the Precoder at the \texorpdfstring{O-DU}{O-DU}}
\label{sec:du_precoder}

Turning channel estimates into transmit weights involves four sequential steps inside the O-DU scheduler and high-\gls{phy}: linear precoder synthesis, per-antenna power normalization, \gls{mumimo} user pairing, and frequency-granularity selection.

Given an estimated multi-user channel matrix $\tilde{\mathbf{H}}[k]$ (e.g., transposed from calibrated \gls{srs}), the O-DU computes a linear precoder using \gls{mrt}, \gls{zf}, or \gls{rzf} (\gls{mmse}) formulations~\cite{bjornson_book,marzetta}:
\begin{align}
\text{MRT:} \quad & \mathbf{W}[k] = \tilde{\mathbf{H}}^\mathrm{H}[k], \\
\text{ZF:} \quad & \mathbf{W}[k] = \tilde{\mathbf{H}}^\mathrm{H}[k]\big(\tilde{\mathbf{H}}[k]\tilde{\mathbf{H}}^\mathrm{H}[k]\big)^{-1}, \\
\text{RZF/MMSE:} \quad & \mathbf{W}[k] = \tilde{\mathbf{H}}^\mathrm{H}[k]\big(\tilde{\mathbf{H}}[k]\tilde{\mathbf{H}}^\mathrm{H}[k] + \alpha\mathbf{I}\big)^{-1},
\end{align}
where $\alpha > 0$ balances interference nulling against noise enhancement.

Next, the precoder must respect hardware amplifier limits. Under unit-power symbols ($\mathbb{E}[\mathbf{s}[k]\mathbf{s}^\mathrm{H}[k]]=\mathbf{I}_L$) and total transmit power $P_\mathrm{tx}$ divided equally across $N_\mathrm{SC}$ active subcarriers, textbook analyses apply a sum-power normalization $\mathbf{W}[k]\leftarrow\sqrt{P_\mathrm{tx}/N_\mathrm{SC}}\,\mathbf{W}[k]/\|\mathbf{W}[k]\|_{\mathrm{F}}$. In real radios, each antenna chain has an independent power amplifier capped at $P_\mathrm{tx}/(N_\mathrm{ant}N_\mathrm{SC})$ per subcarrier, which sum-power-normalized \gls{zf} can exceed on specific elements. Practical implementations either rescale by the peak row norm, $\mathbf{W}[k]\leftarrow\sqrt{P_\mathrm{tx}/(N_\mathrm{ant}N_\mathrm{SC})}\,\mathbf{W}[k]/\max_m\|[\mathbf{W}[k]]_{m,:}\|$, forfeiting some aggregate power, or optimize directly under per-antenna power constraints~\cite{yu_lan_pap}.

Finally, the O-DU \gls{mac} scheduler governs three operational levers that dominate realized gain: \emph{user pairing} (selecting co-scheduled users with low channel correlation), \emph{\gls{prb} bundling} (setting the \gls{prg} width over which $\mathbf{W}$ stays constant per TS~38.214 Clause~5.1.2.3~\cite{3gpp38214}), and \emph{\gls{csi} aging} (dropping stale users from \gls{mumimo} groups, or predicting $\tilde{\mathbf{H}}[k]$ forward over the reporting and processing delay~\cite{truong_aging}). None of these algorithms is standardized; the closest hook is the Release~18 Enhanced Type~II codebook for predicted \gls{pmi} (TS~38.214 Clause~5.2.2.2.10), in which the \gls{ue} itself reports precoders for several future time instances~\cite{3gpp38214r18}. 3GPP fixes the input pilots and output constraints (layers, \gls{dmrs} ports, bundling), while \gls{oran} fixes how the resulting weights traverse the fronthaul, leaving algorithmic design completely open.

\subsection{From Channel Knowledge to an O-RAN Beamforming Method}
\label{sec:method_matrix}

Open Fronthaul beamforming methods are organized along two axes: which node computes $\mathbf{W}$ (O-DU versus O-RU) and what representation crosses the fronthaul. \gls{oran} \gls{cus} R005-v22.00 defines seven methods~\cite{oran_cus}: \gls{pdbf}, \gls{wdbf}, \gls{abbf}, \gls{cibf}, \gls{dmrs}-based beamforming (DMRS-BF), SRS-BF, and \gls{cdbf}. Table~\ref{tab:method_matrix} maps each 3GPP channel-acquisition path from Section~\ref{sec:acq} to the corresponding \gls{oran} method and radio category.

\begin{table}[!t]
\centering
\caption{Mapping from 3GPP channel acquisition to O-RAN beamforming methods (typical pairings)~\cite{oran_cus}.}
\label{tab:method_matrix}
\scriptsize
\setlength{\tabcolsep}{2.8pt}
\begin{tabular}{@{}>{\raggedright\arraybackslash}p{0.26\columnwidth}>{\raggedright\arraybackslash}p{0.20\columnwidth}>{\raggedright\arraybackslash}p{0.39\columnwidth}c@{}}
\toprule
\textbf{Channel knowledge} & \textbf{$\mathbf{W}$ computed by} & \textbf{Fronthaul signaling to O-RU} & \textbf{Cat.}\\
\midrule
\gls{ssb}/\gls{csi-rs} sweep; \gls{cri}, L1-\gls{rsrp} & O-DU selects beam & \gls{pdbf}: \texttt{beamId} into M-Plane beam table & A/B\\
\gls{ssb}/\gls{csi-rs} sweep (time-domain beams) & O-DU sets attributes; O-RU synthesizes & \gls{abbf}: beam attributes per \texttt{beamId} in Sec.\ Ext.~2 (Sec.\ Type~1/3) & A/B\\
Type~I \gls{pmi} & O-DU (lookup) & Precoded \gls{iq} (Fig.~\ref{fig:fapi_precoding}(a)), or over \texttt{beamId} ports (b) & A\\
Type~I/II \gls{pmi} & O-RU from indices & \gls{cdbf}: codebook indices in Sec.\ Ext.~35 (Sec.\ Type~5), mapped via \texttt{p2aBeamId} & B\\
Type~II / Enh.\ Type~II \gls{pmi} & O-DU & \gls{wdbf}: weights in Sec.\ Ext.~1/11, reusable via \texttt{beamId} & B\\
\gls{srs} (reciprocity) & O-DU & \gls{wdbf} (raw \gls{srs} forwarded on \gls{srs} \glspl{eaxc}) & B\\
\gls{srs} (reciprocity) & O-RU & SRS-BF: \gls{srs} in Sec.\ Type~12; sched.\ in Sec.\ Type~5, optional CI/RRM in Sec.\ Types~6/13 & B\\
Channel info at O-DU & O-RU & \gls{cibf}: channel info sent to O-RU (Sec.\ Type~6; sched.\ in Sec.\ Type~5) & B\\
\gls{pusch} \gls{dmrs} (uplink) & O-RU & DMRS-BF (equalized or non-equalized), enabled via M-Plane; user groups in Sec.\ Type~5 with \gls{dmrs} config.\ in Sec.\ Ext.~24, \gls{sinr} returned in Sec.\ Type~9 (equalized) & B\\
\bottomrule
\end{tabular}
\end{table}

Table~\ref{tab:method_matrix} answers the first architectural question for any algorithm designer: given an algorithm's output, which interface carries it? Beam-selection algorithms require only \texttt{beamId} signaling (\gls{pdbf}) and work with either radio category. Dynamic precoders computed in the O-DU require either Category~A (paying U-Plane bandwidth for $P$ ports) or Category~B with \gls{wdbf} (paying C-Plane bandwidth for weights, quantified in Section~\ref{sec:cplane_cost}).

The remaining methods shift weight generation into the O-RU to reduce C-Plane load. In \gls{abbf}, the O-DU signals geometric beam attributes (azimuth, elevation, and beamwidth) rather than weights. In \gls{cdbf} (added in \gls{cus} R005-v22.00), the O-DU sends compact per-layer codebook indices in C-Plane Section Extension~35 (with Section Type~5), and the O-RU reconstructs $\mathbf{W}=\mathbf{W}_\mathrm{DB}\mathbf{W}_\mathrm{PM}$ (denoted $\mathbf{W}_\mathrm{p2a}\mathbf{W}_\mathrm{cb}$ in \gls{oran} \gls{cus}) using a port-to-antenna beam identifier (\texttt{p2aBeamId}) that reuses \gls{csi-rs} port beams~\cite{oran_cus}, directly implementing Eq.~\eqref{eq:factorization}. In \gls{cibf}, SRS-BF, and DMRS-BF, the O-RU computes weights internally from channel information, local \gls{srs}, or uplink \gls{dmrs}. Moving precoder synthesis into the O-RU cuts fronthaul signaling at the price of placing the algorithm inside O-RU vendor firmware, outside the reach of third-party O-DU developers.

In \gls{fr2} hybrid radios, analog hardware adds one further constraint: each \gls{rf} chain can drive only one analog beam (\texttt{beamId}) per \gls{ofdm} symbol. Serving users in distinct angular directions therefore requires time-division multiplexing across symbols unless multiple digital chains steer separate sub-arrays simultaneously. Returning to our running examples, Example~A follows the \gls{wdbf} reciprocity row of Table~\ref{tab:method_matrix}, while Example~B follows the Category-A Type~I row. Sections~\ref{sec:predef_bf} and~\ref{sec:weight_bf} detail \gls{pdbf} and \gls{wdbf}, which dominate commercial deployments.

\subsection{Beam Management and Predefined Beams}
\label{sec:predef_bf}

3GPP defines no explicit beam object. It standardizes reference-signal resources, reports on them, and \gls{qcl} assertions that two transmissions share a spatial filter; whatever weights the \gls{gnb} applies to a resource are its beam~\cite{3gpp38214}. Beam management selects from a finite pool of such beams in three sweeps, labeled P1--P3 in TR~38.802~\cite{3gpp38802}. In \emph{P1}, the \gls{gnb} sweeps \glspl{ssb} (up to 4 or 8 per burst in \gls{fr1} and 64 in \gls{fr2}~\cite{3gpp38213}) and the \gls{ue} picks the strongest during initial access. In \emph{P2}, narrower \gls{csi-rs} resources refine the transmit beam within that \gls{ssb}, and the \gls{ue} reports its preferred \gls{cri} with L1-\gls{rsrp}~\cite{3gpp38214}. In \emph{P3}, a \gls{csi-rs} resource set with \texttt{repetition} set to \texttt{on} holds the transmit beam fixed while the \gls{ue} sweeps its receive beams, which matters for \gls{fr2} handsets and is commonly skipped in \gls{fr1}. In \gls{oran}, \gls{pdbf} realizes that pool as a static beam table stored inside the O-RU~\cite{oran_cus,oran_mp}. Each entry is indexed by a 15-bit \texttt{beamId} (\texttt{beamId}=0 denotes no beamforming) mapping to preconfigured complex weights, element mappings, and optional calibration terms. At runtime, the O-DU signals only the compact \texttt{beamId}, keeping C-Plane overhead minimal and switching deterministic.

\subsubsection{M-Plane Provisioning}
The beam table is loaded over the M-Plane before cell activation~\cite{oran_mp}. Complex weight tables are transferred as vendor configuration files via M-Plane file management and activated through dedicated \gls{netconf} \glspl{rpc} (\code{activate-beamforming-config}, with tilt offsets adjusted via \code{modify-predefined-beam-tilt-offset}). The companion \code{o-ran-beamforming} \gls{yang} model is read-only: the O-RU uses it to advertise each beam's identifier (\code{beam-id}), coarse or fine type, and simultaneous-transmission group (\code{beam-group-id}), while amplitude and phase compensation parameters appear in \code{o-ran-uplane-conf}. Coarse/fine typing and beam groups support hierarchical layouts (such as coarse azimuth sectors subdivided into fine elevation beams) that the O-DU scheduler can exploit without knowing raw weights.

\subsubsection{C-Plane Operation}
At transmission time, the O-DU embeds \texttt{beamId} inside C-Plane Section Control messages (\gls{ecpri} message type~2, Section Types~1 and~3) alongside frame/symbol timing, \gls{prb} ranges, and numerology~\cite{oran_cus}. In a Category-B O-RU, the radio multiplies incoming layer-domain U-Plane symbols by the indexed weight matrix with symbol-level determinism. The O-DU can switch \texttt{beamId} across slots or subbands for mobility tracking without M-Plane interaction. Mapping \gls{ssb} and \gls{csi-rs} resources to specific \texttt{beamId}s lets the O-DU run the P1--P3 sweeps.

After discovery, the O-DU tells the \gls{ue} which beam serves it through \gls{tci} states. Each state ties a \gls{pdcch} or \gls{pdsch} to a source \gls{ssb} or \gls{csi-rs} through \gls{qcl}-Type~D (spatial receive parameter), telling the \gls{ue} which receive beam to apply~\cite{3gpp38214}. The network configures up to 128 states via \gls{rrc}, activates a subset via a \gls{mac} control element, and selects one per grant in \gls{dci}, respecting the \gls{ue}'s beam-switch gap (\code{timeDurationForQCL})~\cite{3gpp38214,3gpp38321,3gpp38331}; the Release~17 unified \gls{tci} updates \gls{dl} and \gls{ul} beams with one indication. With predefined beams, a \gls{tci}-state switch in the O-DU scheduler therefore becomes a \texttt{beamId} change on the C-Plane. Dynamic precoding needs no such indication: the \gls{tci} state only ties the \gls{pdsch} to a tracking \gls{csi-rs} for timing and Doppler (\gls{qcl}-Type~A), and the \gls{ue} follows the slot-by-slot precoder through its precoded \gls{dmrs}. When blockage breaks the serving beam, \gls{bfr} lets the \gls{ue} name a candidate \gls{ssb} or \gls{csi-rs} on a dedicated \gls{prach} preamble~\cite{3gpp38213,3gpp38321}, so every candidate beam must already be realizable, e.g., stored in the O-RU beam table.

\subsection{Weight-Based Beamforming}
\label{sec:weight_bf}

\gls{wdbf} provides full per-user, per-\gls{prb}, and per-symbol spatial adaptation in Category-B O-RUs~\cite{oran_cus}. Rather than selecting from a static table, the O-DU computes explicit coefficients of $\mathbf{W}[k]$ and delivers them dynamically across the Open Fronthaul.

\subsubsection{Provisioning and Signaling of Weights}
The O-DU delivers weights to a Category-B O-RU through two real-time mechanisms~\cite{oran_cus}. First, in \emph{inline delivery}, coefficients travel inside C-Plane Section Extension~1 (for single sections) or Section Extension~11 (for \gls{prb} bundles), enabling slot-by-slot updates at higher C-Plane load. Second, in \emph{\texttt{beamId} reuse}, weights delivered once in Section Extension~1 or~11 are bound inside the O-RU to a \texttt{beamId} from the same identifier space as predefined beams. Subsequent slots invoke that \texttt{beamId} without resending coefficients, reducing C-Plane traffic when channels remain coherent across multiple slots. Static weight sets may also be preloaded via the M-Plane file mechanism~\cite{oran_mp}. Regardless of delivery path, C-Plane signaling operates per section, and the O-RU applies weights on exact \gls{ptp}-aligned \gls{ofdm} symbol boundaries.

\subsubsection{Weight Compression and Application}
To curb C-Plane overhead, weights are transported in compressed form using \code{bfwCompMeth} and \code{bfwIqWidth}~\cite{oran_cus}. \gls{oran} supports \gls{bfp}, block scaling, $\mu$-law, and two \emph{beamspace compression} modes that exploit spatial sparsity across large arrays. Both wideband and per-\gls{prb} frequency-selective weights are supported; Section~\ref{sec:cplane_cost} quantifies their bandwidth cost.

Inside the O-RU, a beamforming engine implemented in a \gls{fpga}, \gls{asic}, or \gls{dsp} decompresses the weights and performs complex matrix multiplication on every scheduled resource element. This expands layer-domain \gls{iq} streams into antenna-domain signals before \gls{ifft} processing, cyclic prefix insertion, and digital up-conversion. To preserve \gls{mumimo} null depth, the O-RU maintains internal reciprocity calibration and applies seamless weight transitions across symbol boundaries.

\section{Uplink Beamforming and Spatial Combining}
\label{sec:uplink}

This section examines uplink \gls{mimo} transmission and receive spatial combining across Split~7-2x to show how uplink processing mirrors downlink precoding while introducing O-RU-autonomous combining via \gls{dmrs}-based beamforming.

For an uplink transmission carrying $L_\mathrm{UL}$ spatial layers on subcarrier $k$, the O-RU receives
\begin{equation}
\label{eq:ul_sigmodel}
\mathbf{y}_\mathrm{UL}[k] = \mathbf{H}_\mathrm{UL}[k]\mathbf{W}_\mathrm{UL}[k]\mathbf{s}_\mathrm{UL}[k] + \mathbf{n}_\mathrm{UL}[k],
\end{equation}
where $\mathbf{W}_\mathrm{UL}[k]$ is the \gls{ue} transmit precoder and $\mathbf{H}_\mathrm{UL}[k]$ is the uplink channel across the $N_\mathrm{ant}$ receive chains. After \gls{adc} digitization, digital front-end filtering, cyclic prefix removal, and \gls{fft}, the base station estimates the effective uplink channel from uplink \gls{dmrs}, applies a receive combining matrix $\mathbf{G}[k]\in\mathbb{C}^{L_\mathrm{UL}\times N_\mathrm{ant}}$ to form $\hat{\mathbf{s}}_\mathrm{UL}[k]=\mathbf{G}[k]\mathbf{y}_\mathrm{UL}[k]$ (or, when combining is non-equalized, forwards combined layer streams for O-DU \gls{dmrs} estimation and equalization), followed by demapping and \gls{ldpc} decoding.

Across Split~7-2x, spatial combining $\mathbf{G}[k]$ can live in three architectural placements. First, in Category-A radios (such as Example~B), the O-RU forwards $P$ uncombined port-domain streams to the O-DU, which performs joint \gls{mmse} combining and decoding. Second, in Category-B radios under O-DU-controlled uplink \gls{wdbf} or \gls{pdbf}, the O-DU delivers uplink receive weights via C-Plane, and the O-RU combines $N_\mathrm{ant}$ chains down to $L_\mathrm{UL}$ layer streams. Third, in Category-B radios supporting DMRS-BF (Section~\ref{sec:dmrs_bf}), the O-RU estimates the uplink channel locally from \gls{pusch} \gls{dmrs} and computes $\mathbf{G}[k]$ autonomously without C-Plane weights.

\subsection{Uplink MIMO Transmission}
\label{sec:ul_mimo}

3GPP \gls{nr} defines two uplink \gls{mimo} modes that mirror downlink operation with endpoint roles reversed~\cite{3gpp38214}. In \emph{codebook-based} \gls{pusch} transmission (TS~38.214 Clause~6.1.1.1), the \gls{gnb} measures uplink \gls{srs}, chooses a standardized uplink precoder, and signals it to the \gls{ue} in the scheduling \gls{dci} via a \gls{tpmi} and rank indicator. In \emph{non-codebook-based} transmission (Clause~6.1.1.2), the \gls{ue} derives candidate precoders from downlink measurements using reverse reciprocity and applies them to separate \gls{srs} resources; the \gls{gnb} selects the preferred resources via the \gls{sri} in \gls{dci}. Uplink transmit beam direction is governed by spatial-relation signaling (\code{spatialRelationInfo}) and, from Release~17, by the unified \gls{tci} framework~\cite{3gpp38214,3gpp38331}. Both modes terminate inside the O-DU scheduler, so their Open Fronthaul footprint is limited to uplink U-Plane streams and Category-B combining.

\subsection{Uplink DMRS-Based Beamforming (DMRS-BF)}
\label{sec:dmrs_bf}

Despite its name, \gls{oran} DMRS-BF, added in \gls{cus} v16.00 (Clause~12.6), is distinct from downlink \gls{dmrs} precoder inheritance (Section~\ref{sec:pilots}). Defined exclusively for \gls{nr} \gls{pusch} in Category-B O-RUs under Split~7-2x, DMRS-BF lets the O-RU estimate the uplink channel directly from standard uplink \gls{dmrs} (TS~38.211 Clause~6.4.1.1~\cite{3gpp38211}), compute combining weights locally, and forward combined layer-domain streams to the O-DU~\cite{oran_cus}. The feature is completely transparent to the \gls{ue}, which transmits standard \gls{pusch} and uplink \gls{dmrs}. Industry documentation sometimes refers to this feature family as Category-B \gls{ulpi}, labeling equalized and non-equalized modes as ULPI-A and ULPI-B; the normative \gls{oran} specification uses only DMRS-BF terminology~\cite{oran_cus}.

The primary benefit is uplink fronthaul reduction without C-Plane weight traffic. Combining $N_\mathrm{ant}$ \gls{txru} signals into $L_\mathrm{UL}$ layers reduces uplink U-Plane traffic by $N_\mathrm{ant}/L_\mathrm{UL}$. In Example~A (64T64R serving 8 uplink layers), DMRS-BF cuts uplink \gls{pusch} transport by $8\times$, matching the downlink Category-B savings while keeping \gls{csi} and combining weights off the fronthaul. In Example~B (4T4R Category~A), DMRS-BF is not used; all four antenna streams travel directly to the O-DU. To preserve vendor differentiation, \gls{oran} deliberately leaves the O-RU's channel estimation and combining algorithms (such as \gls{mmse} or interference-rejection combining) unstandardized.

\subsubsection{DMRS-BF-NEQ vs.\ DMRS-BF-EQ}
\gls{oran} \gls{cus} Clause~12.6 defines two DMRS-BF variants distinguished by where uplink equalization occurs~\cite{oran_cus}:
\begin{itemize}
    \item \textbf{DMRS-BF-NEQ (non-equalized):} The O-RU performs spatial combining only, preserving frequency-selective channel effects on the forwarded layer streams. The O-DU retains responsibility for uplink channel estimation, equalization, and decoding.
    \item \textbf{DMRS-BF-EQ (equalized):} The O-RU performs both spatial combining and per-layer equalization, sending near-demodulation-ready symbols to the O-DU. Because the O-DU no longer sees the raw channel, the O-RU reports per-layer post-equalization \gls{sinr} back to the O-DU via C-Plane Section Type~9 (Clause~7.4.11; also added in v16.00) so uplink link adaptation remains accurate~\cite{oran_cus}.
\end{itemize}
DMRS-BF-EQ minimizes O-DU compute and fronthaul distortion at the cost of higher O-RU digital complexity.

\subsubsection{Configuration and Runtime Behavior}
During initialization, the O-RU advertises DMRS-BF capability through the M-Plane \code{o-ran-beamforming} \gls{yang} model (features \code{DMRS-BF-EQ} and \code{DMRS-BF-NEQ} and container \code{dmrs-bf-general-capabilities})~\cite{oran_mp,oran_cus}. The O-DU enables the chosen variant per uplink endpoint over the M-Plane. At runtime, the O-RU executes DMRS-BF autonomously using the standard per-allocation C-Plane scheduling sections (with optional Section Extensions~25 and~28 for symbol reordering and \gls{sinr} reporting resolution), exchanging no beamforming weights or channel estimates over the fronthaul and leaving 3GPP scheduling and \gls{harq} unchanged.

\section{What It Costs: Fronthaul Bandwidth and Timing}
\label{sec:cost}

This section quantifies the Open Fronthaul user-plane, compression, control-plane weight, uplink sounding, and delay budgets to show how transport limits bound achievable beamforming update rates in deployed cells.

\subsection{User-Plane and Uplink Sounding Bandwidth}
\label{sec:fronthaul_bw}

Under Split~7-2x, Ethernet fronthaul must deliver \gls{iq} samples at radio symbol deadlines rather than best-effort compute speed~\cite{park_fronthaul,checko_cloudran}. Across both radio categories, the uncompressed per-direction U-Plane data rate scales linearly with the number of active \gls{eaxc} streams $N_\mathrm{streams}$:
\begin{equation}
\label{eq:fh_rate}
R_\mathrm{FH} = N_\mathrm{streams} \times N_\mathrm{SC} \times 2 \times B_\mathrm{IQ} \times f_s,
\end{equation}
where $N_\mathrm{SC}$ is the occupied subcarrier count per symbol, $B_\mathrm{IQ}$ is the bit width per I or Q component, and $f_s$ is the \gls{ofdm} symbol rate. In Category~A, $N_\mathrm{streams}=P$ (port-domain streams); in Category~B, $N_\mathrm{streams}=L$ (layer-domain streams) for \gls{pdsch}/\gls{pusch}.

Consider our running-example carrier: 100~MHz bandwidth at 30~kHz \gls{scs} (3GPP numerology $\mu=1$). Per TS~38.104 Table~5.3.2-1, this carrier holds $N_\mathrm{RB}=273$ \glspl{prb}, or $N_\mathrm{SC}=273\times 12=3276$ subcarriers, at $f_s=2\text{ slots/ms}\times 14\text{ symbols/slot}=28\,000$~symbols/s~\cite{3gpp38104,3gpp38211}. With uncompressed 16-bit \gls{iq}, Eq.~\eqref{eq:fh_rate} gives
\begin{equation}
\label{eq:fh_per_stream}
\begin{aligned}
R_\mathrm{FH} &\approx N_\mathrm{streams} \times 3276 \times 2 \times 16 \times 28\,000\\
&\approx N_\mathrm{streams} \times 2.94~\text{Gbps}.
\end{aligned}
\end{equation}
Because Ethernet is full duplex, the binding limit is the per-direction peak rate during active symbols (a \gls{tdd} duty cycle lowers average load, not instantaneous peak rate during delay-managed bursts).

Table~\ref{tab:fronthaul_bw} lists per-direction payload rates (excluding Ethernet/\gls{ecpri} headers and the roughly 4\% \gls{bfp} exponent overhead) across representative configurations. Example~B (4T4R Category~A) requires 11.7~Gbps uncompressed, fitting on a 25~GbE link. By contrast, a 64T64R Category-A radio requires 188~Gbps per direction (106~Gbps even at 9-bit \gls{bfp}), exceeding a single 100~GbE interface and explaining why 64T64R deployments adopt Category~B. Carrying 8 spatial layers in Example~A cuts downlink U-Plane traffic to 23.5~Gbps uncompressed (13.2~Gbps at 9-bit \gls{bfp}, or 5.9~Gbps with 256-\gls{qam} \gls{modcomp}).

Table~\ref{tab:fronthaul_bw} also quantifies the Category-B uplink \gls{srs} exception from Section~\ref{sec:srs_bypass} (using the full 273-\gls{prb} carrier bound; 3GPP TS~38.211 caps \gls{srs} bandwidth to multiples of 4~\glspl{prb}, i.e., 272~\glspl{prb}, reducing these rates by $<0.4\%$). Forwarding a raw 64-chain \gls{srs} symbol in one symbol duration creates a 106~Gbps peak (9-bit \gls{bfp}), identical to Category~A. Declaring the \gls{srs} \glspl{eaxc} non-delay-managed and spreading that symbol across four symbol durations (16 streams per symbol) flattens the peak to 26.4~Gbps, which still exceeds a single 25~GbE link; with eight overlapping uplink \gls{pusch} layers (13.2~Gbps) the burst reaches about 40~Gbps, so Example~A needs 2$\times$25~GbE or a 50/100~GbE fronthaul.

\begin{table}[t]
\centering
\caption{Approximate per-direction Open Fronthaul payload rates in Gbps (100~MHz, 30~kHz SCS, 273~PRBs, excluding Ethernet/eCPRI headers and $\sim$4\% BFP exponent overhead) for 16-bit uncompressed, 9-bit BFP, and 4-bit \acrshort{modcomp} (256-QAM; downlink Category-B layers only).}
\label{tab:fronthaul_bw}
\scriptsize
\setlength{\tabcolsep}{3.0pt}
\begin{tabular}{@{}llcccc@{}}
\toprule
\textbf{Configuration} & \textbf{Cat.} & \textbf{Streams} & \shortstack{\textbf{Uncomp.}\\\textbf{(16b)}} & \shortstack{\textbf{\gls{bfp}}\\\textbf{(9b)}} & \shortstack{\textbf{\acrshort{modcomp}}\\\textbf{(4b)}}\\
\midrule
4T4R (Example~B, DL/UL) & A & 4 ports & 11.7 & 6.6 & --\\
32T32R (DL/UL) & A & 32 ports & 93.9 & 52.8 & --\\
64T64R (DL/UL) & A & 64 ports & 188 & 106 & --\\
64T64R (Example~A, DL) & B & 8 layers & 23.5 & 13.2 & 5.9\\
64T64R (DL, high rank) & B & 16 layers & 47.0 & 26.4 & 11.7\\
\midrule
64T64R UL raw \gls{srs} (1-sym) & B & 64 chains & 188 & 106 & --\\
64T64R UL raw \gls{srs} (4-sym) & B & 16 chains/sym & 47.0 & 26.4 & --\\
\bottomrule
\end{tabular}
\end{table}

\subsection{IQ and Weight Compression}
\label{sec:iq_compression}

\gls{iq} compression reduces fronthaul payload sizes while preserving radio fidelity~\cite{oran_cus,park_fronthaul}. The Open Fronthaul defines a modular framework selectable per section: user-data compression parameters travel in U-Plane headers (\code{udCompHdr}, with per-\gls{prb} \code{udCompParam}), while beamforming-weight compression travels in C-Plane Section Extension~1 or~11 (\code{bfwCompHdr} and \code{bfwCompParam})~\cite{oran_cus}. Table~\ref{tab:compression} summarizes the standardized compression and payload-suppression modes. Moving from 16-bit uncompressed samples to 9-bit \gls{bfp} scales U-Plane payload by roughly $9/16 \approx 0.56\times$ (plus $\sim$4\% for the 1-byte \code{udCompParam} exponent field per \gls{prb}).

\begin{table}[!t]
\centering
\caption{Open Fronthaul compression and payload-suppression methods~\cite{oran_cus}.}
\label{tab:compression}
\footnotesize
\setlength{\tabcolsep}{3pt}
\begin{tabular}{@{}>{\raggedright\arraybackslash}p{0.25\columnwidth}>{\raggedright\arraybackslash}p{0.70\columnwidth}@{}}
\toprule
\textbf{Method} & \textbf{Operation}\\
\midrule
\gls{bfp} & Per \gls{prb} (12 complex samples): shared 4-bit exponent in \code{udCompParam} with reduced-width mantissas; primary deployment method\\
Block scaling & Per \gls{prb}: scaled samples with a shared 8-bit multiplicative scale factor\\
$\mu$-law & Per \gls{prb}: block bit shift plus piecewise-linear curve with fixed $\mu=8$ (compression parameter, distinct from \gls{nr} numerology) ($\approx$2:1 ratio)\\
\acrshort{modcomp} & Downlink only: transmits constellation indices instead of raw \gls{iq} samples\\
Selective \acrshort{re} sending & Paired with \gls{bfp} or \acrshort{modcomp} to omit unused resource elements\\
Section Type~0 & Announces idle \glspl{prb} for which no U-Plane payload is transmitted\\
Weight compression & \code{bfwCompMeth}: \gls{bfp}, block scaling, $\mu$-law, and beamspace types~I/II\\
\bottomrule
\end{tabular}
\end{table}

From a signal-processing perspective, compression injects quantization noise at a location fixed by the radio category. In Category~A, compression acts on the antenna-domain vector $\mathbf{x}[k]$ \emph{after} precoding. Its quantization error is therefore not shaped by $\mathbf{W}_\mathrm{PM}[k]$; when the O-RU maps ports one-to-one onto chains ($\mathbf{W}_\mathrm{DB}=\mathbf{I}$), it radiates isotropically into multi-user nulls and sets an interference floor, whereas a non-trivial $\mathbf{W}_\mathrm{DB}$ confines it to the port subspace. In Category~B, U-Plane compression acts on layer-domain symbols $\mathbf{s}[k]$ \emph{before} precoding, so data quantization noise rides along each user's beam, while separate C-Plane weight quantization perturbs the columns of $\mathbf{W}[k]$ and directly fills in nulls. Category~B also unlocks \gls{modcomp}, which requires the U-Plane to carry constellation points rather than precoded samples: it encodes each layer-domain symbol in 1--5 bits per I and Q (4 for 256-QAM versus 9 for \gls{bfp}) essentially losslessly, with the scale factors sent in C-Plane Section Extension~4 or~5~\cite{oran_cus}.

\subsection{The C-Plane Cost of Weights}
\label{sec:cplane_cost}

In Category-B \gls{wdbf}, inline C-Plane weight delivery bounds how frequently and how finely precoders can update. A frequency-selective weight matrix contains $N_\mathrm{ant}L$ complex coefficients per \gls{prb} or bundle. In Example~A ($N_\mathrm{ant}=64$, $L=8$, 273~\glspl{prb}) at 9-bit \gls{bfp}, one full per-\gls{prb} refresh costs (excluding \code{bfwCompParam} exponents and C-Plane section/extension headers)
\begin{equation}
\label{eq:cplane_bits}
B_\mathrm{W} \mathrel{=} 64 \times 8 \times 273 \times 2 \times 9 \approx 2.52~\text{Mbit}.
\end{equation}
Refreshing every slot at 30~kHz \gls{scs} (2\,000 slots/s) generates roughly 5.0~Gbps of slot-averaged C-Plane traffic, nearly 40\% of the compressed 13.2~Gbps layer-domain U-Plane itself. Bundling 8~\glspl{prb} via Section Extension~11 ($\lceil 273/8\rceil = 35$ bundles, or 323~kbit per refresh) and tying refreshes to 5-slot \gls{srs} occasions via \texttt{beamId} reuse cuts this average C-Plane load by $39\times$ to roughly 0.13~Gbps. Because C-Plane weights must burst inside the downlink advance window $\mathrm{T1a}_\mathrm{cp,dl}$ rather than spreading uniformly across a slot, the instantaneous refresh-slot burst rate is substantially higher (for example, 25.2~Gbps unbundled or 3.2~Gbps bundled if paced over 100~$\mu$s); 5-slot \texttt{beamId} reuse cuts average load rather than the single-slot refresh burst. Category-A cells such as Example~B incur zero C-Plane weight cost because precoding completes inside the O-DU.

Figure~\ref{fig:fh_scaling} plots these per-direction fronthaul rates across array sizes $N_\mathrm{ant}\in[4,128]$ against 25~GbE and 100~GbE link capacities (showing active-symbol peak rates for U-Plane and raw \gls{srs} alongside slot-averaged C-Plane weight rates). Category-A U-Plane traffic climbs linearly with $N_\mathrm{ant}$, crossing 100~GbE at 64 antennas even after 9-bit \gls{bfp}. Category-B holds 8-layer U-Plane traffic flat at 13.2~Gbps, shifting the scaling bottleneck to C-Plane weight refreshes and uplink raw-\gls{srs} bursts, both of which remain manageable with bundling, \texttt{beamId} reuse, and non-delay-managed \gls{srs} pacing.

\input{figures/fig_fh_scaling.tex}

\subsection{Timing and the Lifecycle of a Beamforming Decision}
\label{sec:lifecycle}

Bandwidth represents half of the fronthaul budget; timing represents the other half. At 30~kHz \gls{scs}, one slot lasts 0.5~ms and each \gls{ofdm} symbol lasts 35.7~$\mu$s. The Open Fronthaul delay-management model (CUS Clause~4.4.3 and Annex~B) enforces strict arrival windows relative to over-the-air symbol time~\cite{oran_cus}: downlink C-Plane and U-Plane messages must leave the O-DU within their respective advance windows $[\mathrm{T1a}_\mathrm{min}, \mathrm{T1a}_\mathrm{max}]$ (specifically $\mathrm{T1a}_\mathrm{min,cp,dl}$ for downlink C-Plane) so they reach the O-RU inside its reception and processing window $\mathrm{T2a}$ (typically $\mathrm{T2a}_\mathrm{min}\approx 100\,\mu$s), while uplink reception follows the O-RU transmit window $\mathrm{Ta3}$ and O-DU arrival window $\mathrm{Ta4}$ over a $\sim$100~$\mu$s one-way transport link. Channel estimation, \gls{mumimo} grouping, and precoder synthesis at the O-DU must finish inside the remaining compute slack between uplink \gls{srs} arrival and the next downlink C-Plane deadline.

Figure~\ref{fig:lifecycle} traces one complete decision cycle for \emph{Example~A} (64T64R Category-B \gls{tdd}, 30~kHz \gls{scs}, 8-layer reciprocity \gls{mumimo}) across five steps:
\begin{itemize}
    \item[\cnum{1}] \textbf{SRS request and raw capture (slot $n$, UL):} Ahead of uplink slot~$n$, the O-DU sends a C-Plane Section Type~1 message requesting \gls{srs} on dedicated \gls{srs} \glspl{eaxc} (Section~\ref{sec:srs_bypass}). Scheduled \glspl{ue} transmit orthogonal \gls{srs} resources; the O-RU runs \gls{fft} and returns raw per-chain samples (internally reciprocity-calibrated) to the O-DU.
    \item[\cnum{2}] \textbf{Estimation and precoder synthesis (slots $n{+}1$--$n{+}2$):} The O-DU estimates per-user uplink channels, updates \gls{mumimo} user pairing, and computes the joint \gls{zf} precoder $\mathbf{W}[k]$ within the compute budget ahead of downlink slot~$n{+}3$.
    \item[\cnum{3}] \textbf{Fronthaul delivery inside $\mathrm{T1a}$:} The O-DU transmits C-Plane Section Type~1 with compressed weights in Section Extension~1 or~11 (or a reused \texttt{beamId}), followed by \gls{bfp}-compressed layer-domain U-Plane \gls{iq}, both inside their $\mathrm{T1a}_\mathrm{max}$--$\mathrm{T1a}_\mathrm{min}$ advance windows.
    \item[\cnum{4}] \textbf{O-RU precoding and transmission ($\mathrm{T2a}$):} Within window $\mathrm{T2a}$, the O-RU decompresses weights and \gls{iq}, multiplies $\mathbf{W}[k]$ per resource element, performs \gls{ifft} and cyclic prefix insertion, and radiates slot~$n{+}3$ at the \gls{ptp}-aligned slot boundary.
    \item[\cnum{5}] \textbf{Demodulation and link adaptation (slot $n{+}3$, DL):} Each \gls{ue} estimates $\mathbf{H}_\mathrm{eff}[k]$ from precoded \gls{dmrs} and demodulates \gls{pdsch}. Uplink \gls{harq}-\gls{ack} and non-\gls{pmi} \gls{cqi} (measured on beamformed \gls{csi-rs}) close the link-adaptation loop, while the next \gls{srs} occasion (every 5~slots, or 2.5~ms) refreshes $\mathbf{W}[k]$.
\end{itemize}
\emph{Quantified budget.} The O-RAN Interoperability Test (IOT) delay sets for Category-B massive \gls{mimo} \gls{wdbf} bound both ends of the loop. In the tighter set, DS-W1, uplink U-Plane reaches the O-DU at most $\mathrm{Ta4}_\mathrm{max}=331~\mu$s after air time, and downlink C-Plane must leave $\mathrm{T1a}_\mathrm{min,cp,dl}=419~\mu$s before it (IOT Table~A.4.4-1)~\cite{oran_iot}. Because the IOT profiles carry \gls{srs} as non-delay-managed traffic, which has no reception window, applying $\mathrm{Ta4}_\mathrm{max}$ to \gls{srs} assumes the O-RU sends it within the normal uplink window; it is not a guaranteed bound. \gls{srs} in the last symbol of slot~$n$ therefore reaches the O-DU 795~$\mu$s after the start of slot~$n$ (295~$\mu$s into slot~$n{+}1$), after the 581--652~$\mu$s deadline for slot~$n{+}2$ (depending on whether \gls{pdsch} starts at symbol~0 or~2). Without \gls{srs} pacing, a two-slot loop needs the \gls{srs} no later than symbol~8 (TS~38.211 Clause~6.4.1.4.1)~\cite{3gpp38211} with \gls{pdsch} starting at symbol~2, leaving about 36~$\mu$s (still infeasible for symbol-0 \gls{pdsch}); slot~$n{+}3$ leaves 286--357~$\mu$s, or 46--117~$\mu$s under the longer-reach DS-W2. Adding the 4-symbol non-delay-managed \gls{srs} pacing of Section~\ref{sec:fronthaul_bw} extends arrival by three symbol durations ($\approx 107~\mu$s): this rules out the symbol-8 two-slot loop ($-71~\mu$s slack), leaves 179--250~$\mu$s for slot~$n{+}3$ under DS-W1, and squeezes DS-W2 to $-61$ to $+10~\mu$s, motivating O-RU-side SRS-BF (Section Type~12) on longer-reach links.

The precoder arithmetic itself is cheap. Per \gls{prb}, a $64\times 8$ \gls{zf} or \gls{rzf} precoder needs about 4k complex multiply-accumulates for the Gram matrix $\tilde{\mathbf{H}}\tilde{\mathbf{H}}^\mathrm{H}$, a few hundred for the $8\times 8$ Cholesky inverse, and 4k for $\tilde{\mathbf{H}}^\mathrm{H}(\cdot)^{-1}$: roughly 70~kflop, or 20~Mflop across 273 \glspl{prb} (half that with 2-\gls{prb} bundling), excluding \gls{srs} channel estimation, candidate-user pairing correlations, power scaling, and \gls{bfp} packing. Even the 36~$\mu$s case needs only about 0.6~Tflop/s, a handful of AVX-512 cores or a small share of a GPU, and the 0.3~ms of an $n{+}3$ loop needs under 0.1~Tflop/s. Delivering the weights also consumes the window: a per-\gls{prb} refresh (2.52~Mbit, Eq.~\eqref{eq:cplane_bits}) occupies about 100~$\mu$s of a 25~Gbps link, more than the entire 36~$\mu$s two-slot margin, whereas 8-\gls{prb} bundling cuts it to about 13~$\mu$s. Compute therefore does not set the loop length; the fronthaul delay windows (and any \gls{srs} pacing) do. Under the IOT delay sets, the reciprocity loop of Example~A closes in slot~$n{+}3$ unless unpaced \gls{srs} is placed early in slot~$n$; at 30~km/h that extra slot costs 1.8~dB of mean-age \gls{sir} (3.6~dB against an idealized last-symbol $n{+}2$ age, Fig.~\ref{fig:csi_aging}).

Under SRS-BF, steps~\cnum{1}--\cnum{3} simplify: raw \gls{srs} remains in the O-RU, and C-Plane carries only Section Type~12 sounding descriptors and Section Type~5 scheduling. With $\sim$100~$\mu$s one-way transport and sub-millisecond advance windows, the sounding-to-air loop spans only a few slots, favoring \gls{tdd} frame patterns with frequent uplink opportunities.

Contrasting \emph{Example~B} (4T4R Category-A codebook cell) highlights the architectural difference. In Example~B (Fig.~\ref{fig:lifecycle_typeI}), the O-DU broadcasts periodic 4-port \gls{csi-rs}, decodes the \gls{ue}'s Type~I \gls{pmi}/\gls{ri}/\gls{cqi} report from uplink U-Plane \gls{iq}, looks up the codebook precoder internally, and precodes \gls{pdsch} and \gls{dmrs} inside the O-DU. Only 4 port-domain U-Plane streams cross the fronthaul, with zero C-Plane weight traffic, no dedicated \gls{srs} \glspl{eaxc}, and no O-RU reciprocity calibration. A Category-B cell with Type~II feedback (Fig.~\ref{fig:lifecycle_typeII}) combines the two flows: the \gls{ue} returns $L_\mathrm{b}$-beam coefficients in a two-part \gls{uci} on \gls{pusch}~\cite{3gpp38214}, and the O-DU computes $\mathbf{W}[k]$ (expanding the 32-port precoder onto the $N_\mathrm{ant}$ chains using the known $\mathbf{W}_\mathrm{DB}$, or offloading via \gls{cdbf} Section Extension~35), and delivers weights and layer \gls{iq} in step~\cnum{4} across the same two-intermediate-slot Category-B \gls{wdbf} window (closing in slot~$n{+}\Delta{+}3$ under DS-W1).

\input{figures/fig_lifecycle_v3.tex}
\input{figures/fig_lifecycle_typeI.tex}
\input{figures/fig_lifecycle_typeII.tex}

\section{Implications for Algorithm Designers}
\label{sec:implications}

This section translates the protocol and fronthaul machinery into a design checklist, maps standardized versus open algorithmic insertion points (including the \gls{ric}), and outlines open systems problems toward 6G.

\subsection{A Constraints Checklist}
\label{sec:checklist}

Table~\ref{tab:checklist} contrasts common modeling assumptions in the \gls{mimo} literature against what a standard-compliant 3GPP/\gls{oran} system provides, together with typical operational values and Release~18/19 relaxations. None of these constraints prevents novel algorithm design; each reshapes the mathematical problem an algorithm must solve. Release~18 and~19 enhancements enter the \gls{oran} architecture through the exact same interface hooks: 24 orthogonal \gls{dmrs} ports expand layer \gls{eaxc} capacity, Doppler-domain reports enrich O-DU inputs without altering the fronthaul, and \gls{cjt} spreads one precoder across multiple O-RUs.

\begin{table*}[!t]
\centering
\caption{Constraints checklist mapping textbook MIMO assumptions to 3GPP Release~17 and O-RAN realities, typical figures (100~MHz, 30~kHz SCS), and Release~18/19 relaxations~\cite{3gpp38211r18,3gpp38214r18,3gpp38214r19,3gpp38843}.}
\label{tab:checklist}
\footnotesize
\setlength{\tabcolsep}{4pt}
\renewcommand{\arraystretch}{1.15}
\begin{tabular}{@{}>{\raggedright\arraybackslash}p{0.15\textwidth}>{\raggedright\arraybackslash}p{0.29\textwidth}>{\raggedright\arraybackslash}p{0.24\textwidth}>{\raggedright\arraybackslash}p{0.17\textwidth}c@{}}
\toprule
\textbf{Textbook assumption} & \textbf{Standard-compliant reality} & \textbf{Typical figures} & \textbf{Rel-18/19 update} & \textbf{Sec.}\\
\midrule
$\mathbf{H}$ known at transmitter & Quantized \gls{pmi} recommendations (feedback) or \gls{srs} over sounded \gls{ue} antennas (reciprocity) & $\le$32 \gls{csi-rs} ports; 1--4 \gls{srs} ports per \gls{ue} & 8-port \gls{srs}; Type~I up to 128 ports (Rel-19) & \ref{sec:acq}\\
Instantaneous channel knowledge & \gls{csi} ages by report or \gls{srs} period plus compute and fronthaul delay & \gls{srs} every 5~slots (2.5~ms) in Example~A; few-slot loop & Doppler-domain Enh.\ Type~II (predicted \gls{pmi}) & \ref{sec:lifecycle}\\
Unbounded co-scheduled layers & Orthogonal \gls{dmrs} ports cap layers per resource; \gls{dmrs} scrambling identity $n_\mathrm{SCID}$ adds a quasi-orthogonal group; $\le$8 layers/\gls{ue} & 8 (Type~1) or 12 (Type~2) double-symbol orthogonal ports & 16 / 24 orthogonal ports & \ref{sec:rrc_config}\\
Arbitrary per-subcarrier $\mathbf{W}[k]$ & Precoder constant over a \gls{prg}; weights sent per \gls{prb} or bundle & \gls{prg} of 2 or 4~\glspl{prb}, or wideband; Sec.\ Ext.~11 bundles & -- & \ref{sec:rrc_config}, \ref{sec:weight_bf}\\
Unquantized $\mathbf{W}$ and $\mathbf{x}$ & Codebook quantization plus compressed U-/C-Plane transport & 9-bit \gls{bfp} samples and weights & \acrshort{ai}/\acrshort{ml} \gls{csi} compression (study) & \ref{sec:codebook_bf}, \ref{sec:iq_compression}\\
Sum-power constraint & Per-chain power amplifiers cap each row norm; sum-power \gls{zf} can clip & Per-amplifier limit $P_\mathrm{tx}/(N_\mathrm{ant}N_\mathrm{SC})$ per subcarrier & -- & \ref{sec:du_precoder}\\
Complete \gls{csi} report delivery & Under \gls{uci} constraints, \gls{ue} omits Part~2 subband \gls{pmi} by priority while keeping Part~1 & TS~38.214 Table~5.2.3-1 priority order & -- & \ref{sec:codebook_bf}\\
Free per-slot weight updates & Each inline refresh consumes C-Plane bandwidth & $64\times 8$ per-\gls{prb} every slot: $\approx$5.0~Gbps avg; bundle~8, 5~slots: $\approx$0.13~Gbps avg (3.2~Gbps burst/100~$\mu$s) & -- & \ref{sec:cplane_cost}\\
Exact \gls{tdd} reciprocity & Holds only after O-RU transceiver calibration & $\mathrm{SIR}_{\mathrm{cal}}\approx$30.3~dB ($5^\circ$) or 20.7~dB ($15^\circ$), Fig.~\ref{fig:cal_sir} & -- & \ref{sec:calibration}\\
Single-box precoding & Split across O-DU and O-RU; U-Plane scales with $P$ (Cat-A) or $L$ (Cat-B) & 64T64R: 188~Gbps (Cat-A) vs.\ 23.5~Gbps (Cat-B, 8~layers), uncomp. & \gls{cjt} codebooks across \glspl{trp} & \ref{sec:cat_ab}, \ref{sec:fronthaul_bw}\\
Arbitrary on-demand beams & \texttt{beamId} into provisioned table, or weights delivered inside $\mathrm{T1a}$ & M-Plane beam table; sub-ms C-Plane advance window & -- & \ref{sec:predef_bf}\\
\gls{cqi} matches transmitted $\mathbf{W}$ & \gls{cqi} is conditioned on reported \gls{pmi}; deviations need link-adaptation offset; reciprocity uses \code{cri-RI-CQI} & Outer-loop \gls{bler} tracking in O-DU & -- & \ref{sec:codebook_bf}\\
\bottomrule
\end{tabular}
\end{table*}

\subsection{What Is Standardized and What Is Left Open}
\label{sec:std_open}

Table~\ref{tab:std_open} separates interface objects fixed by 3GPP and \gls{oran} from algorithmic decisions deliberately left open. The right-hand column defines where research innovations can plug into compliant hardware, and the radio category determines who controls each insertion point. In Category~B with \gls{wdbf}, precoder computation lives in the O-DU and can be replaced without modifying O-RU firmware. By contrast, \gls{cibf}, SRS-BF, and DMRS-BF place precoding or combining inside the O-RU. Beam-table geometry is operator-configurable over the M-Plane, while scheduling, user pairing, and \gls{csi} aging reside in the O-DU and can be guided in a vendor-neutral way via the \gls{ric}.

\begin{table}[!t]
\centering
\caption{Division between standardized interface objects and open implementation choices where new algorithms can enter.}
\label{tab:std_open}
\footnotesize
\setlength{\tabcolsep}{3pt}
\begin{tabular}{@{}>{\raggedright\arraybackslash}p{0.47\columnwidth}>{\raggedright\arraybackslash}p{0.47\columnwidth}@{}}
\toprule
\textbf{Standardized} & \textbf{Left to implementation}\\
\midrule
Reference-signal grids and \gls{rrc} parameters & Channel estimation algorithms\\
\gls{csi} report formats and codebooks & Precoder synthesis (\gls{mrt}, \gls{zf}, \gls{mmse}, neural)\\
\gls{tci}/\gls{qcl} beam indication & User pairing, \gls{mumimo} scheduling, \gls{csi} aging\\
Predicted-\gls{pmi} reports (Release~18) & \gls{gnb}-side channel prediction\\
C-Plane sections, \texttt{beamId}, extensions & Beam-table geometry (M-Plane provisioned)\\
\gls{iq} and weight compression formats & Per-section compression method and bit width\\
M-Plane calibration and DMRS-BF models & Calibration and O-RU-side \gls{cibf}/SRS-BF/\gls{cdbf}/DMRS-BF\\
E2 service models and A1 policies & xApp and rApp optimization logic\\
\bottomrule
\end{tabular}
\end{table}

\subsection{The RIC as an Insertion Point}
\label{sec:ric_beamforming}

\gls{oran} complements real-time O-DU scheduling with two programmable control layers hosted in the \gls{ric} (left side of Fig.~\ref{fig:oran_arch})~\cite{oran_arch,polese_oran}. The near-real-time \gls{ric} (Near-RT \gls{ric}) executes xApps on timescales of 10~ms to 1~s over the E2 interface~\cite{oran_e2gap}, while the non-real-time \gls{ric} (Non-RT \gls{ric}) executes rApps over seconds to minutes via A1 policies and O1 configuration~\cite{oran_a1,oran_o1}. A recent extension, still being developed and standardized, extends the control into the real-time domain (i.e., sub-10-ms, with a pre-specification E3 interface that supports data exposure in tens of $\mu$s~\cite{lacava2025dapps,feraudo2026bringing}).

Over E2, \gls{e2sm-rc} defines standardized control actions that xApps apply to O-DU functions~\cite{oran_e2sm_rc}. These include per-\gls{ue} and per-slice radio resource parameters (such as \gls{drx}, semi-persistent scheduling, and \gls{prb} quotas) and, starting in \gls{e2sm-rc} v7.00, massive-\gls{mimo} beamforming and \gls{gob} configuration policies (where \gls{gob} denotes a fixed discrete grid of predefined beams). Proposed beamforming xApps include preemptive beam switching before \gls{bfd} triggers, \gls{mumimo} grouping recommendations from historical \gls{csi}, mobility-adaptive \gls{srs}/\gls{csi-rs} periodicity tuning, and inter-cell beam coordination.

In a typical \gls{e2sm-rc} loop, the O-DU streams per-\gls{ue} beam quality and \gls{csi} telemetry to the Near-RT \gls{ric} via E2 subscriptions, and the xApp returns a control action. E2 supports four service types: REPORT, INSERT, CONTROL, and POLICY. A CONTROL action issues an imperative command that the O-DU applies and acknowledges (or rejects), whereas a POLICY installs a declarative rule executed autonomously by the O-DU. At shorter timescales, components of the scheduler or the beamforming chain can be exposed to dApps over the E3 interface, to embed programmable routines that extend default behaviors of the O-DU~\cite{elkael2026mac}.
At longer timescales, Non-RT \gls{ric} rApps mine traffic distributions and mobility traces to update beam tables, \gls{ssb} sweep patterns, or \gls{srs} periodicities, delivering intent to xApps over A1~\cite{oran_a1} or applying configuration directly to nodes over O1 (\gls{netconf}/\gls{yang})~\cite{oran_o1}.

These three layers operate as complementary timescales rather than competing controllers: the O-DU scheduler and dApps act per slot (0.5~ms), Near-RT \gls{ric} xApps adapt across tens to hundreds of milliseconds, and Non-RT \gls{ric} rApps optimize over minutes to hours. Every \gls{ric} decision still materializes through the same Open Fronthaul path of Section~\ref{sec:oran_bf}: an xApp beam or grouping update becomes a \gls{tci}-state or scheduling change at the O-DU, which translates into a \texttt{beamId} or weight update on the C-Plane.

\subsection{Open Problems}
\label{sec:open_problems}

Extending this systems-level view beyond Release~17/18 single-cell deployments highlights five open research and standardization challenges:
\begin{itemize}
    \item \textbf{Multi-TRP CJT and inter-RU phase calibration:} Release~18 standardizes \gls{cjt} codebooks across multiple \glspl{trp}~\cite{3gpp38214r18}. When those \glspl{trp} are separate O-RUs, a single precoder spans multiple Ethernet links, coupling spatial precoding to fronthaul topology and demanding phase coherence across radios beyond the per-O-RU calibration model of Section~\ref{sec:calibration}.
    \item \textbf{Split placement of \gls{ai}/\gls{ml} CSI models:} 3GPP TR~38.843 studies neural \gls{csi} compression, \gls{csi} prediction, and beam prediction~\cite{3gpp38843}. In a disaggregated \gls{gnb}, hosting the network-side decoder in the O-DU versus the O-RU changes both inference latency and whether latent \gls{csi} features or reconstructed weights cross the Open Fronthaul. A network-side channel predictor faces the same choice: its horizon must cover the full sounding-to-air delay of Section~\ref{sec:lifecycle}, and it runs in the O-DU under \gls{wdbf} but inside O-RU firmware under SRS-BF.
    \item \textbf{MIMO-aware energy saving:} Dynamically muting antenna branches, power amplifiers, or entire O-RUs via M-Plane and \gls{ric} control loops is a key sustainability lever. Coordinating sleep states without breaking \gls{ssb}/\gls{csi-rs} coverage or triggering frequent recalibration remains an open systems problem.
    \item \textbf{L1/L2-triggered mobility across Open Fronthaul:} Release~18 \gls{ltm} accelerates inter-cell beam switching by bypassing \gls{rrc} reconfiguration. Realizing fast \gls{tci}-state handoffs across distinct O-RUs requires synchronized beam-table provisioning and tight delay coordination across fronthaul endpoints.
    \item \textbf{6G evolution (upper mid-band, near-field arrays, standardized dApps, and sensing):} Emerging 6G deployments in upper mid-band (Frequency Range~3, FR3) and extremely large arrays push users into the radiative near field, where spherical wavefronts break planar Kronecker \gls{dft} codebooks, while \gls{isac} reuses pilot and array resources for sensing. Designing next-generation codebooks and fronthaul compression schemes that retain Split~7-2x scalability will be essential as 3GPP carries the O-DU--O-RU architecture into 6G. Finally, the ecosystem is evolving the concept of dApps and defining specifications for their interface, which will have an impact on precoding and beamforming loops.
\end{itemize}

\section{Conclusion}
\label{sec:conclusion}

This tutorial bridged two complementary descriptions of 5G multi-antenna operation: the matrix signal model of the \gls{mimo} literature and the 3GPP and \gls{oran} specifications that realize it in deployed networks. Tracing the precoder across a Split~7-2x base station established four core takeaways. First, the \gls{gnb} never observes the full channel matrix $\mathbf{H}[k]$, relying instead on partial pilot views, quantized codebook reports, and calibrated uplink sounding. Second, a beam in deployed systems is a reference-signal resource and a table index (\texttt{beamId}) rather than an explicit steering vector. Third, the \gls{oran} radio category determines which side of the Ethernet fronthaul applies dynamic precoding, trading user-plane bandwidth against O-RU complexity and control-plane weight traffic. Fourth, transceiver calibration, \gls{iq}/weight quantization, non-delay-managed \gls{srs} pacing, and $\mathrm{T1a}/\mathrm{T2a}$ timing windows bound how faithfully and how rapidly a computed precoder reaches the air.

Tables~\ref{tab:translation}, \ref{tab:method_matrix}, \ref{tab:checklist}, and~\ref{tab:std_open} condense these mappings into a compact reference. Together, they equip \gls{mimo} researchers to design algorithms compatible with real protocol constraints, enable O-DU and O-RU engineers to connect 3GPP procedures with Open Fronthaul fields, and help system architects balance spatial multiplexing capacity against fronthaul and hardware budgets.

\balance
\bibliographystyle{IEEEtran}
\bibliography{references}

\end{document}

%% file: acronyms.tex
\newacronym{3gpp}{3GPP}{3rd Generation Partnership Project}
\newacronym{4g}{4G}{4th generation}
\newacronym{5g}{5G}{5th generation}
\newacronym{6g}{6G}{6th generation}
\newacronym{5gc}{5GC}{5G Core}
\newacronym{adc}{ADC}{Analog-to-Digital Converter}
\newacronym{aerpaw}{AERPAW}{Aerial Experimentation and Research Platform for Advanced Wireless}
\newacronym{ai}{AI}{Artificial Intelligence}
\newacronym{aimd}{AIMD}{Additive Increase Multiplicative Decrease}
\newacronym{am}{AM}{Acknowledged Mode}
\newacronym{amc}{AMC}{Adaptive Modulation and Coding}
\newacronym{amf}{AMF}{Access and Mobility Management Function}
\newacronym{aoa}{AoA}{Angle of Arrival}
\newacronym{aops}{AOPS}{Adaptive Order Prediction Scheduling}
\newacronym{api}{API}{Application Programming Interface}
\newacronym{apn}{APN}{Access Point Name}
\newacronym{aqm}{AQM}{Active Queue Management}
\newacronym{ausf}{AUSF}{Authentication Server Function}
\newacronym{avc}{AVC}{Advanced Video Coding}
\newacronym{awgn}{AWGN}{Additive White Gaussian Noise}
\newacronym{balia}{BALIA}{Balanced Link Adaptation Algorithm}
\newacronym{bbu}{BBU}{Base Band Unit}
\newacronym{bdp}{BDP}{Bandwidth-Delay Product}
\newacronym{ber}{BER}{Bit Error Rate}
\newacronym{bf}{BF}{Beamforming}
\newacronym{bler}{BLER}{Block Error Rate}
\newacronym{brr}{BRR}{Bayesian Ridge Regressor}
\newacronym{bsr}{BSR}{Buffer Status Report}
\newacronym{bs}{BS}{Base Station}
\newacronym{bss}{BSS}{Business Support System}
\newacronym{ca}{CA}{Carrier Aggregation}
\newacronym{caas}{CaaS}{Connectivity-as-a-Service}
\newacronym{cb}{CB}{Code Block}
\newacronym{cc}{CC}{Congestion Control}
\newacronym{ccid}{CCID}{Congestion Control ID}
\newacronym{cdd}{CDD}{Cyclic Delay Diversity}
\newacronym{cdf}{CDF}{Cumulative Distribution Function}
\newacronym{cdn}{CDN}{Content Distribution Network}
\newacronym{csi-rs}{CSI-RS}{Channel State Information Reference Signal}
\newacronym{cir}{CIR}{Channel Impulse Response}
\newacronym{cn}{CN}{Core Network}
\newacronym{codel}{CoDel}{Controlled Delay Management}
\newacronym{comac}{COMAC}{Converged Multi-Access and Core}
\newacronym{cord}{CORD}{Central Office Re-architected as a Datacenter}
\newacronym{cornet}{CORNET}{COgnitive Radio NETwork}
\newacronym{cosmos}{COSMOS}{Cloud Enhanced Open Software Defined Mobile Wireless Testbed for City-Scale Deployment}
\newacronym{cots}{COTS}{Commercial Off-the-Shelf}
\newacronym{cp}{CP}{Cyclic Prefix}
\newacronym{cpu}{CPU}{Central Processing Unit}
\newacronym{cqi}{CQI}{Channel Quality Indicator}
\newacronym{cr}{CR}{Cognitive Radio}
\newacronym{cran}{CRAN}{Cloud \gls{ran}}
\newacronym{crc}{CRC}{Cyclic Redundancy Check}
\newacronym{crlb}{CRLB}{Cram\'er--Rao Lower Bound}
\newacronym{crs}{CRS}{Cell Reference Signal}
\newacronym{csi}{CSI}{Channel State Information}
\newacronym{cu}{CU}{Central Unit}
\newacronym{d2tcp}{D$^2$TCP}{Deadline-aware Data center TCP}
\newacronym{d3}{D$^3$}{Deadline-Driven Delivery}
\newacronym{dac}{DAC}{Digital-to-Analog Converter}
\newacronym{dag}{DAG}{Directed Acyclic Graph}
\newacronym{darpa}{DARPA}{Defense Advanced Research Projects Agency}
\newacronym{das}{DAS}{Distributed Antenna System}
\newacronym{dash}{DASH}{Dynamic Adaptive Streaming over HTTP}
\newacronym{dc}{DC}{Dual Connectivity}
\newacronym{dccp}{DCCP}{Datagram Congestion Control Protocol}
\newacronym{dce}{DCE}{Direct Code Execution}
\newacronym{dci}{DCI}{Downlink Control Information}
\newacronym{dcl}{DCL}{Dear Colleague Letter}
\newacronym{dctcp}{DCTCP}{Data Center TCP}
\newacronym{dl}{DL}{Downlink}
\newacronym{dmr}{DMR}{Deadline Miss Ratio}
\newacronym{dmrs}{DMRS}{Demodulation Reference Signal}
\newacronym{drlcc}{DRL-CC}{Deep Reinforcement Learning Congestion Control}
\newacronym{drs}{DRS}{Discovery Reference Signal}
\newacronym{du}{DU}{Distributed Unit}
\newacronym{eaxc}{eAxC}{extended Antenna-Carrier}
\newacronym{e2e}{E2E}{end-to-end}
\newacronym{ecaas}{ECaaS}{Edge-Cloud-as-a-Service}
\newacronym{ecn}{ECN}{Explicit Congestion Notification}
\newacronym{edf}{EDF}{Earliest Deadline First}
\newacronym{embb}{eMBB}{Enhanced Mobile Broadband}
\newacronym{empower}{EMPOWER}{EMpowering transatlantic PlatfOrms for advanced WirEless Research}
\newacronym{enb}{eNB}{evolved Node Base}
\newacronym{endc}{EN-DC}{E-UTRAN-\gls{nr} \gls{dc}}
\newacronym{epc}{EPC}{Evolved Packet Core}
\newacronym{eps}{EPS}{Evolved Packet System}
\newacronym{es}{ES}{Edge Server}
\newacronym{etsi}{ETSI}{European Telecommunications Standards Institute}
\newacronym[firstplural=Estimated Times of Arrival (ETAs)]{eta}{ETA}{Estimated Time of Arrival}
\newacronym{eutran}{E-UTRAN}{Evolved Universal Terrestrial Access Network}
\newacronym{faas}{FaaS}{Function-as-a-Service}
\newacronym{fapi}{FAPI}{Functional Application Platform Interface}
\newacronym{fcc}{FCC}{Federal Communications Commission}
\newacronym{fdd}{FDD}{Frequency Division Duplexing}
\newacronym{fdm}{FDM}{Frequency Division Multiplexing}
\newacronym{fdma}{FDMA}{Frequency Division Multiple Access}
\newacronym{fed4fire}{FED4FIRE+}{Federation 4 Future Internet Research and Experimentation Plus}
\newacronym{fir}{FIR}{Finite Impulse Response}
\newacronym{fit}{FIT}{Future \acrlong{iot}}
\newacronym{fmcw}{FMCW}{Frequency-Modulated Continuous-Wave}  
\newacronym{fft}{FFT}{Fast Fourier Transform}
\newacronym{fpga}{FPGA}{Field Programmable Gate Array}
\newacronym{fr2}{FR2}{Frequency Range 2}
\newacronym{fs}{FS}{Fast Switching}
\newacronym{fscc}{FSCC}{Flow Sharing Congestion Control}
\newacronym{ftp}{FTP}{File Transfer Protocol}
\newacronym{fw}{FW}{Flow Window}
\newacronym{ge}{GE}{Gaussian Elimination}
\newacronym{gnb}{gNB}{Next-Generation Node B}
\newacronym{gop}{GOP}{Group of Pictures}
\newacronym{gpr}{GPR}{Gaussian Process Regressor}
\newacronym{gps}{GPS}{Global Positioning System}
\newacronym{gpu}{GPU}{Graphics Processing Unit}
\newacronym{gtp}{GTP}{GPRS Tunneling Protocol}
\newacronym{gtpc}{GTP-C}{GPRS Tunnelling Protocol Control Plane}
\newacronym{gtpu}{GTP-U}{GPRS Tunnelling Protocol User Plane}
\newacronym{gtpv2c}{GTPv2-C}{\gls{gtp} v2 - Control}
\newacronym{gw}{GW}{Gateway}
\newacronym{harq}{HARQ}{Hybrid Automatic Repeat Request}
\newacronym{hetnet}{HetNet}{Heterogeneous Network}
\newacronym{hh}{HH}{Hard Handover}
\newacronym{hol}{HOL}{Head-of-Line}
\newacronym{hqf}{HQF}{Highest-quality-first}
\newacronym{hss}{HSS}{Home Subscription Server}
\newacronym{http}{HTTP}{HyperText Transfer Protocol}
\newacronym{ia}{IA}{Initial Access}
\newacronym{iab}{IAB}{Integrated Access and Backhaul}
\newacronym{ic}{IC}{Incident Command}
\newacronym{ietf}{IETF}{Internet Engineering Task Force}
\newacronym{imsi}{IMSI}{International Mobile Subscriber Identity}
\newacronym{imt}{IMT}{International Mobile Telecommunication}
\newacronym{iot}{IoT}{Internet of Things}
\newacronym{ip}{IP}{Internet Protocol}
\newacronym{isac}{ISAC}{Integrated Sensing and Communication}
\newacronym{isi}{ISI}{Intersymbol Interference}
\newacronym{itu}{ITU}{International Telecommunication Union}
\newacronym{kpi}{KPI}{Key Performance Indicator}
\newacronym{kvm}{KVM}{Kernel-based Virtual Machine}
\newacronym{ldpc}{LDPC}{Low-Density Parity Check}
\newacronym{los}{LoS}{Line-of-Sight}
\newacronym{lsm}{LSM}{Link-to-System Mapping}
\newacronym{lstm}{LSTM}{Long Short Term Memory}
\newacronym{lte}{LTE}{Long Term Evolution}
\newacronym{lxc}{LXC}{Linux Container}
\newacronym{m2m}{M2M}{Machine to Machine}
\newacronym{mac}{MAC}{Medium Access Control}
\newacronym{manet}{MANET}{Mobile Ad Hoc Network}
\newacronym{mano}{MANO}{Management and Orchestration}
\newacronym{mc}{MC}{Multi-Connectivity}
\newacronym{mcc}{MCC}{Mobile Cloud Computing}
\newacronym{mchem}{MCHEM}{Massive Channel Emulator}
\newacronym{mcs}{MCS}{Modulation and Coding Scheme}
\newacronym{mec}{MEC}{Multi-access Edge Computing}
\newacronym{mfc}{MFC}{Mobile Fog Computing}
\newacronym{mi}{MI}{Mutual Information}
\newacronym{mib}{MIB}{Master Information Block}
\newacronym{miesm}{MIESM}{Mutual Information Based Effective SINR}
\newacronym{mimo}{MIMO}{Multiple-Input, Multiple-Output}
\newacronym{mgen}{MGEN}{Multi-Generator}
\newacronym{ml}{ML}{Machine Learning}
\newacronym{mlr}{MLR}{Maximum-local-rate}

\newacronym{modcomp}{ModComp}{Modulation Compression}
\newacronym[plural=\gls{mme}s,firstplural=Mobility Management Entities (MMEs)]{mme}{MME}{Mobility Management Entity}
\newacronym{mse}{MSE}{Mean Square Error}
\newacronym{mmtc}{mMTC}{Massive Machine-Type Communications}
\newacronym{mmwave}{mmWave}{millimeter wave}
\newacronym{mpdccp}{MP-DCCP}{Multipath Datagram Congestion Control Protocol}
\newacronym{mptcp}{MPTCP}{Multipath TCP}
\newacronym{mr}{MR}{Maximum Rate}
\newacronym{mrdc}{MR-DC}{Multi \gls{rat} \gls{dc}}
\newacronym{mss}{MSS}{Maximum Segment Size}
\newacronym{mt}{MT}{Mobile Termination}
\newacronym{mtd}{MTD}{Machine-Type Device}
\newacronym{mtu}{MTU}{Maximum Transmission Unit}
\newacronym{mumimo}{MU-MIMO}{Multi-User MIMO}
\newacronym{mvno}{MVNO}{Mobile Virtual Network Operator}
\newacronym{nalu}{NALU}{Network Abstraction Layer Unit}
\newacronym{nas}{NAS}{Network Attached Storage}
\newacronym{nbiot}{NB-IoT}{Narrow Band IoT}
\newacronym{nfv}{NFV}{Network Function Virtualization}
\newacronym{nfvi}{NFVI}{Network Function Virtualization Infrastructure}
\newacronym{nic}{NIC}{Network Interface Card}
\newacronym{nlos}{NLOS}{Non-Line-of-Sight}
\newacronym{now}{NOW}{Non Overlapping Window}
\newacronym{nrdz}{NRDZ}{National Radio Dynamic Zone}
\newacronym{nsf}{NSF}{National Science Foundation}
\newacronym{nsm}{NSM}{Network Service Mesh}
\newacronym[type=hidden]{nr}{NR}{New Radio}
\newacronym{nrf}{NRF}{Network Repository Function}
\newacronym{nsa}{NSA}{Non Stand Alone}
\newacronym{nse}{NSE}{Network Slicing Engine}
\newacronym{nssf}{NSSF}{Network Slice Selection Function}
\newacronym{ntp}{NTP}{Network Time Protocol}
\newacronym{o2i}{O2I}{Outdoor to Indoor}
\newacronym{oai}{OAI}{OpenAirInterface}
\newacronym{oaicn}{OAI-CN}{\gls{oai} \acrlong{cn}}
\newacronym{oairan}{OAI-RAN}{\acrlong{oai} \acrlong{ran}}
\newacronym{oam}{OAM}{Operations, Administration and Maintenance}
\newacronym{ofdm}{OFDM}{Orthogonal Frequency Division Multiplexing}
\newacronym{olia}{OLIA}{Opportunistic Linked Increase Algorithm}
\newacronym{omec}{OMEC}{Open Mobile Evolved Core}
\newacronym{onap}{ONAP}{Open Network Automation Platform}
\newacronym{onf}{ONF}{Open Networking Foundation}
\newacronym{onos}{ONOS}{Open Networking Operating System}
\newacronym{oom}{OOM}{\gls{onap} Operations Manager}
\newacronym{opnfv}{OPNFV}{Open Platform for \gls{nfv}}
\newacronym[type=hidden]{oran}{O-RAN}{Open Radio Access Network}
\newacronym{orbit}{ORBIT}{Open-Access Research Testbed for Next-Generation Wireless Networks}
\newacronym{os}{OS}{Operating System}
\newacronym{oss}{OSS}{Operations Support System}
\newacronym{otfs}{OTFS}{Orthogonal Time Frequency Space}
\newacronym{pa}{PA}{Position-aware}
\newacronym{pase}{PASE}{Prioritization, Arbitration, and Self-adjusting Endpoints}
\newacronym{pawr}{PAWR}{Platforms for Advanced Wireless Research}
\newacronym{pbch}{PBCH}{Physical Broadcast Channel}
\newacronym{pcef}{PCEF}{Policy and Charging Enforcement Function}
\newacronym{pcfich}{PCFICH}{Physical Control Format Indicator Channel}
\newacronym{pcrf}{PCRF}{Policy and Charging Rules Function}
\newacronym{pdcch}{PDCCH}{Physical Downlink Control Channel}
\newacronym{pdcp}{PDCP}{Packet Data Convergence Protocol}
\newacronym{pdsch}{PDSCH}{Physical Downlink Shared Channel}
\newacronym{pdu}{PDU}{Packet Data Unit}
\newacronym{pf}{PF}{Proportional Fair}
\newacronym{pgw}{PGW}{Packet Gateway}
\newacronym{phich}{PHICH}{Physical Hybrid ARQ Indicator Channel}
\newacronym{phy}{PHY}{Physical}
\newacronym{pmch}{PMCH}{Physical Multicast Channel}
\newacronym{pmi}{PMI}{Precoding Matrix Indicator}
\newacronym{powder}{POWDER}{Platform for Open Wireless Data-driven Experimental Research}
\newacronym{ppo}{PPO}{Proximal Policy Optimization}
\newacronym{ppp}{PPP}{Poisson Point Process}
\newacronym{prach}{PRACH}{Physical Random Access Channel}
\newacronym{prb}{PRB}{Physical Resource Block}
\newacronym{prg}{PRG}{Precoding Resource Block Group}
\newacronym{prs}{PRS}{Positioning Reference Signal}
\newacronym{psnr}{PSNR}{Peak Signal to Noise Ratio}
\newacronym{pss}{PSS}{Primary Synchronization Signal}
\newacronym{pucch}{PUCCH}{Physical Uplink Control Channel}
\newacronym{pusch}{PUSCH}{Physical Uplink Shared Channel}
\newacronym{qam}{QAM}{Quadrature Amplitude Modulation}
\newacronym{qci}{QCI}{\gls{qos} Class Identifier}
\newacronym{qoe}{QoE}{Quality of Experience}
\newacronym{qos}{QoS}{Quality of Service}
\newacronym{quic}{QUIC}{Quick UDP Internet Connections}
\newacronym{ra}{RA}{Random Access}
\newacronym{rach}{RACH}{Random Access Channel}
\newacronym{ran}{RAN}{Radio Access Network}
\newacronym{rar}{RAR}{Random Access Response}
\newacronym[firstplural=Radio Access Technologies (RATs)]{rat}{RAT}{Radio Access Technology}
\newacronym{rcn}{RCN}{Research Coordination Network}
\newacronym{rec}{REC}{Radio Edge Cloud}
\newacronym{red}{RED}{Random Early Detection}
\newacronym{renew}{RENEW}{Reconfigurable Eco-system for Next-generation End-to-end Wireless}
\newacronym{re}{RE}{Resource Element}
\newacronym{rf}{RF}{Radio Frequency}
\newacronym{rfc}{RFC}{Request for Comments}
\newacronym{rfr}{RFR}{Random Forest Regressor}
\newacronym{ric}{RIC}{RAN Intelligent Controller}
\newacronym{rlc}{RLC}{Radio Link Control}
\newacronym{rlf}{RLF}{Radio Link Failure}
\newacronym{rlnc}{RLNC}{Random Linear Network Coding}
\newacronym{rmse}{RMSE}{Root Mean Squared Error}
\newacronym{rnis}{RNIS}{Radio Network Information Service}
\newacronym{rr}{RR}{Round Robin}
\newacronym{rrc}{RRC}{Radio Resource Control}
\newacronym{rrm}{RRM}{Radio Resource Management}
\newacronym{rru}{RRU}{Remote Radio Unit}
\newacronym{rs}{RS}{Remote Server}
\newacronym{rsrp}{RSRP}{Reference Signal Received Power}
\newacronym{rsrq}{RSRQ}{Reference Signal Received Quality}
\newacronym{rss}{RSS}{Received Signal Strength}
\newacronym{rssi}{RSSI}{Received Signal Strength Indicator}
\newacronym{rtt}{RTT}{Round Trip Time}
\newacronym{ru}{RU}{Radio Unit}
\newacronym{rw}{RW}{Receive Window}
\newacronym{rx}{RX}{Receiver}
\newacronym{s1ap}{S1AP}{S1 Application Protocol}
\newacronym{sa}{SA}{standalone}
\newacronym{sack}{SACK}{Selective Acknowledgment}
\newacronym{sap}{SAP}{Service Access Point}
\newacronym{sc2}{SC2}{Spectrum Collaboration Challenge}
\newacronym{scef}{SCEF}{Service Capability Exposure Function}
\newacronym{sch}{SCH}{Secondary Cell Handover}
\newacronym{scoot}{SCOOT}{Split Cycle Offset Optimization Technique}
\newacronym{sctp}{SCTP}{Stream Control Transmission Protocol}
\newacronym{sdap}{SDAP}{Service Data Adaptation Protocol}
\newacronym{sdk}{SDK}{Software Development Kit}
\newacronym{sdm}{SDM}{Space Division Multiplexing}
\newacronym{sdma}{SDMA}{Spatial Division Multiple Access}
\newacronym{sdn}{SDN}{Software-defined Networking}
\newacronym{sdr}{SDR}{Software-defined Radio}
\newacronym{seba}{SEBA}{SDN-Enabled Broadband Access}
\newacronym{sgsn}{SGSN}{Serving GPRS Support Node}
\newacronym{sgw}{SGW}{Service Gateway}
\newacronym{si}{SI}{Study Item}
\newacronym{sib}{SIB}{System Information Block}
\newacronym{sic}{SIC}{Successive Interference Cancellation}
\newacronym{sinr}{SINR}{Signal-to-Interference-plus-Noise Ratio}
\newacronym{sip}{SIP}{Session Initiation Protocol}
\newacronym{siso}{SISO}{Single Input, Single Output}
\newacronym{sla}{SLA}{Service Level Agreement}
\newacronym{sm}{SM}{Saturation Mode}
\newacronym{smf}{SMF}{Session Management Function}
\newacronym{smo}{SMO}{Service Management and Orchestration}
\newacronym{sms}{SMS}{Short Message Service}
\newacronym{smsgmsc}{SMS-GMSC}{\gls{sms}-Gateway}
\newacronym{snr}{SNR}{Signal-to-Noise Ratio}
\newacronym{son}{SON}{Self-Organizing Network}
\newacronym{sptcp}{SPTCP}{Single Path TCP}
\newacronym{srb}{SRB}{Service Radio Bearer}
\newacronym{srn}{SRN}{Standard Radio Node}
\newacronym{srs}{SRS}{Sounding Reference Signal}
\newacronym{ss}{SS}{Synchronization Signal}
\newacronym{ssb}{SSB}{Synchronization Signal Block}
\newacronym{sss}{SSS}{Secondary Synchronization Signal}
\newacronym{st}{ST}{Spanning Tree}
\newacronym{svc}{SVC}{Scalable Video Coding}
\newacronym{ta}{TA}{Timing Advance}
\newacronym{tb}{TB}{Transport Block}
\newacronym{tcp}{TCP}{Transmission Control Protocol}
\newacronym{tdd}{TDD}{Time Division Duplexing}
\newacronym{tdm}{TDM}{Time Division Multiplexing}
\newacronym{tdma}{TDMA}{Time Division Multiple Access}
\newacronym{tfl}{TfL}{Transport for London}
\newacronym{tfrc}{TFRC}{TCP-Friendly Rate Control}
\newacronym{tft}{TFT}{Traffic Flow Template}
\newacronym{tgen}{TGEN}{Traffic Generator}
\newacronym{tip}{TIP}{Telecom Infra Project}
\newacronym{tm}{TM}{Transparent Mode}
\newacronym{to}{TO}{Telco Operator}
\newacronym{tr}{TR}{Technical Report}
\newacronym{trp}{TRP}{Transmission and Reception Point}
\newacronym{ts}{TS}{Technical Specification}
\newacronym{tti}{TTI}{Transmission Time Interval}
\newacronym{ttt}{TTT}{Time-to-Trigger}
\newacronym{tx}{TX}{Transmitter}
\newacronym{txru}{TXRU}{Transceiver Unit}
\newacronym{uas}{UAS}{Unmanned Aerial System}
\newacronym{uav}{UAV}{Unmanned Aerial Vehicle}
\newacronym{udm}{UDM}{Unified Data Management}
\newacronym{udp}{UDP}{User Datagram Protocol}
\newacronym{udr}{UDR}{Unified Data Repository}
\newacronym{ue}{UE}{User Equipment}
\newacronym{uhd}{UHD}{\gls{usrp} Hardware Driver}
\newacronym{ul}{UL}{Uplink}
\newacronym{ultdoa}{UL-TDoA}{Uplink Time Difference of Arrival}
\newacronym{um}{UM}{Unacknowledged Mode}
\newacronym{uml}{UML}{Unified Modeling Language}
\newacronym{upa}{UPA}{Uniform Planar Array}
\newacronym{upf}{UPF}{User Plane Function}
\newacronym{urllc}{URLLC}{Ultra Reliable and Low Latency Communication}
\newacronym{usa}{U.S.}{United States}
\newacronym{usim}{USIM}{Universal Subscriber Identity Module}
\newacronym{usrp}{USRP}{Universal Software Radio Peripheral}
\newacronym{utc}{UTC}{Urban Traffic Control}
\newacronym{vim}{VIM}{Virtualization Infrastructure Manager}
\newacronym{vm}{VM}{Virtual Machine}
\newacronym{vnf}{VNF}{Virtual Network Function}
\newacronym{volte}{VoLTE}{Voice over \gls{lte}}
\newacronym{voltha}{VOLTHA}{Virtual OLT HArdware Abstraction}
\newacronym{vr}{VR}{Virtual Reality}
\newacronym{vran}{vRAN}{Virtualized \gls{ran}}
\newacronym{vss}{VSS}{Video Streaming Server}
\newacronym{wbf}{WBF}{Wired Bias Function}
\newacronym{wf}{WF}{Wired-first}
\newacronym{wlan}{WLAN}{Wireless Local Area Network}
\newacronym{osm}{OSM}{Open Source \gls{nfv} Management and Orchestration}
\newacronym{pnf}{PNF}{Physical Network Function}
\newacronym{drl}{DRL}{Deep Reinforcement Learning}
\newacronym{mtc}{MTC}{Machine-type Communications}

\newacronym{sonic}{SONiC}{Software for Open Networking in the Cloud}
\newacronym{ocp}{OCP}{Open Compute Project}
\newacronym{snmp}{SNMP}{Simple Network Management Protocol}
\newacronym{raid}{RAID}{redundant array of independent disks}
\newacronym{nfs}{NFS}{Network File Storage}
\newacronym{ci}{CI}{Continuous Integration}
\newacronym{cd}{CD}{Continuous Deployment}
\newacronym{dtn}{DTN}{Data Transfer Node}

\newacronym{dns}{DNS}{Domain Name Service}
\newacronym{nrpe}{NRPE}{Nagios Remote Plugin Executor}
\newacronym{ldap}{LDAP}{Lightweight Directory Access Protocol}
\newacronym{lan}{LAN}{Local Area Network}
\newacronym{vlan}{VLAN}{Virtual LAN}

\newacronym{ipmi}{IPMI}{Intelligent Platform Management Interface}
\newacronym{tor}{ToR}{Top-of-the-Rack}
\newacronym{lmn}{LMN}{Large Memory Node}
\newacronym{bgp}{BGP}{Border Gateway Protocol}
\newacronym{dhcp}{DHCP}{Dynamic Host Configuration Protocol}
\newacronym{vrf}{VRF}{Virtual Routing and Forwarding}
\newacronym{vpn}{VPN}{Virtual Private Network}
\newacronym{rma}{RMA}{Return Merchandise Authorization}
\newacronym{hpc}{HPC}{High Performance Compute}

\newacronym{nu}{NU}{Northeastern University}
\newacronym{asic}{ASIC}{Application-specific Integrated Circuit}
\newacronym{rdma}{RDMA}{Remote Direct Memory Access}
\newacronym{roce}{RoCE}{RDMA over Converged Ethernet}
\newacronym{ovs}{OVS}{Open vSwitch}
\newacronym{frr}{FRR}{Free Range Routing}
\newacronym{ups}{UPS}{Uninterruptible Power Supply}

\newacronym{ntia}{NTIA}{National Telecommunications and Information Administration}
\newacronym{pii}{PII}{Personal and Identifiable Information}
\newacronym{irb}{IRB}{Institutional Review Board}
\newacronym{doi}{DOI}{Digital Object Identifier}

\newacronym{sdo}{SDO}{Standard-Development Organization}
\newacronym{ose}{OSE}{Open Source Ecosystem}
\newacronym{osc}{OSC}{O-RAN Software Community}
\newacronym{dop}{DOP}{Director of Operations}
\newacronym{pm}{PM}{Program Manager}
\newacronym{excom}{EXCOM}{Executive Committee}
\newacronym{iiot}{IIoT}{Industrial \gls{iot}}
\newacronym{lf}{LF}{Linux Foundation}

\newacronym{wiot}{WIoT}{Institute for the Wireless Internet of Things}

\newacronym{otic}{OTIC}{Open Testing \& Integration Centre}

\newacronym{nofo}{NOFO}{Notice of Funding Opportunity}

\newacronym{onr}{ONR}{Office of Naval Research}
\newacronym{afosr}{AFOSR}{Air Force Office of Scientific Research}
\newacronym{afrl}{AFRL}{Air Force Research Laboratory}
\newacronym{arl}{ARL}{Army Research Laboratory}

\newacronym{arc}{ARC}{Aerial Research Cloud}

\newacronym{mno}{MNO}{Mobile Network Operator}
\newacronym{ct}{CT}{Continuous Testing}
\newacronym{oci}{OCI}{Open Container Initiative}
\newacronym{macsec}{MACsec}{Media Access Control Security}
\newacronym{pt}{PT}{Plain Text}
\newacronym{cuda}{CUDA}{Compute Unified Device Architecture}
\newacronym{cbrs}{CBRS}{Citizen Broadband Radio Service}
\newacronym{sas}{SAS}{Spectrum Access System}
\newacronym{rfi}{RFI}{Radio-Frequency Interference}
\newacronym{pal}{PAL}{Priority Access License}
\newacronym{gaa}{GAA}{General Authorized Access}
\newacronym{esc}{ESC}{Environmental Sensing Capability}
\newacronym{ota}{OTA}{Over-the-Air}
\newacronym{gdpr}{GDPR}{General Data Protection Regulation}
\newacronym{ccpa}{CCPA}{California Consumer Privacy Act}
\newacronym{lcm}{LCM}{Life-Cycle Management}
\newacronym{ott}{OTT}{Over-the-Top}
\newacronym{ngrg}{NGRG}{Next Generation Research Group}
\newacronym{nf}{NF}{Network Function}
\newacronym{cnn}{CNN}{Convolutional Neural Network}
\newacronym{kpm}{KPM}{Key Performance Measurement}
\newacronym{rcs}{RCS}{Radar Cross-Section}

\newacronym{mmse}{MMSE}{Minimum Mean Square Error}
\newacronym{zf}{ZF}{Zero Forcing}
\newacronym{mrt}{MRT}{Maximum Ratio Transmission}
\newacronym{svd}{SVD}{Singular Value Decomposition}
\newacronym{ulpi}{ULPI}{Uplink Performance Improvement}
\newacronym{bfp}{BFP}{Block Floating Point}
\newacronym{uci}{UCI}{Uplink Control Information}
\newacronym{qcl}{QCL}{Quasi-Co-Location}
\newacronym{tci}{TCI}{Transmission Configuration Indicator}
\newacronym{sri}{SRI}{SRS Resource Indicator}
\newacronym{tpmi}{TPMI}{Transmit Precoding Matrix Indicator}
\newacronym{bfd}{BFD}{Beam Failure Detection}
\newacronym{bfr}{BFR}{Beam Failure Recovery}
\newacronym{fr1}{FR1}{Frequency Range 1}
\newacronym{ifft}{IFFT}{Inverse Fast Fourier Transform}
\newacronym{nzp}{NZP}{Non-Zero Power}
\newacronym{occ}{OCC}{Orthogonal Cover Code}
\newacronym{cdm}{CDM}{Code Division Multiplexing}
\newacronym{ecpri}{eCPRI}{enhanced Common Public Radio Interface}
\newacronym{iq}{IQ}{In-phase and Quadrature}
\newacronym{ptp}{PTP}{Precision Time Protocol}
\newacronym{synce}{SyncE}{Synchronous Ethernet}
\newacronym{netconf}{NETCONF}{Network Configuration Protocol}
\newacronym{yang}{YANG}{Yet Another Next Generation}
\newacronym{dsp}{DSP}{Digital Signal Processor}
\newacronym{dpd}{DPD}{Digital Pre-Distortion}
\newacronym{e2sm-rc}{E2SM-RC}{E2 Service Model for RAN Control}
\newacronym{ri}{RI}{Rank Indicator}
\newacronym{qpsk}{QPSK}{Quadrature Phase Shift Keying}
\newacronym{scs}{SCS}{Subcarrier Spacing}
\newacronym{ack}{ACK}{Acknowledgment}
\newacronym{wg}{WG}{Working Group}
\newacronym{dft}{DFT}{Discrete Fourier Transform}
\newacronym{cri}{CRI}{CSI-RS Resource Indicator}
\newacronym{pdbf}{PDBF}{Predefined-Beam Beamforming}
\newacronym{wdbf}{WDBF}{Weight-Based Dynamic Beamforming}
\newacronym{abbf}{ABBF}{Attribute-Based Beamforming}
\newacronym{cibf}{CIBF}{Channel-Information-Based Beamforming}
\newacronym{cjt}{CJT}{Coherent Joint Transmission}
\newacronym{cdbf}{CDBF}{Codebook-Based Dynamic Beamforming}
\newacronym{sir}{SIR}{Signal-to-Interference Ratio}
\newacronym{rzf}{RZF}{Regularized Zero-Forcing}
\newacronym{drx}{DRX}{Discontinuous Reception}
\newacronym{cus}{CUS}{Control, User, and Synchronization}
\newacronym{fhm}{FHM}{Fronthaul Multiplexer}
\newacronym{ltm}{LTM}{L1/L2-Triggered Mobility}
\newacronym{gob}{GoB}{Grid-of-Beams}
\newacronym{cfra}{CFRA}{Contention-Free Random Access}
\newacronym{cbra}{CBRA}{Contention-Based Random Access}
\newacronym{ie}{IE}{Information Element}
\newacronym{rpc}{RPC}{Remote Procedure Call}

%% file: figures/fig_oran_arch.tex
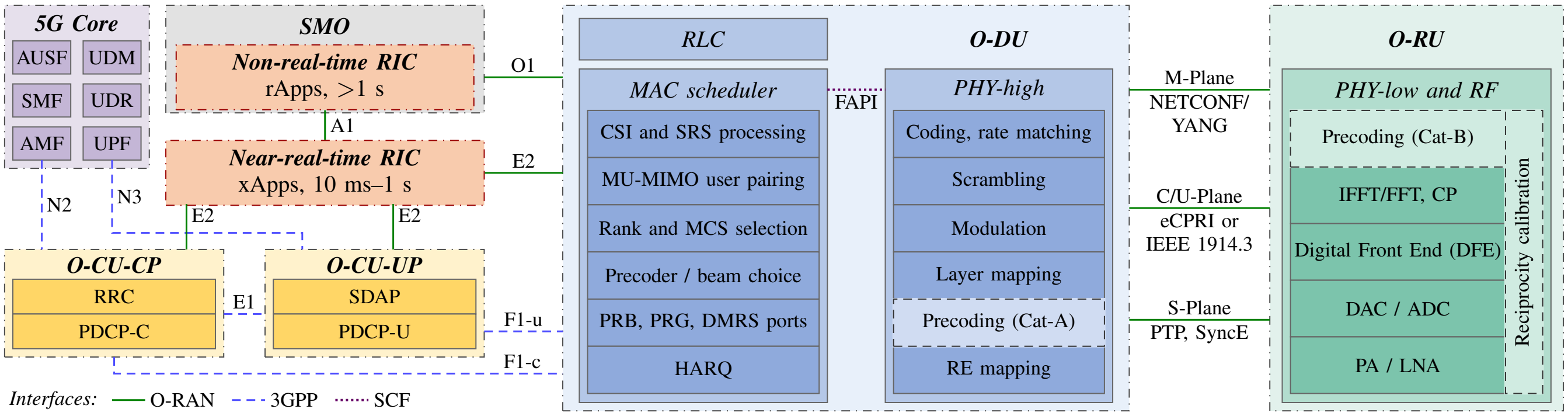
\begin{figure*}[t]
\centering
\resizebox{\textwidth}{!}{%
\definecolor{oaNode}{RGB}{180,199,231}\definecolor{oaGrp}{RGB}{232,240,250}\definecolor{oaSmo}{RGB}{226,226,226}
\definecolor{oaNrt}{RGB}{248,203,173}\definecolor{oaCore}{RGB}{230,224,236}\definecolor{oaCoreFn}{RGB}{196,182,214}
\definecolor{oaPill}{RGB}{143,170,220}\definecolor{oaBf}{RGB}{208,220,242}
\definecolor{oaCuGrp}{RGB}{255,242,204}\definecolor{oaCu}{RGB}{255,214,102}\definecolor{oaRuGrp}{RGB}{226,241,236}\definecolor{oaRu}{RGB}{178,221,206}\definecolor{oaRuPill}{RGB}{124,196,172}\definecolor{oaRuBf}{RGB}{208,235,225}
\begin{tikzpicture}[
  nf/.style={draw=black!70, dashdotted, fill=#1, align=center, font=\footnotesize, inner sep=3pt},
  stk/.style={rectangle, draw=black!60, fill=oaPill, text=black, font=\scriptsize,
              minimum height=0.57cm, inner sep=1pt, outer sep=0pt},
  hdr/.style={stk, fill=oaNode, text=black, font=\footnotesize\itshape},
  bfstk/.style={stk, fill=#1, draw=black!80, densely dashed, preaction={draw=#1, solid, line width=0.8pt}},
  frame/.style={draw=black!70, dashdotted, fill=oaGrp},
  sup/.style={draw=black!60, fill=oaNode},
  oran/.style={green!50!black, semithick},
  tgpp/.style={blue!70, densely dashed, semithick},
  scf/.style={violet!80!black, densely dotted, thick},
  il/.style={font=\scriptsize, inner sep=1.5pt, text=black},
  ttl/.style={font=\footnotesize\itshape\bfseries},
  fttl/.style={font=\footnotesize\itshape},
]
\draw[black!70, dashdotted, fill=oaCore] (0,3.58) rectangle (1.75,5.55);
\node[ttl] at (0.875,5.33) {5G Core};
\foreach \a/\b [count=\i] in {AUSF/UDM, SMF/UDR, AMF/UPF} {
  \node[stk, fill=oaCoreFn, minimum width=0.7cm, minimum height=0.4cm] (l\i) at (0.45,{5.44-0.52*\i}) {\a};
  \node[stk, fill=oaCoreFn, minimum width=0.7cm, minimum height=0.4cm] (r\i) at (1.3,{5.44-0.52*\i}) {\b};
}
\draw[black!70, dashdotted, fill=oaSmo] (1.95,4.25) rectangle (5.8,5.55);
\node[ttl] at (3.875,5.3) {SMO};
\node[nf=oaNrt, draw=red!60!black, minimum width=3.6cm, minimum height=0.7cm] (nrt) at (3.875,4.68)
  {\textbf{\textit{Non-real-time RIC}}\\rApps, $>$1~s};
\node[nf=oaNrt, draw=red!60!black, minimum width=3.85cm, minimum height=0.75cm] (ric) at (3.875,3.525)
  {\textbf{\textit{Near-real-time RIC}}\\xApps, 10~ms--1~s};
\draw[black!70, dashdotted, fill=oaCuGrp] (0,1.3) rectangle (2.65,2.6);
\node[ttl] at (1.325,2.41) {O-CU-CP};
\draw[black!70, dashdotted, fill=oaCuGrp] (3.15,1.3) rectangle (5.8,2.6);
\node[ttl] at (4.475,2.41) {O-CU-UP};
\foreach \x/\a/\b in {1.325/RRC/PDCP-C, 4.475/SDAP/PDCP-U} {
  \node[stk, fill=oaCu, minimum width=2.45cm, minimum height=0.42cm] at (\x,2.03) {\a};
  \node[stk, fill=oaCu, minimum width=2.45cm, minimum height=0.42cm] at (\x,1.61) {\b};
}
\node[il, anchor=west, font=\scriptsize\itshape] at (0,0.78) {Interfaces:};
\draw[oran] (1.3,0.78) -- (1.7,0.78) node[right, il] {O-RAN};
\draw[tgpp] (2.75,0.78) -- (3.15,0.78) node[right, il] {3GPP};
\draw[scf] (4.0,0.78) -- (4.4,0.78) node[right, il] {SCF};

\draw[frame] (6.75,0.65) rectangle (13.6,5.55);
\node[hdr, minimum width=3.0cm, minimum height=0.5cm] (rlc) at (8.45,5.14) {RLC};
\node[ttl] at (12.025,5.14) {O-DU};
\draw[sup] (6.95,0.75) rectangle (9.95,4.78);
\node[fttl] at (8.45,4.53) {MAC scheduler};
\draw[sup] (10.65,0.75) rectangle (13.4,4.78);
\node[fttl] at (12.025,4.53) {PHY-high};
\draw[scf] (9.95,4.53) -- node[il, below] {FAPI} (10.65,4.53);
\foreach \t [count=\i] in {CSI and SRS processing, MU-MIMO user pairing, Rank and MCS selection,
                           Precoder / beam choice, {PRB, PRG, DMRS ports}, HARQ}
  \node[stk, minimum width=2.8cm] at (8.45,{4.565-0.57*\i}) {\t};
\foreach \t [count=\i] in {{Coding, rate matching}, Scrambling, Modulation, Layer mapping, {}, RE mapping}
  \node[stk, minimum width=2.55cm] at (12.025,{4.565-0.57*\i}) {\t};
\node[bfstk=oaBf, minimum width=2.55cm] at (12.025,{4.565-0.57*5}) {Precoding (Cat-A)};

\draw[frame, fill=oaRuGrp] (15.3,0.65) rectangle (18.85,5.55);
\node[ttl] at (17.075,5.14) {O-RU};
\draw[sup, fill=oaRu] (15.45,0.75) rectangle (18.7,4.78);
\node[fttl] at (17.075,4.53) {PHY-low and RF};
\foreach \t [count=\i] in {{}, {IFFT/FFT, CP}, Digital Front End (DFE), DAC / ADC, PA / LNA}
  \node[stk, fill=oaRuPill, minimum width=2.6cm, minimum height=0.684cm] at (16.85,{4.622-0.684*\i}) {\t};
\node[bfstk=oaRuBf, rotate=90, minimum width=3.42cm, minimum height=0.45cm]
  at (18.375,2.57) {Reciprocity calibration};
\node[bfstk=oaRuBf, minimum width=2.6cm, minimum height=0.684cm] at (16.85,{4.622-0.684}) {Precoding (Cat-B)};

\draw[oran] (nrt.south) -- node[il, right] {A1} (ric.north);
\draw[oran] (5.8,4.68) -- node[il, above] {O1} (6.75,4.68);
\draw[oran] (ric.east) -- node[il, above] {E2} (6.75,3.525);
\draw[tgpp] (l3.south) -- node[il, right] {N2} (0.45,2.6);
\draw[tgpp] (r3.south) -- node[il, right] {N3} (1.3,2.8) -- (3.6,2.8) -- (3.6,2.6);
\draw[oran] (2.2,3.15) -- node[il, right, pos=0.25] {E2} (2.2,2.6);
\draw[oran] (4.7,3.15) -- node[il, right, pos=0.25] {E2} (4.7,2.6);
\draw[tgpp] (2.65,1.82) -- node[il, above] {E1} (3.15,1.82);
\draw[tgpp] (5.8,1.61) -- node[il, above] {F1-u} (6.75,1.61);
\draw[tgpp] (1.325,1.3) -- (1.325,1.1) -- node[il, above, pos=0.91] {F1-c} (6.75,1.1);
\draw[oran] (13.6,4.53) -- node[il, above] {M-Plane} node[il, below, align=center] {NETCONF/\\YANG} (15.3,4.53);
\draw[oran] (13.6,3.1)  -- node[il, above] {C/U-Plane} node[il, below, align=center] {eCPRI or\\IEEE~1914.3} (15.3,3.1);
\draw[oran] (13.6,1.75) -- node[il, above] {S-Plane} node[il, below] {PTP, SyncE} (15.3,1.75);
\end{tikzpicture}%
}
\caption{O-RAN architecture with the O-DU and O-RU expanded into the functions that shape beamforming: the MAC scheduler decisions and the PHY chains split at 7-2x, with precoding in the O-DU (Category~A) or in the O-RU (Category~B); FAPI is specified by the Small Cell Forum (SCF), and M-Plane may also terminate directly at the SMO in hybrid mode. Adapted from~\cite{polese_oran}.}
\label{fig:oran_arch}
\end{figure*}

%% file: figures/fig_antenna_port_virt_v2.tex
\begin{figure}[t]
\centering
\resizebox{0.78\columnwidth}{!}{%
\begin{tikzpicture}[>=Stealth, semithick,
    elem/.style={font=\small\bfseries, inner sep=0pt},
    portbox/.style={draw, rounded corners=2pt, dashed, thick},
    panel/.style={font=\scriptsize\bfseries, align=center},
    note/.style={font=\scriptsize, align=center}
  ]

  \def\dx{0.42}
  \def\dy{0.42}

  \newcommand{\drawArray}[2]{%
    \foreach \c in {0,...,3}{%
      \foreach \r in {0,...,3}{%
        \pgfmathsetmacro{\px}{#1 + \c*\dx}
        \pgfmathsetmacro{\py}{#2 + \r*\dy}
        \node[elem] at (\px,\py) {\textsf{x}};
      }
    }
  }

  \def\Aox{0.0}
  \def\Aoy{0.0}
  \node[panel] at (\Aox + 1.5*\dx, \Aoy + 3*\dy + 0.55) {(a) Fully digital};
  \drawArray{\Aox}{\Aoy}
  \draw[portbox, blue!70]
    (\Aox - 0.19, \Aoy + 3*\dy - 0.19)
    rectangle
    (\Aox + 0.19, \Aoy + 3*\dy + 0.19);
  \node[note] at (\Aox + 1.5*\dx, \Aoy - 0.62) {$2\times 16$ ports\\$(N_1,N_2)=(4,4)$};

  \def\Box{2.35}
  \def\Boy{0.0}
  \node[panel] at (\Box + 1.5*\dx, \Boy + 3*\dy + 0.55) {(b) Vertical comb.};
  \drawArray{\Box}{\Boy}
  \foreach \c in {0,...,3}{%
    \foreach \rstart in {0}{%
      \pgfmathsetmacro{\xa}{\Box + \c*\dx - 0.17}
      \pgfmathsetmacro{\ya}{\Boy + \rstart*\dy - 0.19}
      \pgfmathsetmacro{\xb}{\Box + \c*\dx + 0.17}
      \pgfmathsetmacro{\yb}{\Boy + (\rstart+3)*\dy + 0.19}
      \draw[portbox, green!50!black] (\xa,\ya) rectangle (\xb,\yb);
    }
  }
  \node[note] at (\Box + 1.5*\dx, \Boy - 0.62) {$2\times 4$ ports\\$(N_1,N_2)=(4,1)$};

  \def\Cox{4.70}
  \def\Coy{0.0}
  \node[panel] at (\Cox + 1.5*\dx, \Coy + 3*\dy + 0.55) {(c) Sub-arrays};
  \drawArray{\Cox}{\Coy}
  \foreach \cstart/\rstart in {0/0, 2/0, 0/2, 2/2}{%
    \pgfmathsetmacro{\xa}{\Cox + \cstart*\dx - 0.17}
    \pgfmathsetmacro{\ya}{\Coy + \rstart*\dy - 0.19}
    \pgfmathsetmacro{\xb}{\Cox + (\cstart+1)*\dx + 0.17}
    \pgfmathsetmacro{\yb}{\Coy + (\rstart+1)*\dy + 0.19}
    \draw[portbox, orange!80!black] (\xa,\ya) rectangle (\xb,\yb);
  }
  \node[note] at (\Cox + 1.5*\dx, \Coy - 0.62) {$2\times 4$ ports\\$(N_1,N_2)=(2,2)$};

  \node[note, anchor=north] at (3.15, -1.25)
    {\textsf{x}: dual-polarized element ($\pm45^\circ$) \quad
     \tikz{\draw[portbox, blue!70] (0,0) rectangle (0.30,0.18);}\hspace{2pt}: one CSI-RS port per polarization};

\end{tikzpicture}%
}
\caption{Port virtualization on a $4\times 4$ dual-polarized array: (a)~fully digital, (b)~vertical combining, and (c)~analog sub-arrays.}
\label{fig:antenna_port_virt}
\end{figure}
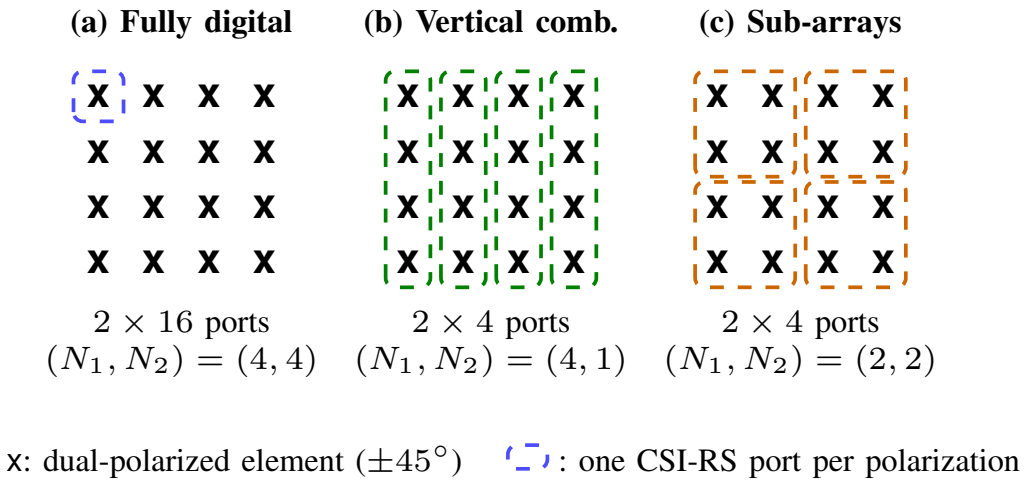

%% file: figures/fig_cat_a_b_v2.tex
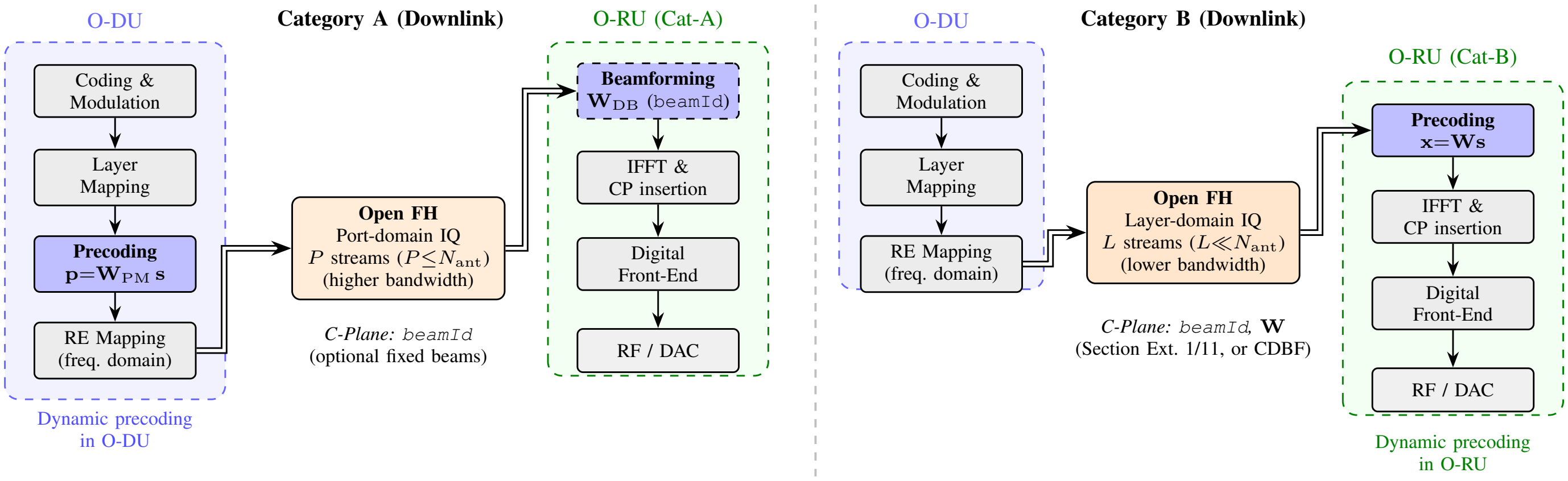
\begin{figure*}[t]
    \centering
    \resizebox{\textwidth}{!}{%
    \begin{tikzpicture}[
      blk/.style={draw, rounded corners=2pt, fill=#1,
                  minimum width=2.05cm, minimum height=0.55cm,
                  align=center, font=\scriptsize, inner sep=3pt},
      conn/.style={->, >=Stealth, semithick},
      >=Stealth, semithick
    ]
    \draw[draw=blue!60, dashed, rounded corners=5pt, fill=blue!5]
      (-0.4, -3.92) rectangle (2.4, 0.62);
    \node[font=\footnotesize, text=blue!60] at (1.0, 0.9) {O-DU};
    \node[font=\footnotesize\bfseries] at (4.5, 0.9) {Category~A (Downlink)};
    \node[blk=gray!15] (a_cod) at (1.0, 0.0)  {Coding \&\\Modulation};
    \node[blk=gray!15] (a_lay) at (1.0,-1.1)  {Layer\\Mapping};
    \node[blk=blue!25] (a_pre) at (1.0,-2.2)  {\textbf{Precoding}\\$\mathbf{p}{=}\mathbf{W}_\mathrm{PM}\,\mathbf{s}$};
    \node[blk=gray!15] (a_rem) at (1.0,-3.3)  {RE Mapping\\(freq. domain)};
    \draw[conn] (a_cod)--(a_lay); \draw[conn] (a_lay)--(a_pre); \draw[conn] (a_pre)--(a_rem);

    \node[draw, fill=orange!15, rounded corners=3pt,
          minimum width=2.7cm, minimum height=1.25cm,
          align=center, font=\scriptsize] (a_fh) at (4.6,-2.0)
      {\textbf{Open FH}\\Port-domain IQ\\$P$ streams ($P{\le}N_\mathrm{ant}$)\\(higher bandwidth)};
    \draw[conn, double, double distance=1.2pt]
      (a_rem.east) -- ++(0.35,0) |- (a_fh.west);

    \draw[draw=green!50!black, dashed, rounded corners=5pt, fill=green!5]
      (6.5, -3.62) rectangle (9.3, 0.62);
    \node[font=\footnotesize, text=green!50!black] at (7.9, 0.9) {O-RU (Cat-A)};
    \node[blk=blue!25, dashed] (a_bf) at (7.9, 0.0)
      {\textbf{Beamforming}\\$\mathbf{W}_\mathrm{DB}$ (\texttt{beamId})};
    \node[blk=gray!15] (a_fft) at (7.9,-1.1)  {IFFT \&\\CP insertion};
    \node[blk=gray!15] (a_dfe) at (7.9,-2.2)  {Digital\\Front-End};
    \node[blk=gray!12] (a_rf)  at (7.9,-3.3)  {RF / DAC};
    \draw[conn] (a_bf)--(a_fft); \draw[conn] (a_fft)--(a_dfe); \draw[conn] (a_dfe)--(a_rf);
    \draw[conn, double, double distance=1.2pt]
      (a_fh.east) -- ++(0.25,0) |- (a_bf.west);

    \node[font=\scriptsize, align=center] at (4.6,-3.25)
      {\textit{C-Plane: \texttt{beamId}}\\(optional fixed beams)};
    \node[font=\scriptsize, blue!70, align=center] at (1.0,-4.3)
      {Dynamic precoding\\in O-DU};

    \draw[dashed, gray!50, thick] (9.9, 1.1) -- (9.9,-4.9);

    \node[font=\footnotesize\bfseries] at (14.7, 0.9) {Category~B (Downlink)};
    \draw[draw=blue!60, dashed, rounded corners=5pt, fill=blue!5]
      (10.2, -2.52) rectangle (12.8, 0.62);
    \node[font=\footnotesize, text=blue!60] at (11.5, 0.9) {O-DU};
    \node[blk=gray!15] (b_cod) at (11.5, 0.0) {Coding \&\\Modulation};
    \node[blk=gray!15] (b_lay) at (11.5,-1.1) {Layer\\Mapping};
    \node[blk=gray!15] (b_rem) at (11.5,-2.2) {RE Mapping\\(freq. domain)};
    \draw[conn] (b_cod)--(b_lay); \draw[conn] (b_lay)--(b_rem);

    \node[draw, fill=orange!20, rounded corners=3pt,
          minimum width=2.7cm, minimum height=1.25cm,
          align=center, font=\scriptsize] (b_fh) at (14.7,-1.8)
      {\textbf{Open FH}\\Layer-domain IQ\\$L$ streams ($L{\ll}N_\mathrm{ant}$)\\(lower bandwidth)};
    \draw[conn, double, double distance=1.2pt]
      (b_rem.east) -- ++(0.35,0) |- (b_fh.west);
    \node[font=\scriptsize, align=center] at (14.7,-3.15)
      {\textit{C-Plane: \texttt{beamId}, $\mathbf{W}$}\\(Section Ext.~1/11, or CDBF)};

    \draw[draw=green!50!black, dashed, rounded corners=5pt, fill=green!5]
      (16.6, -4.12) rectangle (19.4, 0.12);
    \node[font=\footnotesize, text=green!50!black] at (18.0, 0.42) {O-RU (Cat-B)};
    \node[blk=blue!25] (b_pre) at (18.0,-0.5) {\textbf{Precoding}\\$\mathbf{x}{=}\mathbf{W}\mathbf{s}$};
    \node[blk=gray!15] (b_fft) at (18.0,-1.6) {IFFT \&\\CP insertion};
    \node[blk=gray!15] (b_dfe) at (18.0,-2.7) {Digital\\Front-End};
    \node[blk=gray!12] (b_rf)  at (18.0,-3.8) {RF / DAC};
    \draw[conn] (b_pre)--(b_fft); \draw[conn] (b_fft)--(b_dfe); \draw[conn] (b_dfe)--(b_rf);
    \draw[conn, double, double distance=1.2pt]
      (b_fh.east) -- ++(0.25,0) |- (b_pre.west);
    \node[font=\scriptsize, green!50!black, align=center] at (18.0,-4.6)
      {Dynamic precoding\\in O-RU};
    \end{tikzpicture}%
    }
    \caption{Downlink functional split for Category-A (left) and Category-B (right) O-RUs: dynamic precoding runs in the O-DU, which sends $P$ port-domain streams, or in the O-RU, which receives $L$ layer-domain streams.}
    \label{fig:cat_a_b}
\end{figure*}

%% file: figures/fig_fapi_precoding_v2.tex
\begin{figure*}[t]
    \centering
    \resizebox{\textwidth}{!}{%
    \begin{tikzpicture}[
      dot/.style={circle, draw=black!60, fill=#1, inner sep=0pt, minimum size=6pt},
      ttl/.style={font=\footnotesize},
      lbl/.style={font=\scriptsize, align=center},
      mat/.style={font=\footnotesize},
      cpl/.style={font=\scriptsize\itshape, align=center},
      pcap/.style={font=\footnotesize},
      split/.style={dashed, gray!70, thick},
      splitlbl/.style={draw, dashed, fill=yellow!45, font=\scriptsize, inner sep=1.5pt},
      du/.style={draw=blue!60, dashed, rounded corners=4pt, fill=blue!5},
      ru/.style={draw=green!50!black, dashed, rounded corners=4pt, fill=green!5},
      xfh/.style={->, black!70},
      >=Stealth, semithick
    ]

    \begin{scope}
    \draw[du] (-0.2,-2.85) rectangle (2.75,0.35);
    \node[ttl, text=blue!60] at (1.28,0.62) {O-DU: precoding};
    \foreach \i in {1,2} \node[dot=orange!60] (aL\i) at (0.45,{-0.05-0.8*\i}) {};
    \foreach \i in {1,...,4} \node[dot=blue!45] (aP\i) at (2.05,{0.25-0.6*\i}) {};
    \foreach \i/\c in {1/blue!60, 2/violet} \foreach \j in {1,...,4} \draw[densely dotted, \c, thin] (aL\i) -- (aP\j);
    \node[lbl] at (0.45,0.12) {$\mathbf{s}$};
    \node[lbl] at (2.05,0.12) {$\mathbf{x}$};
    \node[lbl] at (0.45,-2.6) {$L$ layers};
    \node[lbl] at (2.05,-2.6) {$N_\mathrm{ant}$ ports};
    \draw[split] (3.02,0.95) -- (3.02,-2.95);
    \node[splitlbl] at (3.02,1.18) {7-2x split};
    \draw[ru] (3.32,-2.85) rectangle (5.32,0.35);
    \node[ttl, text=green!50!black] at (4.32,0.62) {O-RU (transparent)};
    \foreach \i in {1,...,4} {
      \node[dot=gray!50] (aT\i) at (4.42,{0.25-0.6*\i}) {};
      \draw[xfh] (aP\i) -- (aT\i);
    }
    \node[lbl] at (4.42,-2.6) {$N_\mathrm{ant}$ chains};
    \node[mat, violet] at (1.3,-3.18) {$\mathbf{W}_\mathrm{PM}[k]$};
    \node[lbl] at (3.02,-3.18) {$N_\mathrm{ant}$ eAxCs};
    \node[cpl] at (3.02,-3.54) {C-Plane: no dynamic $\mathbf{W}$};
    \node[pcap] at (2.55,-4.02) {(a) Category~A: $\mathbf{x}=\mathbf{W}_\mathrm{PM}\,\mathbf{s}$ in the O-DU};
    \end{scope}

    \begin{scope}[shift={(5.85,0)}]
    \draw[du] (-0.2,-2.85) rectangle (2.75,0.35);
    \node[ttl, text=blue!60] at (1.28,0.62) {O-DU: precoding};
    \foreach \i in {1,2} \node[dot=orange!60] (bL\i) at (0.45,{-0.05-0.8*\i}) {};
    \foreach \i in {1,...,4} \node[dot=blue!45] (bP\i) at (2.05,{0.25-0.6*\i}) {};
    \foreach \i/\c in {1/blue!60, 2/violet} \foreach \j in {1,...,4} \draw[densely dotted, \c, thin] (bL\i) -- (bP\j);
    \node[lbl] at (0.45,0.12) {$\mathbf{s}$};
    \node[lbl] at (2.05,0.12) {$\mathbf{p}$};
    \node[lbl] at (0.45,-2.6) {$L$ layers};
    \node[lbl] at (2.05,-2.6) {$P$ ports};
    \draw[split] (3.02,0.95) -- (3.02,-2.95);
    \node[splitlbl] at (3.02,1.18) {7-2x split};
    \draw[ru] (3.32,-2.85) rectangle (7.05,0.35);
    \node[ttl, text=green!50!black] at (5.18,0.62) {O-RU: beamforming};
    \foreach \i in {1,...,4} {
      \node[dot=blue!45] (bE\i) at (3.82,{0.25-0.6*\i}) {};
      \draw[xfh] (bP\i) -- (bE\i);
    }
    \foreach \j in {1,...,6} \node[dot=gray!50] (bT\j) at (6.35,{0.15-0.4*\j}) {};
    \foreach \i/\c in {2/gray!45, 3/gray!45, 1/green!55!black, 4/red!70}
      \foreach \j in {1,...,6} \draw[dashed, \c, thin] (bE\i) -- (bT\j);
    \node[lbl] at (6.35,0.12) {$\mathbf{x}$};
    \node[lbl] at (6.35,-2.6) {$N_\mathrm{ant}$ chains};
    \node[mat, violet] at (1.3,-3.18) {$\mathbf{W}_\mathrm{PM}[k]$};
    \node[lbl] at (3.02,-3.18) {$P$ eAxCs};
    \node[cpl] at (3.02,-3.54) {C-Plane: \texttt{beamId}};
    \node[mat, red!70] at (5.35,-3.18) {$\mathbf{W}_\mathrm{DB}$ \scriptsize(by \texttt{beamId})};
    \node[pcap] at (3.45,-4.02) {(b) Category~A (two-stage): $\mathbf{p}=\mathbf{W}_\mathrm{PM}\,\mathbf{s}$, $\mathbf{x}=\mathbf{W}_\mathrm{DB}\,\mathbf{p}$};
    \end{scope}

    \begin{scope}[shift={(13.45,0)}]
    \draw[du] (-0.2,-2.85) rectangle (1.15,0.35);
    \node[ttl, text=blue!60] at (0.48,0.62) {O-DU};
    \foreach \i in {1,2} \node[dot=orange!60] (cL\i) at (0.5,{-0.05-0.8*\i}) {};
    \node[lbl] at (0.5,0.12) {$\mathbf{s}$};
    \node[lbl] at (0.5,-2.6) {$L$ layers};
    \draw[split] (1.42,0.95) -- (1.42,-2.95);
    \node[splitlbl] at (1.42,1.18) {7-2x split};
    \draw[ru] (1.7,-2.85) rectangle (5.45,0.35);
    \node[ttl, text=green!50!black] at (3.58,0.62) {O-RU: precoding};
    \foreach \i in {1,2} {
      \node[dot=orange!60] (cE\i) at (2.25,{-0.05-0.8*\i}) {};
      \draw[xfh] (cL\i) -- (cE\i);
    }
    \foreach \j in {1,...,6} \node[dot=gray!50] (cT\j) at (4.75,{0.15-0.4*\j}) {};
    \foreach \i/\c in {1/violet, 2/red!70} \foreach \j in {1,...,6} \draw[dashed, \c, thin] (cE\i) -- (cT\j);
    \node[lbl] at (4.75,0.12) {$\mathbf{x}$};
    \node[lbl] at (4.75,-2.6) {$N_\mathrm{ant}$ chains};
    \node[lbl] at (1.42,-3.18) {$L$ eAxCs};
    \node[cpl] at (1.42,-3.54) {C-Plane: $\mathbf{W}$ (Sec.\ Ext.~1/11)};
    \node[mat, violet] at (3.8,-3.18) {$\mathbf{W}[k]$ \scriptsize(dynamic)};
    \node[pcap] at (2.6,-4.02) {(c) Category~B: $\mathbf{x}=\mathbf{W}\,\mathbf{s}$ in the O-RU};
    \end{scope}
    \end{tikzpicture}%
    }
    \caption{FAPI-style layer-to-antenna dataflows across Split~7-2x~\cite{scf_fapi}, where each stream crossing the split is one eAxC.}
    \label{fig:fapi_precoding}
\end{figure*}

%% file: figures/fig_tdd_fdd_v2.tex
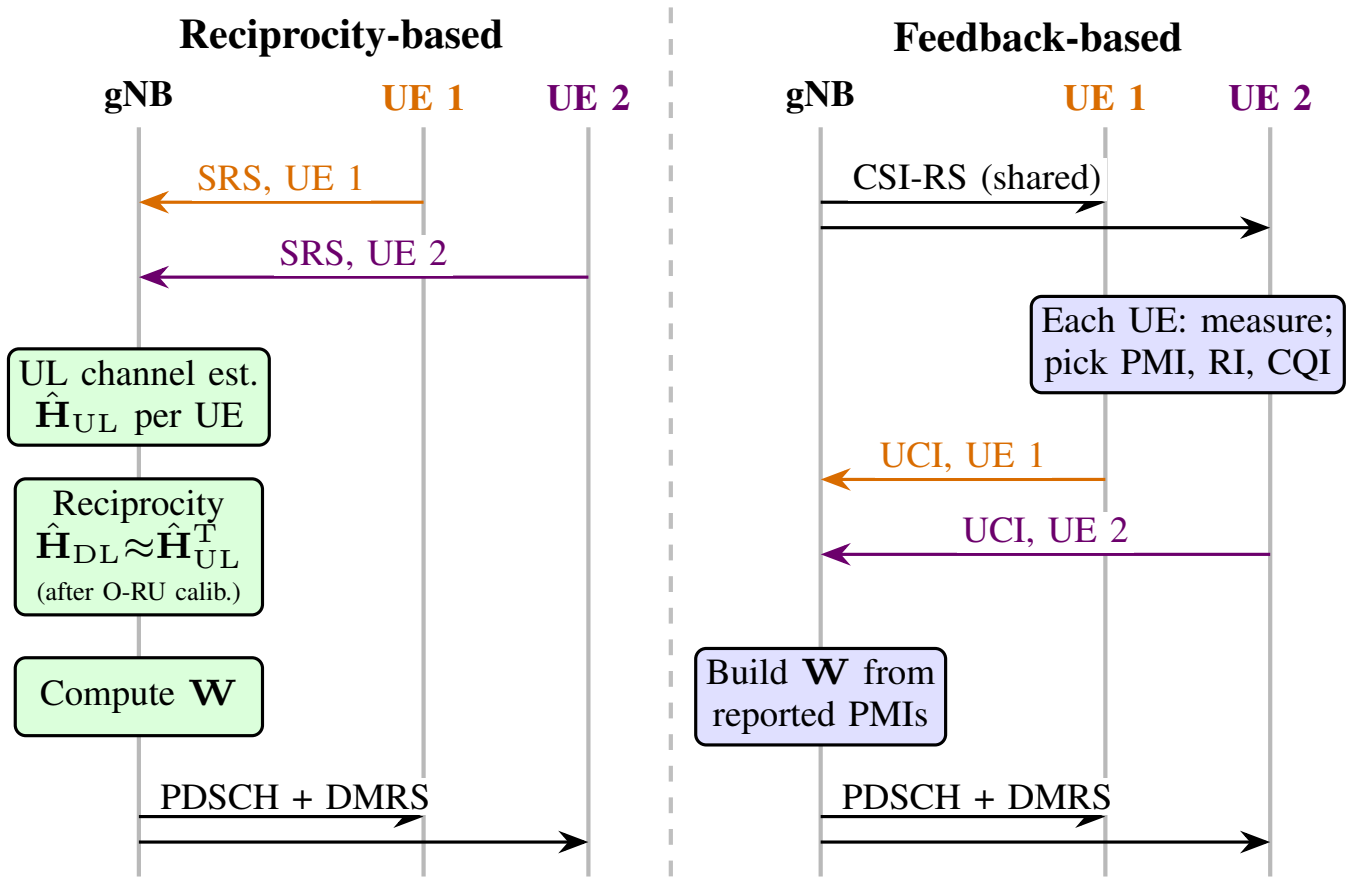
\begin{figure}[t]
\centering
\resizebox{\columnwidth}{!}{%
\begin{tikzpicture}[
  box/.style={draw, rounded corners=2pt, font=\scriptsize, align=center,
              inner sep=2pt, minimum width=1.65cm, minimum height=0.52cm},
  rbox/.style={box, fill=green!14},
  fbox/.style={box, fill=blue!12},
  msg/.style={->, semithick},
  mlbl/.style={font=\scriptsize, above, fill=white, inner sep=1pt},
  ent/.style={font=\scriptsize\bfseries},
  life/.style={thick, gray!55},
  ueA/.style={orange!85!black},
  ueB/.style={violet!85!black},
  >=Stealth, semithick
]
\node[font=\footnotesize\bfseries] at (2.2,0.65) {Reciprocity-based};
\node[ent] at (0.85,0.25) {gNB};
\node[ent, ueA] at (2.75,0.25) {UE 1};
\node[ent, ueB] at (3.85,0.25) {UE 2};
\foreach \x in {0.85,2.75,3.85} \draw[life] (\x,0.05) -- (\x,-4.95);
\draw[msg, ueA] (2.75,-0.45) -- node[mlbl] {SRS, UE 1} (0.85,-0.45);
\draw[msg, ueB] (3.85,-0.95) -- node[mlbl] {SRS, UE 2} (0.85,-0.95);
\node[rbox] at (0.85,-1.75) {UL channel est.\\$\hat{\mathbf{H}}_\mathrm{UL}$ per UE};
\node[rbox] at (0.85,-2.75) {Reciprocity\\$\hat{\mathbf{H}}_\mathrm{DL}{\approx}\hat{\mathbf{H}}_\mathrm{UL}^{\mathrm{T}}$\\{\tiny (after O-RU calib.)}};
\node[rbox] at (0.85,-3.75) {Compute $\mathbf{W}$};
\draw[msg] (0.85,-4.55) -- node[mlbl, pos=0.55] {PDSCH + DMRS} (2.75,-4.55);
\draw[msg] (0.85,-4.72) -- (3.85,-4.72);

\draw[dashed, gray!50, thick] (4.4,0.85) -- (4.4,-5.05);

\node[font=\footnotesize\bfseries] at (6.85,0.65) {Feedback-based};
\node[ent] at (5.4,0.25) {gNB};
\node[ent, ueA] at (7.3,0.25) {UE 1};
\node[ent, ueB] at (8.4,0.25) {UE 2};
\foreach \x in {5.4,7.3,8.4} \draw[life] (\x,0.05) -- (\x,-4.95);
\draw[msg] (5.4,-0.45) -- node[mlbl, pos=0.55] {CSI-RS (shared)} (7.3,-0.45);
\draw[msg] (5.4,-0.62) -- (8.4,-0.62);
\node[fbox, minimum width=2.05cm] at (7.85,-1.4) {Each UE: measure;\\pick PMI, RI, CQI};
\draw[msg, ueA] (7.3,-2.3) -- node[mlbl] {UCI, UE 1} (5.4,-2.3);
\draw[msg, ueB] (8.4,-2.8) -- node[mlbl] {UCI, UE 2} (5.4,-2.8);
\node[fbox] at (5.4,-3.75) {Build $\mathbf{W}$ from\\reported PMIs};
\draw[msg] (5.4,-4.55) -- node[mlbl, pos=0.55] {PDSCH + DMRS} (7.3,-4.55);
\draw[msg] (5.4,-4.72) -- (8.4,-4.72);
\end{tikzpicture}%
}
\caption{Channel acquisition for two UEs under reciprocity-based (left) and feedback-based (right) operation.}
\label{fig:tdd_fdd}
\end{figure}

%% file: figures/fig_cal_sir.tex
\begin{figure}[t]
\centering
\begin{tikzpicture}
\begin{axis}[
    width=0.96\columnwidth,
    height=5.2cm,
    xlabel={rms phase error $\sigma_\epsilon$ (deg)},
    ylabel={$\mathrm{SIR}_\mathrm{cal}$ (dB)},
    xmin=1, xmax=20,
    ymin=10, ymax=48,
    xtick={1,5,10,15,20},
    ytick={10,15,20,25,30,35,40,45},
    grid=both,
    grid style={line width=0.3pt, draw=gray!25},
    axis line style={draw=slate!70},
    tick label style={font=\scriptsize},
    label style={font=\footnotesize},
    legend style={font=\scriptsize, at={(0.98,0.97)}, anchor=north east, draw=slate!40, fill=white, fill opacity=0.95},
]
\addplot[color=teal, very thick, domain=1:20, samples=80]
    {10*log10(61 / (3 * (x*pi/180)^2))};
\addlegendentry{$N_\mathrm{u}=4$}

\addplot[color=navy, very thick, domain=1:20, samples=80]
    {10*log10(57 / (7 * (x*pi/180)^2))};
\addlegendentry{$N_\mathrm{u}=8$ (Ex.~A)}

\addplot[color=crimson, very thick, domain=1:20, samples=80]
    {10*log10(49 / (15 * (x*pi/180)^2))};
\addlegendentry{$N_\mathrm{u}=16$}

\addplot[dashed, color=slate, thick, domain=1:20] {27};
\node[font=\tiny, text=slate, fill=white, fill opacity=0.88, text opacity=1, inner sep=1pt, anchor=south east]
    at (axis cs:19.7,27.5) {256-QAM};
\addplot[dotted, color=slate, thick, domain=1:20] {20};
\node[font=\tiny, text=slate, fill=white, fill opacity=0.88, text opacity=1, inner sep=1pt, anchor=north west]
    at (axis cs:1.3,19.5) {64-QAM};

\addplot[only marks, mark=*, mark size=2.2pt, color=navy] coordinates {(5, 30.29) (15, 20.74)};
\node[font=\tiny, text=navy, fill=white, fill opacity=0.88, text opacity=1, inner sep=1pt, anchor=south west]
    at (axis cs:5.5,31.2) {$5^\circ \to 30.3$~dB};
\draw[thin, navy!70] (axis cs:5.5,31.2) -- (axis cs:5.05,30.4);
\node[font=\tiny, text=navy, fill=white, fill opacity=0.88, text opacity=1, inner sep=1pt, anchor=south west]
    at (axis cs:14.2,21.9) {$15^\circ \to 20.7$~dB};
\draw[thin, navy!70] (axis cs:15.2,21.9) -- (axis cs:15.02,20.9);
\end{axis}
\end{tikzpicture}
\caption{Calibration \gls{sir} cap from Eq.~\eqref{eq:calsir} for $N_\mathrm{ant}=64$ and $N_\mathrm{u}$ equal-power \gls{zf} users ($\sigma_\epsilon$ converted from degrees to radians; horizontal dashed/dotted lines show nominal 256-QAM at 27~dB and 64-QAM at 20~dB operating \gls{sinr} thresholds).}
\label{fig:cal_sir}
\end{figure}
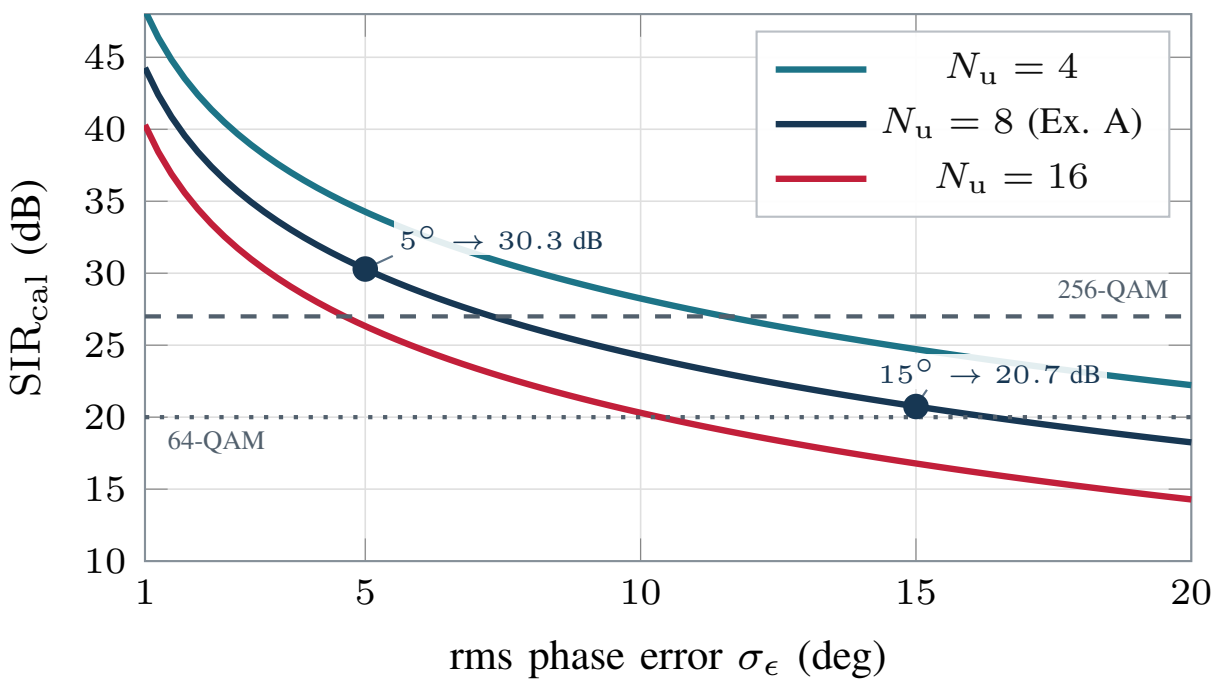

%% file: figures/fig_csi_aging.tex
\begin{figure}[t]
\centering
\begin{tikzpicture}
\begin{axis}[
    width=0.96\columnwidth,
    height=5.2cm,
    xlabel={Estimate age $\tau$ (ms)},
    ylabel={\gls{sir} cap (dB)},
    xmin=0, xmax=4,
    ymin=0, ymax=45,
    xtick={0,0.5,1,1.5,2,2.5,3,3.5,4},
    ytick={0,10,20,30,40},
    grid=both,
    grid style={line width=0.3pt, draw=gray!25},
    axis line style={draw=slate!70},
    tick label style={font=\scriptsize},
    label style={font=\footnotesize},
    legend style={font=\scriptsize, at={(0.98,0.03)}, anchor=south east, draw=slate!40, fill=white, fill opacity=0.95},
]
\addplot[color=teal, very thick] coordinates {(0.30,46.9) (0.40,44.4) (0.50,42.4) (0.60,40.8) (0.70,39.5) (0.80,38.3) (0.90,37.3) (1.00,36.4) (1.10,35.6) (1.20,34.8) (1.30,34.1) (1.40,33.5) (1.50,32.9) (1.60,32.3) (1.70,31.8) (1.80,31.3) (1.90,30.8) (2.00,30.4) (2.10,29.9) (2.20,29.5) (2.30,29.1) (2.40,28.8) (2.50,28.4) (2.60,28.1) (2.70,27.7) (2.80,27.4) (2.90,27.1) (3.00,26.8) (3.10,26.5) (3.20,26.2) (3.30,26.0) (3.40,25.7) (3.50,25.5) (3.60,25.2) (3.70,25.0) (3.80,24.7) (3.90,24.5) (4.00,24.3)};
\addlegendentry{3~km/h}
\addplot[color=navy, very thick] coordinates {(0.05,42.4) (0.10,36.4) (0.15,32.9) (0.20,30.4) (0.25,28.4) (0.30,26.8) (0.35,25.5) (0.40,24.3) (0.45,23.2) (0.50,22.3) (0.55,21.4) (0.60,20.7) (0.65,19.9) (0.70,19.2) (0.75,18.6) (0.80,18.0) (0.85,17.4) (0.90,16.9) (0.95,16.4) (1.00,15.9) (1.05,15.4) (1.10,14.9) (1.15,14.5) (1.20,14.0) (1.25,13.6) (1.30,13.2) (1.35,12.8) (1.40,12.4) (1.45,12.0) (1.50,11.6) (1.55,11.3) (1.60,10.9) (1.65,10.5) (1.70,10.1) (1.75,9.8) (1.80,9.4) (1.85,9.1) (1.90,8.7) (1.95,8.3) (2.00,8.0) (2.05,7.6) (2.10,7.3) (2.15,6.9) (2.20,6.5) (2.25,6.2) (2.30,5.8) (2.35,5.4) (2.40,5.0) (2.45,4.7) (2.50,4.3) (2.55,3.9) (2.60,3.4) (2.65,3.0) (2.70,2.6) (2.75,2.2) (2.80,1.7) (2.85,1.2) (2.90,0.7) (2.95,0.2) (3.00,-0.3)};
\addlegendentry{30~km/h}
\addplot[color=crimson, very thick] coordinates {(0.05,36.4) (0.10,30.4) (0.15,26.8) (0.20,24.3) (0.25,22.3) (0.30,20.7) (0.35,19.2) (0.40,18.0) (0.45,16.9) (0.50,15.9) (0.55,14.9) (0.60,14.0) (0.65,13.2) (0.70,12.4) (0.75,11.6) (0.80,10.9) (0.85,10.1) (0.90,9.4) (0.95,8.7) (1.00,8.0) (1.05,7.3) (1.10,6.5) (1.15,5.8) (1.20,5.0) (1.25,4.3) (1.30,3.4) (1.35,2.6) (1.40,1.7) (1.45,0.7) (1.50,-0.3)};
\addlegendentry{60~km/h}

\addplot[dashed, color=slate, thick, domain=0:4] {27};
\node[font=\tiny, text=slate, fill=white, fill opacity=0.88, text opacity=1, inner sep=1pt, anchor=south west]
    at (axis cs:0.55,27.5) {256-QAM};
\addplot[dotted, color=slate, thick, domain=0:4] {20};
\node[font=\tiny, text=slate, fill=white, fill opacity=0.88, text opacity=1, inner sep=1pt, anchor=south west]
    at (axis cs:2.4,20.5) {64-QAM};

\draw[densely dashed, blue!80!black] (axis cs:2.02,0) -- (axis cs:2.02,30.3);
\draw[densely dashed, black!70] (axis cs:2.27,0) -- (axis cs:2.27,29.3);
\node[font=\tiny, text=blue!80!black, anchor=south east, inner sep=1pt] at (axis cs:2.00,0.5) {$n{+}2$};
\node[font=\tiny, anchor=south west, inner sep=1pt] at (axis cs:2.29,0.5) {$n{+}3$};
\addplot[only marks, mark=*, mark size=1.8pt, color=teal] coordinates {(2.02,30.3) (2.27,29.3)};
\addplot[only marks, mark=*, mark size=1.8pt, color=navy] coordinates {(2.02,7.9) (2.27,6.0)};
\end{axis}
\end{tikzpicture}
\caption{Aged-channel \gls{sir} cap from Eq.~\eqref{eq:calsir} with $\sigma_\epsilon^2=(1-\rho^2)/\rho^2$, for Example~A. Vertical dashed lines mark mean precoder age for a feasible symbol-8 \gls{srs} $n{+}2$ loop (2.02~ms) and a last-symbol $n{+}3$ loop (2.27~ms); horizontal dashed/dotted lines mark nominal 256-QAM (27~dB) and 64-QAM (20~dB) thresholds.}
\label{fig:csi_aging}
\end{figure}
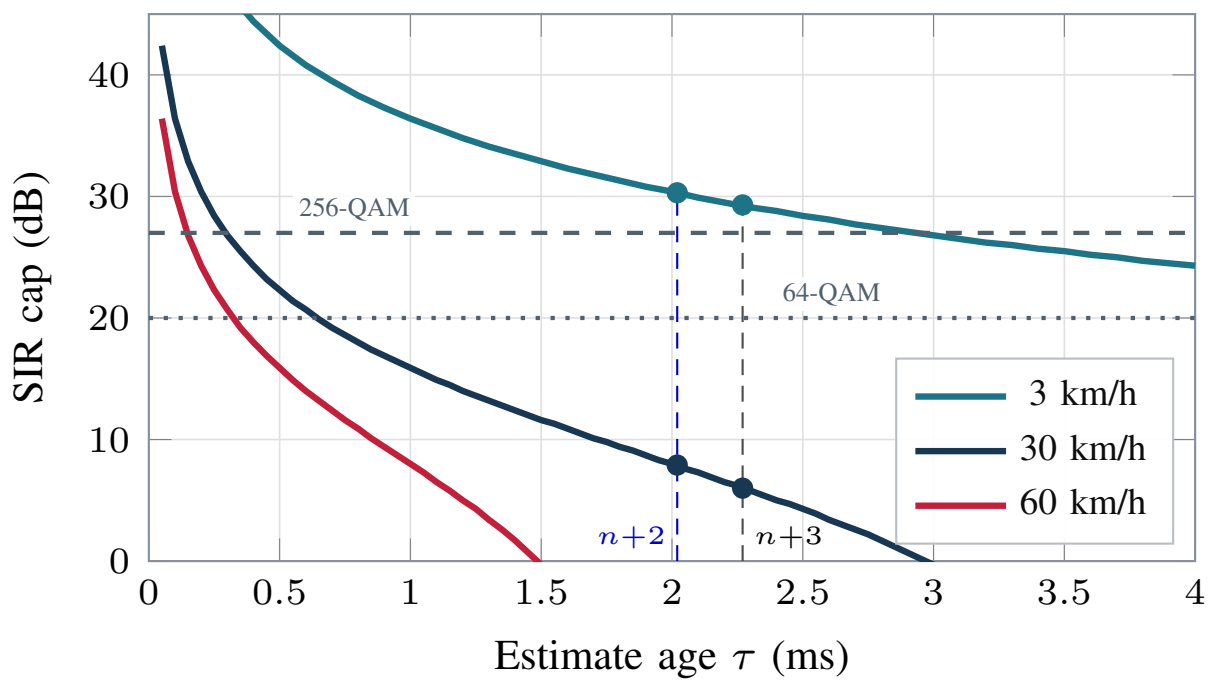

%% file: figures/fig_fh_scaling.tex
\begin{figure}[t]
\centering
\begin{tikzpicture}
\begin{axis}[
    width=0.96\columnwidth,
    height=5.2cm,
    xmode=log,
    ymode=log,
    log basis x=2,
    xlabel={Number of antenna chains $N_\mathrm{ant}$},
    ylabel={Fronthaul rate (Gbps)},
    xmin=4, xmax=128,
    ymin=0.05, ymax=600,
    xtick={4,8,16,32,64,128},
    xticklabels={4,8,16,32,64,128},
    ytick={0.1,1,10,100},
    yticklabels={0.1,1,10,100},
    grid=both,
    grid style={line width=0.3pt, draw=gray!25},
    axis line style={draw=slate!70},
    tick label style={font=\scriptsize},
    label style={font=\footnotesize},
    legend columns=2,
    legend style={
        font=\tiny,
        at={(0.5,1.03)},
        anchor=south,
        draw=slate!40,
        fill=white,
        column sep=4pt,
        /tikz/every even column/.append style={column sep=6pt},
        cells={anchor=west},
    },
]
\addplot[color=crimson, very thick, mark=square*, mark size=1.6pt]
    coordinates {(4,11.74) (8,23.48) (16,46.96) (32,93.92) (64,187.85) (128,375.70)};
\addlegendentry{Cat-A U-Plane (16b uncomp.)}

\addplot[color=amber, very thick, mark=triangle*, mark size=1.8pt]
    coordinates {(4,6.60) (8,13.21) (16,26.42) (32,52.83) (64,105.66) (128,211.33)};
\addlegendentry{Cat-A U-Plane (9b BFP)}

\addplot[color=emerald, thick, dashed, mark=diamond*, mark size=1.7pt]
    coordinates {(4,1.65) (8,3.30) (16,6.60) (32,13.21) (64,26.42) (128,52.83)};
\addlegendentry{Cat-B UL raw SRS (4-sym, 9b)}

\addplot[color=navy, very thick, mark=*, mark size=1.6pt]
    coordinates {(8,13.21) (16,13.21) (32,13.21) (64,13.21) (128,13.21)};
\addlegendentry{Cat-B U-Plane ($L{=}8$, 9b BFP)}

\addplot[color=teal, very thick, mark=o, mark size=1.6pt]
    coordinates {(8,0.63) (16,1.26) (32,2.52) (64,5.03) (128,10.06)};
\addlegendentry{Cat-B C-Plane $\mathbf{W}$ ($L{=}8$, 9b, avg.)}

\addplot[color=teal, thick, densely dotted, mark=x, mark size=2.0pt]
    coordinates {(8,0.016) (16,0.032) (32,0.065) (64,0.129) (128,0.258)};
\addlegendentry{Cat-B C-Plane $\mathbf{W}$ (bun.\ 8, 5-slot avg.)}

\addplot[dashed, color=slate, semithick, domain=4:128] {100};
\node[font=\tiny, text=slate, fill=white, fill opacity=0.9, text opacity=1, inner sep=1pt, anchor=south west]
    at (axis cs:4.4,108) {100~GbE};
\addplot[dotted, color=slate, semithick, domain=4:128] {25};
\node[font=\tiny, text=slate, fill=white, fill opacity=0.9, text opacity=1, inner sep=1pt, anchor=south east]
    at (axis cs:122,27.5) {25~GbE};
\end{axis}
\end{tikzpicture}
\caption{Per-direction Open Fronthaul data rate versus array size $N_\mathrm{ant}$ (100~MHz carrier, 30~kHz SCS, 273~PRBs, excluding Ethernet/eCPRI headers and $\sim$4\% BFP exponent overhead; U-Plane and raw \gls{srs} curves show active-symbol peak rates while C-Plane weight curves show slot-averaged rates for $L=8$ at 9-bit \gls{bfp}).}
\label{fig:fh_scaling}
\end{figure}
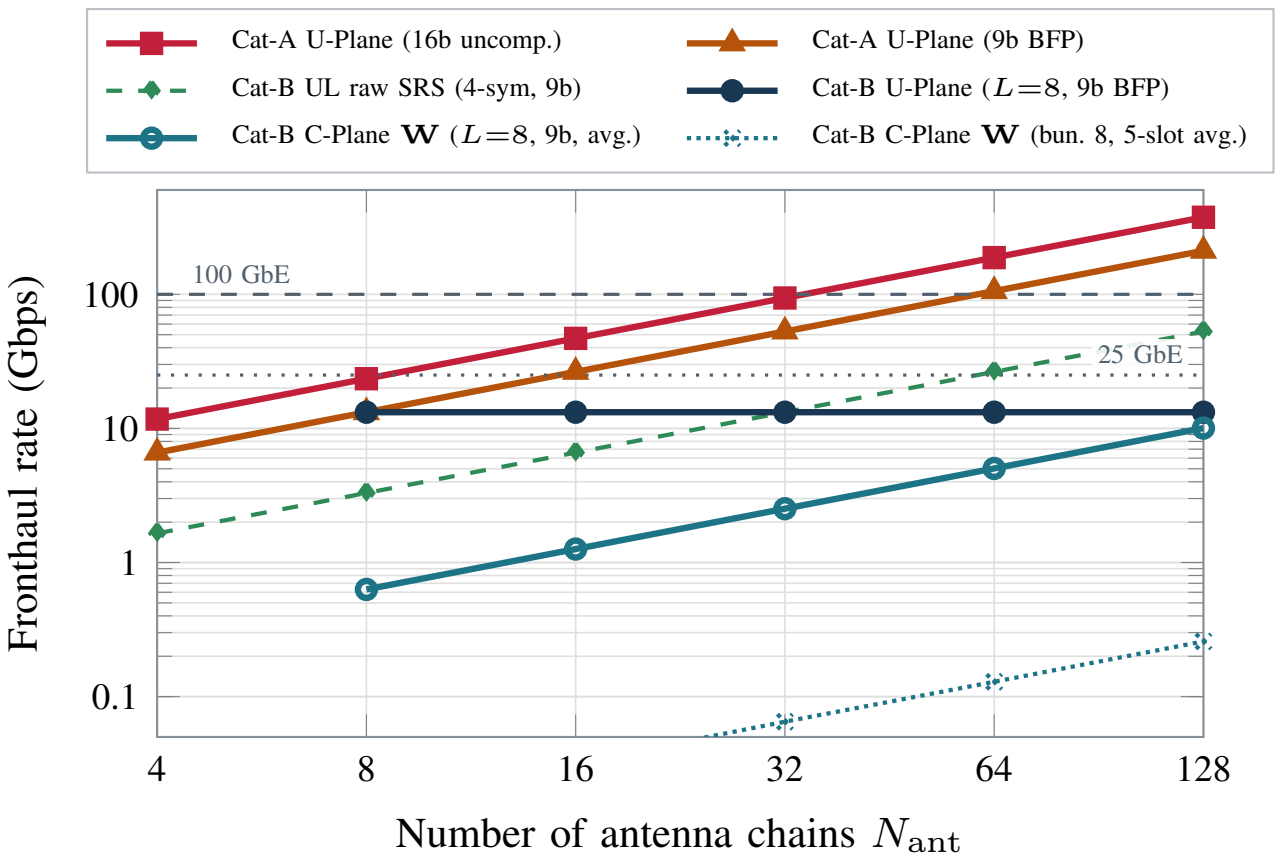

%% file: figures/fig_lifecycle_v3.tex
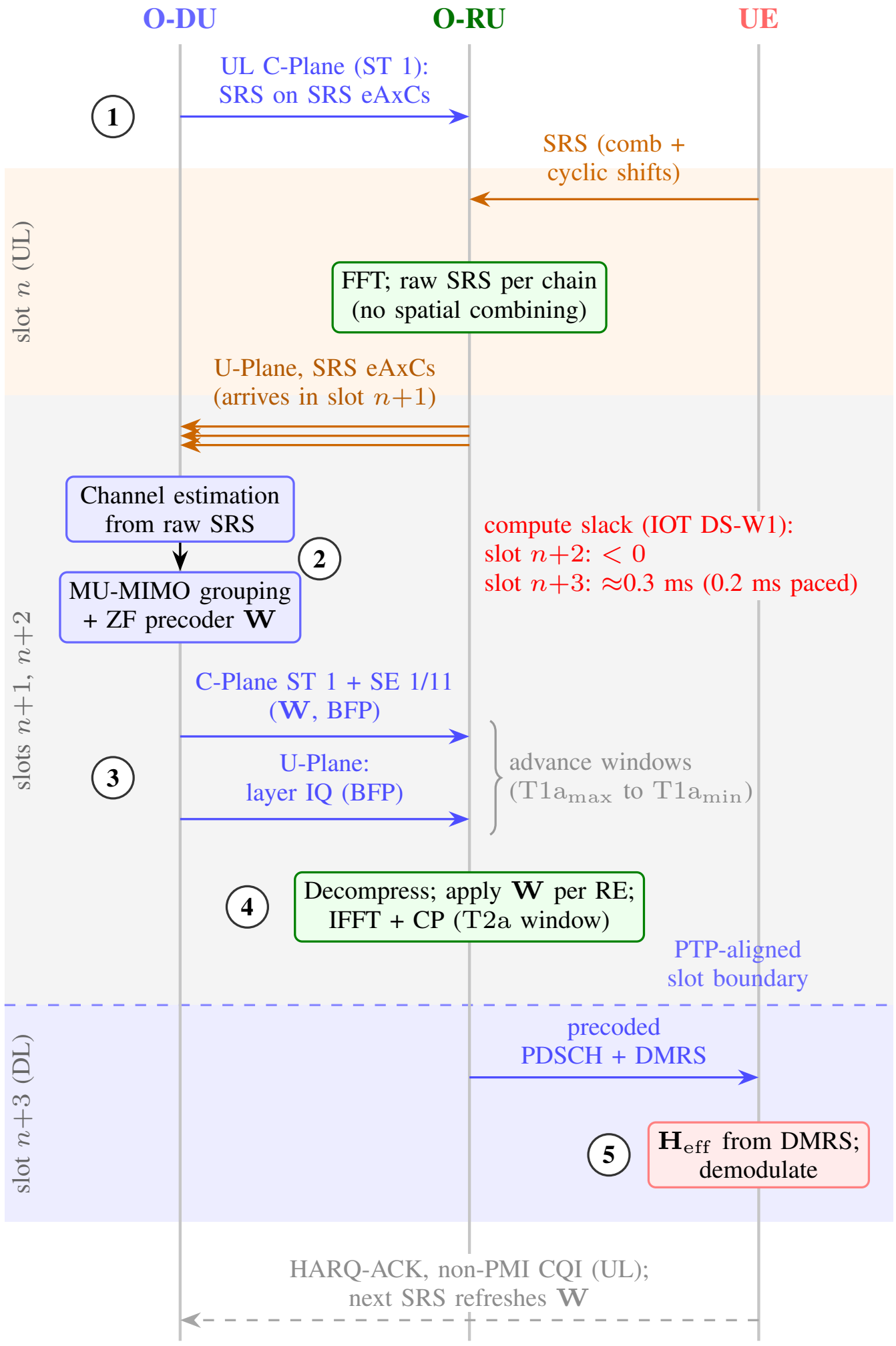
\begin{figure}[t]
\centering
\resizebox{\columnwidth}{!}{%
\begin{tikzpicture}[>=Stealth, semithick, font=\scriptsize,
  dubox/.style={draw=blue!60, fill=blue!8, rounded corners=2pt, align=center, inner sep=2.5pt, minimum width=2.2cm},
  rubox/.style={draw=green!50!black, fill=green!7, rounded corners=2pt, align=center, inner sep=2.5pt, minimum width=2.2cm},
  uebox/.style={draw=red!50, fill=red!8, rounded corners=2pt, align=center, inner sep=2.5pt, minimum width=2.0cm},
  lcstep/.style={font=\scriptsize\bfseries, circle, draw=black!80, fill=white, inner sep=0.5pt, minimum size=0.40cm},
  life/.style={thick, gray!45},
  mlbl/.style={font=\scriptsize, align=center},
]
\def\xDU{1.7}
\def\xRU{4.5}
\def\xUE{7.3}

\fill[orange!8] (0,-1.0) rectangle (8.6,-3.2);
\fill[gray!9]   (0,-3.2) rectangle (8.6,-9.1);
\fill[blue!7]   (0,-9.1) rectangle (8.6,-11.2);
\node[rotate=90, font=\scriptsize, gray!80!black] at (0.18,-2.1)  {slot $n$ (UL)};
\node[rotate=90, font=\scriptsize, gray!80!black] at (0.18,-6.15) {slots $n{+}1$, $n{+}2$};
\node[rotate=90, font=\scriptsize, gray!80!black] at (0.18,-10.15) {slot $n{+}3$ (DL)};
\draw[dashed, blue!45] (0,-9.1) -- (8.6,-9.1);

\node[font=\footnotesize\bfseries, text=blue!60]        at (\xDU,0.45) {O-DU};
\node[font=\footnotesize\bfseries, text=green!45!black] at (\xRU,0.45) {O-RU};
\node[font=\footnotesize\bfseries, text=red!60]         at (\xUE,0.45) {UE};
\foreach \x in {\xDU,\xRU,\xUE} \draw[life] (\x,0.2) -- (\x,-12.35);

\draw[->, blue!70] (\xDU,-0.5) -- node[mlbl, above] {UL C-Plane (ST~1):\\SRS on SRS eAxCs} (\xRU,-0.5);
\node[lcstep] at (1.05,-0.5) {1};
\draw[->, orange!80!black] (\xUE,-1.3) -- node[mlbl, above] {SRS (comb +\\cyclic shifts)} (\xRU,-1.3);
\node[rubox] at (\xRU,-2.25) {FFT; raw SRS per chain\\(no spatial combining)};
\foreach \d in {0,0.09,0.18} \draw[->, orange!80!black] (\xRU,-3.50-\d) -- (\xDU,-3.50-\d);
\node[mlbl, anchor=south, text=orange!70!black] at (3.1,-3.46) {U-Plane, SRS eAxCs\\(arrives in slot $n{+}1$)};

\node[dubox] (est)  at (\xDU,-4.30) {Channel estimation\\from raw SRS};
\node[dubox] (prec) at (\xDU,-5.25) {MU-MIMO grouping\\+ ZF precoder $\mathbf{W}$};
\draw[->] (est) -- (prec);
\node[lcstep] at (3.05,-4.78) {2};
\node[mlbl, text=red, align=left, anchor=west, fill=gray!9, inner sep=1pt] at (4.6,-4.75) {compute slack (IOT DS-W1):\\slot $n{+}2$: $<0$\\slot $n{+}3$: $\approx$0.3~ms (0.2~ms paced)};

\draw[->, blue!70] (\xDU,-6.50) -- node[mlbl, above] {C-Plane ST~1 + SE~1/11\\($\mathbf{W}$, BFP)} (\xRU,-6.50);
\draw[->, blue!70] (\xDU,-7.30) -- node[mlbl, above] {U-Plane:\\layer IQ (BFP)} (\xRU,-7.30);
\node[lcstep] at (1.05,-6.90) {3};
\draw[decorate, decoration={brace, amplitude=3pt}, gray!80] (4.7,-6.35) -- (4.7,-7.45)
  node[midway, right=4pt, mlbl, text=gray!90, fill=gray!9, inner sep=1pt, align=left] {advance windows\\($\mathrm{T1a}_\mathrm{max}$ to $\mathrm{T1a}_\mathrm{min}$)};

\node[rubox] at (\xRU,-8.15) {Decompress; apply $\mathbf{W}$ per RE;\\IFFT + CP ($\mathrm{T2a}$ window)};
\node[lcstep] at (2.35,-8.15) {4};
\node[mlbl, anchor=south, text=blue!60] at (7.1,-9.1) {PTP-aligned\\slot boundary};

\draw[->, blue!70] (\xRU,-9.80) -- node[mlbl, above] {precoded\\PDSCH + DMRS} (\xUE,-9.80);
\node[uebox] at (\xUE,-10.55) {$\mathbf{H}_{\mathrm{eff}}$ from DMRS;\\demodulate};
\node[lcstep] at (5.85,-10.55) {5};
\draw[->, dashed, gray!70] (\xUE,-12.15) -- node[mlbl, above=2pt, text=gray!90, fill=white, inner sep=1.5pt] {HARQ-ACK, non-PMI CQI (UL);\\next SRS refreshes $\mathbf{W}$} (\xDU,-12.15);
\end{tikzpicture}%
}
\caption{Lifecycle of a reciprocity-based beamforming decision with \gls{srs} for Example~A (64T64R Category-B \gls{tdd} cell), with time flowing downward across steps \cnum{1}--\cnum{5}.}
\label{fig:lifecycle}
\end{figure}

%% file: figures/fig_lifecycle_typeI.tex
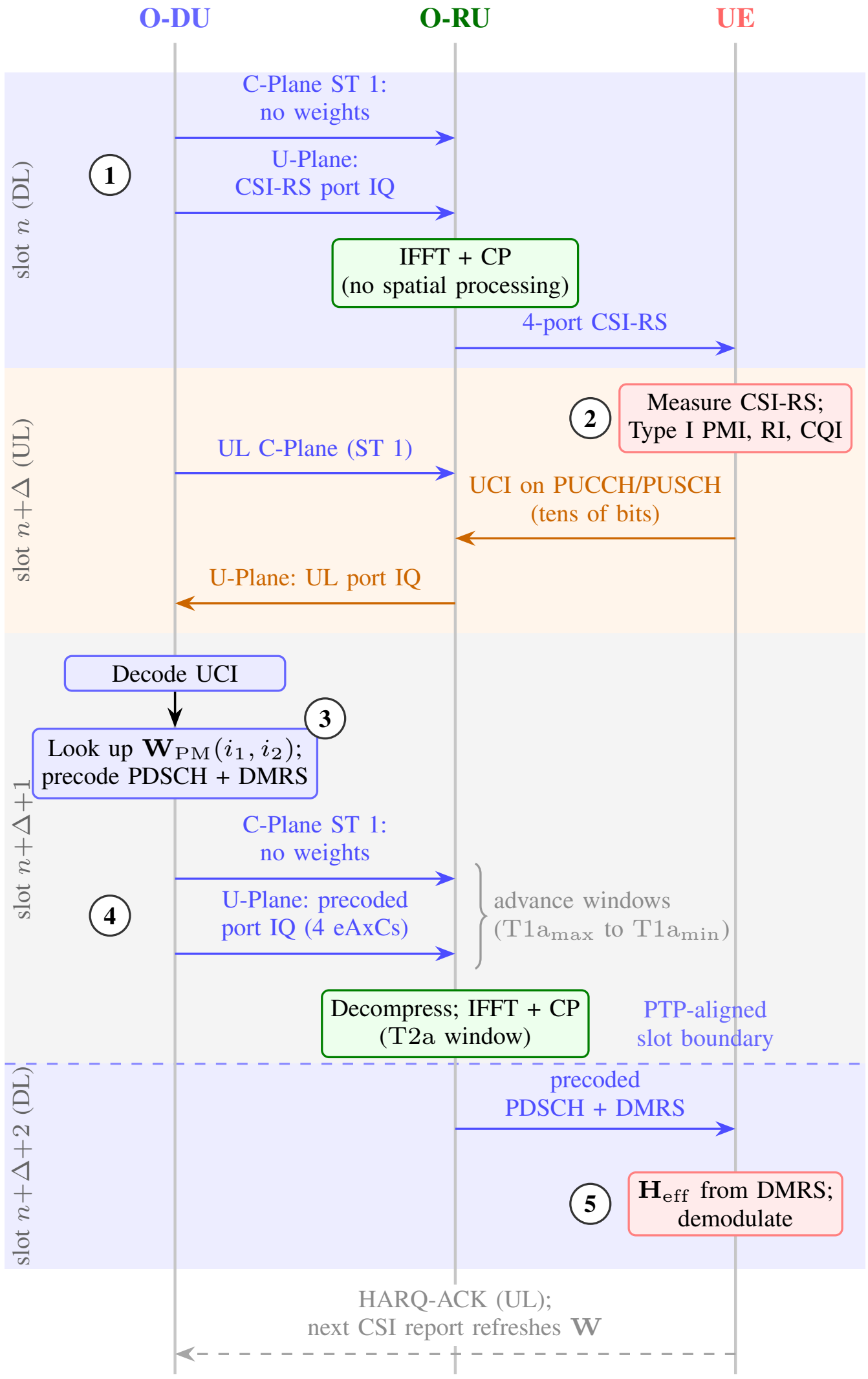
\begin{figure}[t]
\centering
\resizebox{\columnwidth}{!}{%
\begin{tikzpicture}[>=Stealth, semithick, font=\scriptsize,
  dubox/.style={draw=blue!60, fill=blue!8, rounded corners=2pt, align=center, inner sep=2.5pt, minimum width=2.2cm},
  rubox/.style={draw=green!50!black, fill=green!7, rounded corners=2pt, align=center, inner sep=2.5pt, minimum width=2.2cm},
  uebox/.style={draw=red!50, fill=red!8, rounded corners=2pt, align=center, inner sep=2.5pt, minimum width=2.0cm},
  lcstep/.style={font=\scriptsize\bfseries, circle, draw=black!80, fill=white, inner sep=0.5pt, minimum size=0.40cm},
  life/.style={thick, gray!45},
  mlbl/.style={font=\scriptsize, align=center},
]
\def\xDU{1.7}
\def\xRU{4.5}
\def\xUE{7.3}

\fill[blue!7]   (0,-0.1) rectangle (8.6,-3.05);
\fill[orange!8] (0,-3.05) rectangle (8.6,-5.7);
\fill[gray!9]   (0,-5.7) rectangle (8.6,-10.0);
\fill[blue!7]   (0,-10.0) rectangle (8.6,-12.05);
\node[rotate=90, font=\scriptsize, gray!80!black] at (0.18,-1.57)  {slot $n$ (DL)};
\node[rotate=90, font=\scriptsize, gray!80!black] at (0.18,-4.37)  {slot $n{+}\Delta$ (UL)};
\node[rotate=90, font=\scriptsize, gray!80!black] at (0.18,-7.85)  {slot $n{+}\Delta{+}1$};
\node[rotate=90, font=\scriptsize, gray!80!black] at (0.18,-11.02) {slot $n{+}\Delta{+}2$ (DL)};
\draw[dashed, blue!45] (0,-10.0) -- (8.6,-10.0);

\node[font=\footnotesize\bfseries, text=blue!60]        at (\xDU,0.45) {O-DU};
\node[font=\footnotesize\bfseries, text=green!45!black] at (\xRU,0.45) {O-RU};
\node[font=\footnotesize\bfseries, text=red!60]         at (\xUE,0.45) {UE};
\foreach \x in {\xDU,\xRU,\xUE} \draw[life] (\x,0.2) -- (\x,-13.1);

\draw[->, blue!70] (\xDU,-0.75) -- node[mlbl, above] {C-Plane ST~1:\\no weights} (\xRU,-0.75);
\draw[->, blue!70] (\xDU,-1.5) -- node[mlbl, above] {U-Plane:\\CSI-RS port IQ} (\xRU,-1.5);
\node[rubox] at (\xRU,-2.1) {IFFT + CP\\(no spatial processing)};
\node[lcstep] at (1.05,-1.12) {1};
\draw[->, blue!70] (\xRU,-2.85) -- node[mlbl, above] {4-port CSI-RS} (\xUE,-2.85);

\node[uebox] at (\xUE,-3.55) {Measure CSI-RS;\\Type~I PMI, RI, CQI};
\node[lcstep] at (5.85,-3.55) {2};
\draw[->, blue!70] (\xDU,-4.10) -- node[mlbl, above] {UL C-Plane (ST~1)} (\xRU,-4.10);
\draw[->, orange!80!black] (\xUE,-4.75) -- node[mlbl, above] {UCI on PUCCH/PUSCH\\(tens of bits)} (\xRU,-4.75);
\draw[->, orange!80!black] (\xRU,-5.40) -- node[mlbl, above] {U-Plane: UL port IQ} (\xDU,-5.40);

\node[dubox] (dec)  at (\xDU,-6.1) {Decode UCI};
\node[dubox] (prec) at (\xDU,-7.0) {Look up $\mathbf{W}_\mathrm{PM}(i_1,i_2)$;\\precode PDSCH + DMRS};
\draw[->] (dec) -- (prec);
\node[lcstep] at (3.2,-6.55) {3};

\draw[->, blue!70] (\xDU,-8.15) -- node[mlbl, above] {C-Plane ST~1:\\no weights} (\xRU,-8.15);
\draw[->, blue!70] (\xDU,-8.9) -- node[mlbl, above] {U-Plane: precoded\\port IQ (4 eAxCs)} (\xRU,-8.9);
\node[lcstep] at (1.05,-8.52) {4};
\draw[decorate, decoration={brace, amplitude=3pt}, gray!80] (4.7,-8.0) -- (4.7,-9.05)
  node[midway, right=4pt, mlbl, text=gray!90, fill=gray!9, inner sep=1pt, align=left] {advance windows\\($\mathrm{T1a}_\mathrm{max}$ to $\mathrm{T1a}_\mathrm{min}$)};
\node[rubox] at (\xRU,-9.6) {Decompress; IFFT + CP\\($\mathrm{T2a}$ window)};
\node[mlbl, anchor=south, text=blue!60] at (7.0,-10.0) {PTP-aligned\\slot boundary};

\draw[->, blue!70] (\xRU,-10.65) -- node[mlbl, above] {precoded\\PDSCH + DMRS} (\xUE,-10.65);
\node[uebox] at (\xUE,-11.4) {$\mathbf{H}_{\mathrm{eff}}$ from DMRS;\\demodulate};
\node[lcstep] at (5.85,-11.4) {5};
\draw[->, dashed, gray!70] (\xUE,-12.9) -- node[mlbl, above=2pt, text=gray!90, fill=white, inner sep=1.5pt] {HARQ-ACK (UL);\\next CSI report refreshes $\mathbf{W}$} (\xDU,-12.9);
\end{tikzpicture}%
}
\caption{Lifecycle of a feedback-based beamforming decision with Type~I CSI for Example~B (4T4R Category-A cell), with time flowing downward across steps \cnum{1}--\cnum{5}.}
\label{fig:lifecycle_typeI}
\end{figure}

%% file: figures/fig_lifecycle_typeII.tex
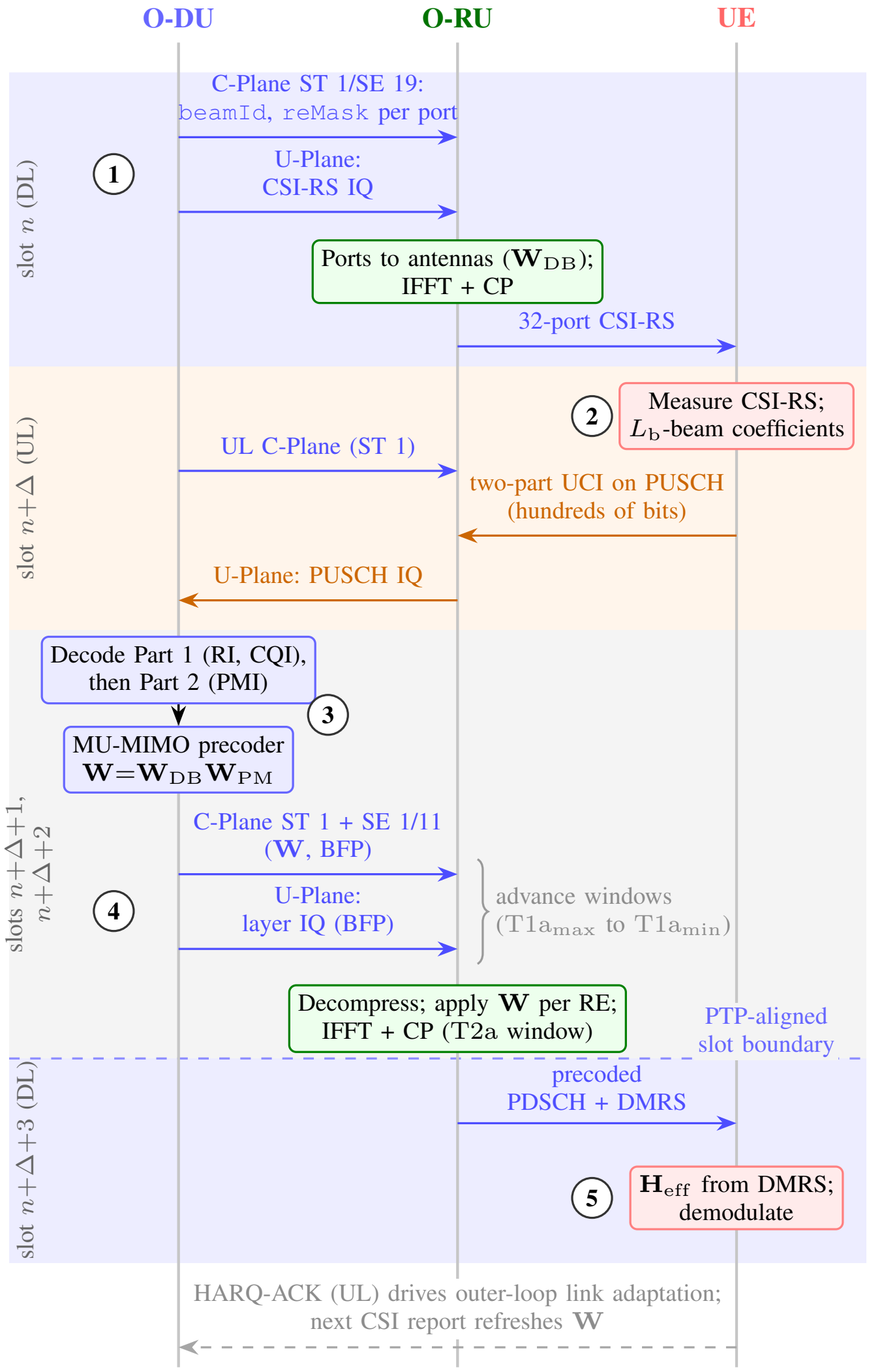
\begin{figure}[t]
\centering
\resizebox{\columnwidth}{!}{%
\begin{tikzpicture}[>=Stealth, semithick, font=\scriptsize,
  dubox/.style={draw=blue!60, fill=blue!8, rounded corners=2pt, align=center, inner sep=2.5pt, minimum width=2.2cm},
  rubox/.style={draw=green!50!black, fill=green!7, rounded corners=2pt, align=center, inner sep=2.5pt, minimum width=2.2cm},
  uebox/.style={draw=red!50, fill=red!8, rounded corners=2pt, align=center, inner sep=2.5pt, minimum width=2.0cm},
  lcstep/.style={font=\scriptsize\bfseries, circle, draw=black!80, fill=white, inner sep=0.5pt, minimum size=0.40cm},
  life/.style={thick, gray!45},
  mlbl/.style={font=\scriptsize, align=center},
]
\def\xDU{1.7}
\def\xRU{4.5}
\def\xUE{7.3}

\fill[blue!7]   (0,-0.1) rectangle (8.6,-3.05);
\fill[orange!8] (0,-3.05) rectangle (8.6,-5.7);
\fill[gray!9]   (0,-5.7) rectangle (8.6,-10.0);
\fill[blue!7]   (0,-10.0) rectangle (8.6,-12.05);
\node[rotate=90, font=\scriptsize, gray!80!black] at (0.18,-1.57)  {slot $n$ (DL)};
\node[rotate=90, font=\scriptsize, gray!80!black] at (0.18,-4.37)  {slot $n{+}\Delta$ (UL)};
\node[rotate=90, font=\scriptsize, gray!80!black, align=center] at (0.20,-8.15) {slots $n{+}\Delta{+}1$,\\$n{+}\Delta{+}2$};
\node[rotate=90, font=\scriptsize, gray!80!black] at (0.18,-11.02) {slot $n{+}\Delta{+}3$ (DL)};
\draw[dashed, blue!45] (0,-10.0) -- (8.6,-10.0);

\node[font=\footnotesize\bfseries, text=blue!60]        at (\xDU,0.45) {O-DU};
\node[font=\footnotesize\bfseries, text=green!45!black] at (\xRU,0.45) {O-RU};
\node[font=\footnotesize\bfseries, text=red!60]         at (\xUE,0.45) {UE};
\foreach \x in {\xDU,\xRU,\xUE} \draw[life] (\x,0.2) -- (\x,-13.1);

\draw[->, blue!70] (\xDU,-0.75) -- node[mlbl, above] {C-Plane ST~1/SE~19:\\\texttt{beamId}, \texttt{reMask} per port} (\xRU,-0.75);
\draw[->, blue!70] (\xDU,-1.5) -- node[mlbl, above] {U-Plane:\\CSI-RS IQ} (\xRU,-1.5);
\node[rubox] at (\xRU,-2.1) {Ports to antennas ($\mathbf{W}_\mathrm{DB}$);\\IFFT + CP};
\node[lcstep] at (1.05,-1.12) {1};
\draw[->, blue!70] (\xRU,-2.85) -- node[mlbl, above] {32-port CSI-RS} (\xUE,-2.85);

\node[uebox] at (\xUE,-3.55) {Measure CSI-RS;\\$L_\mathrm{b}$-beam coefficients};
\node[lcstep] at (5.85,-3.55) {2};
\draw[->, blue!70] (\xDU,-4.10) -- node[mlbl, above] {UL C-Plane (ST~1)} (\xRU,-4.10);
\draw[->, orange!80!black] (\xUE,-4.75) -- node[mlbl, above] {two-part UCI on PUSCH\\(hundreds of bits)} (\xRU,-4.75);
\draw[->, orange!80!black] (\xRU,-5.40) -- node[mlbl, above] {U-Plane: PUSCH IQ} (\xDU,-5.40);

\node[dubox] (dec)  at (\xDU,-6.1) {Decode Part~1 (RI, CQI),\\then Part~2 (PMI)};
\node[dubox] (prec) at (\xDU,-7.0) {MU-MIMO precoder\\$\mathbf{W}{=}\mathbf{W}_\mathrm{DB}\mathbf{W}_\mathrm{PM}$};
\draw[->] (dec) -- (prec);
\node[lcstep] at (3.2,-6.55) {3};

\draw[->, blue!70] (\xDU,-8.15) -- node[mlbl, above] {C-Plane ST~1 + SE~1/11\\($\mathbf{W}$, BFP)} (\xRU,-8.15);
\draw[->, blue!70] (\xDU,-8.9) -- node[mlbl, above] {U-Plane:\\layer IQ (BFP)} (\xRU,-8.9);
\node[lcstep] at (1.05,-8.52) {4};
\draw[decorate, decoration={brace, amplitude=3pt}, gray!80] (4.7,-8.0) -- (4.7,-9.05)
  node[midway, right=4pt, mlbl, text=gray!90, fill=gray!9, inner sep=1pt, align=left] {advance windows\\($\mathrm{T1a}_\mathrm{max}$ to $\mathrm{T1a}_\mathrm{min}$)};
\node[rubox] at (\xRU,-9.6) {Decompress; apply $\mathbf{W}$ per RE;\\IFFT + CP ($\mathrm{T2a}$ window)};
\node[mlbl, anchor=south, text=blue!60, fill=gray!9, inner sep=1pt] at (7.6,-10.03) {PTP-aligned\\slot boundary};

\draw[->, blue!70] (\xRU,-10.65) -- node[mlbl, above] {precoded\\PDSCH + DMRS} (\xUE,-10.65);
\node[uebox] at (\xUE,-11.4) {$\mathbf{H}_{\mathrm{eff}}$ from DMRS;\\demodulate};
\node[lcstep] at (5.85,-11.4) {5};
\draw[->, dashed, gray!70] (\xUE,-12.9) -- node[mlbl, above=2pt, text=gray!90, fill=white, inner sep=1.5pt] {HARQ-ACK (UL) drives outer-loop link adaptation;\\next CSI report refreshes $\mathbf{W}$} (\xDU,-12.9);
\end{tikzpicture}%
}
\caption{Lifecycle of a feedback-based beamforming decision with Type~II CSI in a Category-B cell (32-port CSI-RS), with time flowing downward across steps \cnum{1}--\cnum{5}.}
\label{fig:lifecycle_typeII}
\end{figure}

%% file: main.bbl
\begin{thebibliography}{10}
\providecommand{\url}[1]{#1}
\csname url@samestyle\endcsname
\providecommand{\newblock}{\relax}
\providecommand{\bibinfo}[2]{#2}
\providecommand{\BIBentrySTDinterwordspacing}{\spaceskip=0pt\relax}
\providecommand{\BIBentryALTinterwordstretchfactor}{4}
\providecommand{\BIBentryALTinterwordspacing}{\spaceskip=\fontdimen2\font plus
\BIBentryALTinterwordstretchfactor\fontdimen3\font minus
  \fontdimen4\font\relax}
\providecommand{\BIBforeignlanguage}[2]{{%
\expandafter\ifx\csname l@#1\endcsname\relax
\typeout{** WARNING: IEEEtran.bst: No hyphenation pattern has been}%
\typeout{** loaded for the language `#1'. Using the pattern for}%
\typeout{** the default language instead.}%
\else
\language=\csname l@#1\endcsname
\fi
#2}}
\providecommand{\BIBdecl}{\relax}
\BIBdecl

\bibitem{3gpp38300}
{3GPP}, ``{NR; NR and NG-RAN Overall Description; Stage-2},'' 3rd Generation
  Partnership Project (3GPP), Technical Specification TS 38.300, 2024, release
  17.

\bibitem{adhikary_jsdm}
A.~Adhikary, J.~Nam, J.-Y. Ahn, and G.~Caire, ``Joint spatial division and
  multiplexing---the large-scale array regime,'' \emph{IEEE Transactions on
  Information Theory}, vol.~59, no.~10, pp. 6441--6463, 2013.

\bibitem{bjornson_book}
E.~Bj{\"o}rnson, J.~Hoydis, and L.~Sanguinetti, ``Massive {MIMO} networks:
  Spectral, energy, and hardware efficiency,'' \emph{Foundations and Trends in
  Signal Processing}, vol.~11, no. 3--4, pp. 154--655, 2017.

\bibitem{larsson_5g_mimo}
E.~G. Larsson, O.~Edfors, F.~Tufvesson, and T.~L. Marzetta, ``Massive {MIMO}
  for next generation wireless systems,'' \emph{IEEE Communications Magazine},
  vol.~52, no.~2, pp. 186--195, 2014.

\bibitem{rusek_massive}
F.~Rusek, D.~Persson, B.~K. Lau, E.~G. Larsson, T.~L. Marzetta, O.~Edfors, and
  F.~Tufvesson, ``Scaling up {MIMO}: Opportunities and challenges with very
  large arrays,'' \emph{IEEE Signal Processing Magazine}, vol.~30, no.~1, pp.
  40--60, 2013.

\bibitem{parkvall_nr}
S.~Parkvall, E.~Dahlman, A.~Furuskar, and M.~Frenne, ``{NR}: The new {5G} radio
  access technology,'' \emph{IEEE Communications Standards Magazine}, vol.~1,
  no.~4, pp. 24--30, 2017.

\bibitem{dahlman_5g}
E.~Dahlman, S.~Parkvall, and J.~Sk{\"o}ld, \emph{{5G NR}: The Next Generation
  Wireless Access Technology}, 2nd~ed.\hskip 1em plus 0.5em minus 0.4em\relax
  Academic Press, 2020.

\bibitem{tse_viswanath}
D.~Tse and P.~Viswanath, \emph{Fundamentals of Wireless Communication}.\hskip
  1em plus 0.5em minus 0.4em\relax Cambridge, UK: Cambridge University Press,
  2005.

\bibitem{marzetta}
T.~L. Marzetta, E.~G. Larsson, H.~Yang, and H.~Q. Ngo, \emph{Fundamentals of
  Massive {MIMO}}.\hskip 1em plus 0.5em minus 0.4em\relax Cambridge University
  Press, 2016.

\bibitem{alkhateeb_dl_beam}
A.~Alkhateeb, S.~Alex, P.~Varkey, Y.~Li, Q.~Qu, and D.~Tujkovic, ``Deep
  learning coordinated beamforming for highly-mobile millimeter wave systems,''
  \emph{IEEE Access}, vol.~6, pp. 37\,328--37\,348, 2018.

\bibitem{3gpp38211}
{3GPP}, ``{NR; Physical Channels and Modulation},'' 3rd Generation Partnership
  Project (3GPP), Technical Specification TS 38.211, 2024, release 17.

\bibitem{3gpp38214}
------, ``{NR; Physical Layer Procedures for Data},'' 3rd Generation
  Partnership Project (3GPP), Technical Specification TS 38.214, 2024, release
  17.

\bibitem{oran_arch}
{O-RAN ALLIANCE}, ``{O-RAN Architecture Description},'' O-RAN ALLIANCE,
  Technical Specification O-RAN.WG1.O-RAN-Architecture-Description, 2025.

\bibitem{bonati_oran}
L.~Bonati, M.~Polese, S.~{D'Oro}, S.~Basagni, and T.~Melodia, ``Open,
  programmable, and virtualized {5G} networks: State-of-the-art and the road
  ahead,'' \emph{Computer Networks}, vol. 182, p. 107516, 2020.

\bibitem{checko_cloudran}
A.~Checko, H.~L. Christiansen, Y.~Yan, L.~Scolari, G.~Kardaras, M.~S. Berger,
  and L.~Dittmann, ``Cloud {RAN} for mobile networks --- a technology
  overview,'' \emph{IEEE Communications Surveys \& Tutorials}, vol.~17, no.~1,
  pp. 405--426, 2015.

\bibitem{3gpp38801}
{3GPP}, ``{Study on New Radio Access Technology: Radio Access Architecture and
  Interfaces},'' 3rd Generation Partnership Project (3GPP), Technical Report TR
  38.801, 2017, release 14.

\bibitem{polese_oran}
M.~Polese, L.~Bonati, S.~{D'Oro}, S.~Basagni, and T.~Melodia, ``Understanding
  {O-RAN}: Architecture, interfaces, algorithms, security, and research
  challenges,'' \emph{IEEE Communications Surveys \& Tutorials}, vol.~25,
  no.~2, pp. 1376--1411, 2023.

\bibitem{love_precoding}
D.~J. Love, R.~W. Heath, V.~K.~N. Lau, D.~Gesbert, B.~D. Rao, and M.~Andrews,
  ``An overview of limited feedback in wireless communication systems,''
  \emph{IEEE Journal on Selected Areas in Communications}, vol.~26, no.~8, pp.
  1341--1365, 2008.

\bibitem{onggosanusi_csi}
E.~N. Onggosanusi, M.~S. Rahman, L.~Guo, Y.~Kwak, H.~Noh, Y.~Kim, S.~Fax{\'e}r,
  M.~Harrison, M.~Frenne, S.~J. Grant, R.~Chen, R.~Tamrakar, and Q.~Gao,
  ``Modular and high-resolution channel state information and beam management
  for {5G} new radio,'' \emph{IEEE Communications Magazine}, vol.~56, no.~3,
  pp. 48--55, 2018.

\bibitem{giordani_beam}
M.~Giordani, M.~Polese, A.~Roy, D.~Castor, and M.~Zorzi, ``A tutorial on beam
  management for {3GPP} {NR} at {mmWave} frequencies,'' \emph{IEEE
  Communications Surveys \& Tutorials}, vol.~21, no.~1, pp. 173--196, 2019.

\bibitem{xue_beam_survey}
Q.~Xue, C.~Ji, S.~Ma, J.~Guo, Y.~Xu, Q.~Chen, and W.~Zhang, ``A survey of beam
  management for {mmWave} and {THz} communications towards {6G},'' \emph{IEEE
  Communications Surveys \& Tutorials}, vol.~26, no.~3, pp. 1520--1559, 2024.

\bibitem{dreifuerst_mimo5g}
R.~M. Dreifuerst and R.~W. {Heath Jr.}, ``Massive {MIMO} in {5G}: How
  beamforming, codebooks, and feedback enable larger arrays,'' \emph{IEEE
  Communications Magazine}, vol.~61, no.~12, pp. 18--23, 2023.

\bibitem{mimo_survey_arxiv}
B.~Ning, H.~Yin, S.~Liu, H.~Deng, S.~Yang, Y.~Zhang, W.~Mei, D.~Gesbert,
  J.~Park, R.~W. Heath, and E.~Bj{\"o}rnson, ``Precoding matrix indicator in
  the {5G NR} protocol: A tutorial on {3GPP} beamforming codebooks,''
  \emph{IEEE Communications Surveys \& Tutorials}, 2026, arXiv:2601.05092.

\bibitem{asplund_aas}
H.~Asplund, D.~Astely, P.~von Butovitsch, T.~Chapman, M.~Frenne,
  F.~Ghasemzadeh, M.~Hagstr{\"o}m, B.~Hogan, G.~J{\"o}ngren, J.~Karlsson,
  F.~Kronestedt, and E.~Larsson, \emph{Advanced Antenna Systems for {5G}
  Network Deployments: Bridging the Gap Between Theory and Practice}.\hskip 1em
  plus 0.5em minus 0.4em\relax London, UK: Academic Press, 2020.

\bibitem{jin2023rel18}
H.~Jin, K.~Liu, M.~Zhang, L.~Zhang, G.~Lee, E.~N. Farag, D.~Zhu,
  E.~Onggosanusi, M.~Shafi, and H.~Tataria, ``Massive {MIMO} evolution toward
  {3GPP} {Release} 18,'' \emph{IEEE Journal on Selected Areas in
  Communications}, vol.~41, no.~6, pp. 1635--1654, 2023.

\bibitem{liu2023rel18dl}
K.~Liu, S.~Cai, X.~Gao, X.~Liu, C.~Dong, Z.~Zhang, J.~Lian, J.~Tan, L.~Zhang,
  M.~Zhang, Z.~Shen, and S.~Wang, ``{NR} enhancements for downlink {MIMO} in
  {Rel-18},'' \emph{IEEE Communications Standards Magazine}, vol.~7, no.~2, pp.
  48--55, 2023.

\bibitem{lin2025rel19}
X.~Lin, ``The bridge toward {6G}: {5G-Advanced} evolution in {3GPP} {Release}
  19,'' \emph{IEEE Communications Standards Magazine}, vol.~9, no.~1, pp.
  28--35, 2025.

\bibitem{dotsch_split}
U.~D{\"o}tsch, M.~Doll, H.-P. Mayer, F.~Schaich, J.~Segel, and P.~Sehier,
  ``Quantitative analysis of split base station processing and determination of
  advantageous architectures for {LTE},'' \emph{Bell Labs Technical Journal},
  vol.~18, no.~1, pp. 105--128, 2013.

\bibitem{larsen_splits}
L.~M.~P. Larsen, A.~Checko, and H.~L. Christiansen, ``A survey of the
  functional splits proposed for {5G} mobile crosshaul networks,'' \emph{IEEE
  Communications Surveys \& Tutorials}, vol.~21, no.~1, pp. 146--172, 2019.

\bibitem{villa2025x5g}
D.~Villa, I.~Khan, F.~Kaltenberger, N.~Hedberg, R.~Soares~da Silva, S.~Maxenti,
  L.~Bonati, A.~Kelkar, C.~Dick, E.~Baena, J.~M. Jornet, T.~Melodia, M.~Polese,
  and D.~Koutsonikolas, ``{X5G}: An open, programmable, multi-vendor,
  end-to-end, private {5G} {O-RAN} testbed with {NVIDIA} {ARC} and
  {OpenAirInterface},'' \emph{IEEE Transactions on Mobile Computing}, vol.~24,
  no.~11, pp. 11\,305--11\,322, 2025.

\bibitem{mehran2024sonic}
F.~Mehran, C.~Turyagyenda, and D.~Kaleshi, ``Experimental evaluation of
  multi-vendor {5G} {Open RANs}: Promises, challenges, and lessons learned,''
  \emph{IEEE Access}, vol.~12, pp. 152\,241--152\,261, 2024.

\bibitem{gottsch2026modular}
F.~G{\"o}ttsch, O.~Font-Bach, A.~Benzin, D.~Osterland, A.~Puschmann, F.-C.
  Lutz, W.~Keusgen, and G.~Caire, ``A modular {O-RAN} testbed based on {SRS}
  open source {O-CU/O-DU} and {Massive Beams} modular {O-RU},'' in \emph{Proc.
  International Conference on Distributed Computing in Smart Systems and the
  Internet of Things (DCOSS-IoT)}, 2026, pp. 1337--1343.

\bibitem{nguyen2024mmimoru}
T.-T. Nguyen, M.~V. Ngo, B.~Chen, M.~Kuchitsu, S.~Wai, S.~Kawai, K.~Suzuki,
  E.~W. Koo, and T.~Quek, ``Consistent and repeatable testing of {mMIMO} {O-RU}
  across labs: {A} {Japan-Singapore} experience,'' in \emph{Proc. IEEE 100th
  Vehicular Technology Conference (VTC2024-Fall)}, 2024, pp. 1--5.

\bibitem{oran_cus}
{O-RAN ALLIANCE}, ``{O-RAN Fronthaul Control, User and Synchronization Plane
  Specification},'' O-RAN ALLIANCE, Technical Specification
  O-RAN.WG4.TS.CUS.0-R005-v22.00, 2026.

\bibitem{oran_mp}
------, ``{O-RAN Open Fronthaul Management Plane Specification},'' O-RAN
  ALLIANCE, Technical Specification O-RAN.WG4.TS.MP.0-R005-v22.00, 2026.

\bibitem{goldsmith}
A.~Goldsmith, \emph{Wireless Communications}.\hskip 1em plus 0.5em minus
  0.4em\relax Cambridge, UK: Cambridge University Press, 2005.

\bibitem{bjornson_muwaves}
E.~Bj{\"o}rnson, E.~G. Larsson, and T.~L. Marzetta, ``Massive {MIMO}: Ten myths
  and one critical question,'' \emph{IEEE Communications Magazine}, vol.~54,
  no.~2, pp. 114--123, 2016.

\bibitem{el_ayach_hybrid}
O.~{El Ayach}, S.~Rajagopal, S.~Abu-Surra, Z.~Pi, and R.~W. Heath, ``Spatially
  sparse precoding in millimeter wave {MIMO} systems,'' \emph{IEEE Transactions
  on Wireless Communications}, vol.~13, no.~3, pp. 1499--1513, 2014.

\bibitem{yu_hybrid}
X.~Yu, J.-C. Shen, J.~Zhang, and K.~B. Letaief, ``Alternating minimization
  algorithms for hybrid precoding in millimeter wave {MIMO} systems,''
  \emph{IEEE Journal of Selected Topics in Signal Processing}, vol.~10, no.~3,
  pp. 485--500, 2016.

\bibitem{3gpp38104}
{3GPP}, ``{NR; Base Station (BS) Radio Transmission and Reception},'' 3rd
  Generation Partnership Project (3GPP), Technical Specification TS 38.104,
  2024, release 17.

\bibitem{3gpp38331}
------, ``{NR; Radio Resource Control (RRC) Protocol Specification},'' 3rd
  Generation Partnership Project (3GPP), Technical Specification TS 38.331,
  2024, release 17.

\bibitem{3gpp38401}
------, ``{NG-RAN; Architecture Description},'' 3rd Generation Partnership
  Project (3GPP), Technical Specification TS 38.401, 2024, release 17.

\bibitem{3gpp38323}
------, ``{NR; Packet Data Convergence Protocol (PDCP) Specification},'' 3rd
  Generation Partnership Project (3GPP), Technical Specification TS 38.323,
  2024, release 17.

\bibitem{3gpp37324}
------, ``{E-UTRA and NR; Service Data Adaptation Protocol (SDAP)
  Specification},'' 3rd Generation Partnership Project (3GPP), Technical
  Specification TS 37.324, 2024, release 17.

\bibitem{3gpp38321}
------, ``{NR; Medium Access Control (MAC) Protocol Specification},'' 3rd
  Generation Partnership Project (3GPP), Technical Specification TS 38.321,
  2024, release 17.

\bibitem{3gpp38212}
------, ``{NR; Multiplexing and Channel Coding},'' 3rd Generation Partnership
  Project (3GPP), Technical Specification TS 38.212, 2024, release 17.

\bibitem{3gpp38473}
------, ``{NG-RAN; F1 Application Protocol (F1AP)},'' 3rd Generation
  Partnership Project (3GPP), Technical Specification TS 38.473, 2024, release
  17.

\bibitem{3gpp38912}
------, ``{Study on New Radio (NR) Access Technology},'' 3rd Generation
  Partnership Project (3GPP), Technical Report TR 38.912, 2017, release 14.

\bibitem{ieee1588}
{IEEE}, ``{IEEE Standard for a Precision Clock Synchronization Protocol for
  Networked Measurement and Control Systems},'' IEEE, IEEE Standard IEEE Std
  1588-2019, 2019.

\bibitem{scf_fapi}
{Small Cell Forum}, ``{5G FAPI: PHY API Specification},'' Small Cell Forum,
  Technical Specification SCF222, 2024.

\bibitem{3gpp38213}
{3GPP}, ``{NR; Physical Layer Procedures for Control},'' 3rd Generation
  Partnership Project (3GPP), Technical Specification TS 38.213, 2024, release
  17.

\bibitem{3gpp38215}
------, ``{NR; Physical Layer Measurements},'' 3rd Generation Partnership
  Project (3GPP), Technical Specification TS 38.215, 2024, release 17.

\bibitem{3gpp38214r18}
------, ``{NR; Physical Layer Procedures for Data},'' 3rd Generation
  Partnership Project (3GPP), Technical Specification TS 38.214, 2024, release
  18.

\bibitem{3gpp38214r19}
------, ``{NR; Physical Layer Procedures for Data},'' 3rd Generation
  Partnership Project (3GPP), Technical Specification TS 38.214, 2025, release
  19.

\bibitem{shepard_argos}
C.~Shepard, H.~Yu, N.~Anand, E.~Li, T.~Marzetta, R.~Yang, and L.~Zhong,
  ``Argos: Practical many-antenna base stations,'' in \emph{Proc.\ 18th ACM
  International Conference on Mobile Computing and Networking (MobiCom)}.\hskip
  1em plus 0.5em minus 0.4em\relax Istanbul, Turkey: ACM, 2012, pp. 53--64.

\bibitem{vieira_calibration}
J.~Vieira, F.~Rusek, O.~Edfors, S.~Malkowsky, L.~Liu, and F.~Tufvesson,
  ``Reciprocity calibration for massive {MIMO}: Proposal, modeling, and
  validation,'' \emph{IEEE Transactions on Wireless Communications}, vol.~16,
  no.~5, pp. 3042--3056, 2017.

\bibitem{kaltenberger_calib}
F.~Kaltenberger, H.~Jiang, M.~Guillaud, and R.~Knopp, ``Relative channel
  reciprocity calibration in {MIMO/TDD} systems,'' in \emph{Proc.\ Future
  Network and Mobile Summit}, Florence, Italy, 2010, pp. 1--10.

\bibitem{truong_aging}
K.~T. Truong and R.~W. Heath, Jr., ``Effects of channel aging in massive {MIMO}
  systems,'' \emph{Journal of Communications and Networks}, vol.~15, no.~4, pp.
  338--351, 2013.

\bibitem{yu_lan_pap}
W.~Yu and T.~Lan, ``Transmitter optimization for the multi-antenna downlink
  with per-antenna power constraints,'' \emph{IEEE Transactions on Signal
  Processing}, vol.~55, no.~6, pp. 2646--2660, 2007.

\bibitem{3gpp38802}
{3GPP}, ``{Study on New Radio Access Technology: Physical Layer Aspects},'' 3rd
  Generation Partnership Project (3GPP), Technical Report TR 38.802, 2017,
  release 14.

\bibitem{park_fronthaul}
S.-H. Park, O.~Simeone, O.~Sahin, and S.~{Shamai (Shitz)}, ``Fronthaul
  compression for cloud radio access networks: Signal processing advances
  inspired by network information theory,'' \emph{IEEE Signal Processing
  Magazine}, vol.~31, no.~6, pp. 69--79, 2014.

\bibitem{oran_iot}
{O-RAN ALLIANCE}, ``{O-RAN Fronthaul Interoperability Test Specification
  (IOT)},'' O-RAN ALLIANCE, Technical Specification
  O-RAN.WG4.TS.IOT.0-R005-v17.00, 2026.

\bibitem{3gpp38211r18}
{3GPP}, ``{NR; Physical Channels and Modulation},'' 3rd Generation Partnership
  Project (3GPP), Technical Specification TS 38.211, 2024, release 18.

\bibitem{3gpp38843}
------, ``{Study on Artificial Intelligence (AI)/Machine Learning (ML) for NR
  Air Interface},'' 3rd Generation Partnership Project (3GPP), Technical Report
  TR 38.843, 2024, release 18.

\bibitem{oran_e2gap}
{O-RAN ALLIANCE}, ``{O-RAN Near-RT RIC Architecture and E2 General Aspects and
  Procedures},'' O-RAN ALLIANCE, Technical Specification O-RAN.WG3.E2GAP, 2025.

\bibitem{oran_a1}
------, ``{O-RAN A1 Interface: Application Protocol for A1 Policy and
  Enrichment Information},'' O-RAN ALLIANCE, Technical Specification
  O-RAN.WG2.A1AP, 2025.

\bibitem{oran_o1}
------, ``{O-RAN Operations and Maintenance Interface Specification (O1)},''
  O-RAN ALLIANCE, Technical Specification O-RAN.WG10.O1-Interface, 2025.

\bibitem{lacava2025dapps}
A.~Lacava, L.~Bonati, N.~Mohamadi, R.~Gangula, F.~Kaltenberger, P.~Johari,
  S.~D'Oro, F.~Cuomo, M.~Polese, and T.~Melodia, ``{dApps}: Enabling real-time
  {AI}-based {Open RAN} control,'' \emph{Computer Networks}, vol. 269, p.
  111342, 2025.

\bibitem{feraudo2026bringing}
A.~Feraudo, R.~Shirkhani, S.~Maxenti, A.~Lacava, M.~Polese, and T.~Melodia,
  ``Bringing {dApps} to {OCUDU}: An {E3} controller for real-time {Open RAN}
  intelligence,'' in \emph{Proc.\ 20th ACM Workshop on Wireless Network
  Testbeds, Experimental Evaluation \& Characterization (WiNTECH)}, 2026, pp.
  17--24.

\bibitem{oran_e2sm_rc}
{O-RAN ALLIANCE}, ``{O-RAN E2 Service Model for RAN Control (E2SM-RC)},'' O-RAN
  ALLIANCE, Technical Specification O-RAN.WG3.TS.E2SM-RC-R004-v07.00, 2025.

\bibitem{elkael2026mac}
M.~Elkael, R.~Prasad, T.~Aghayev, S.~D'Oro, M.~Polese, and T.~Melodia,
  ``{MAC-Gyver}: Open, programmable scheduling for {AI-RAN} {6G} systems,''
  arXiv:2607.26012, 2026.

\end{thebibliography}
